\documentclass[amsmath]{aastex702}
\usepackage{booktabs,graphicx,xcolor,pict2e,xurl}
\DeclareMathSizes{8.4}{8.4}{6}{5}
\DeclareMathSizes{8.45}{8.45}{6}{5}
\newcommand{\AU}{\mathrm{AU}}
\newcommand{\muS}{\mu_\odot}
\newcommand{\ee}[1]{\times10^{#1}}
\newcommand{\lead}[1]{\par\noindent\textit{#1.}\enspace}
\newcommand{\finding}[1]{\par\noindent #1\par}
\newcommand{\panel}[1]{\begin{figure}[htbp]\centering #1\par}
\newcommand{\figplot}[1]{\panel{\resizebox{0.95\linewidth}{!}{#1}}}
\newcommand{\capfig}[2]{\caption{#2\label{#1}}\end{figure}}
\newcommand{\calT}[2]{\begin{table}[htbp]\centering\caption{#2\label{#1}}}
\newenvironment{tbl}{\small\renewcommand{\arraystretch}{1.13}}{\par}
\definecolor{ink}{HTML}{15334A}
\definecolor{deep}{HTML}{006B66}
\definecolor{orange}{HTML}{B75214}
\definecolor{pale}{HTML}{E4F2EF}
\definecolor{grid}{HTML}{BDC9D1}
\definecolor{toneA}{HTML}{F9DE71}
\definecolor{toneB}{HTML}{CFD875}
\definecolor{toneC}{HTML}{8BC58D}
\definecolor{toneD}{HTML}{49A89C}
\definecolor{toneE}{HTML}{2A8294}
\definecolor{toneF}{HTML}{345C83}
\definecolor{toneG}{HTML}{3A355D}
\definecolor{innerband}{HTML}{91D4C5}
\definecolor{outerband}{HTML}{E2EBF3}
\definecolor{muted}{HTML}{48637A}
\hypersetup{colorlinks=true,urlcolor=deep,linkcolor=deep,citecolor=deep,
pdftitle={Reconstructing Solar Gravity between Mars and Jupiter with Gaia DR4 Asteroid Orbits},
pdfauthor={Leandros Perivolaropoulos}}
\makeatletter
\def\curvepts(#1,#2)(#3,#4){\Line(#1,#2)(#3,#4)\@ifnextchar!{\stopcurve}{\curvepts(#3,#4)}}
\def\stopcurve!{}
\makeatother
\shorttitle{Solar gravity from Gaia asteroid orbits}
\shortauthors{Perivolaropoulos}
\begin{document}
\title{Reconstructing Solar Gravity between Mars and Jupiter with Gaia DR4 Asteroid Orbits}
\author[orcid=0000-0001-9330-2371,gname=Leandros,sname=Perivolaropoulos]{Leandros Perivolaropoulos}
\affiliation{Department of Physics, University of Ioannina, 45110 Ioannina, Greece}
\email[show]{leandros@uoi.gr}

\begin{abstract}
We test solar gravity between Mars and Jupiter using 183,497 astrometric positions of 3,437 asteroids from Gaia Data Release 4. We define the fractional gravitational excess as the difference between the inferred inward solar acceleration and its Newtonian prediction, divided by the latter. A constant fractional excess would be indistinguishable from a change in the solar gravitational parameter. We therefore reconstruct its radial variation while simultaneously fitting this parameter and each asteroid's orbit. The fractional excess at 2.7 astronomical units (AU) minus the mean excess at 2.3 and 3.1~AU is \((-0.22\pm3.69)\times10^{-10}\) (one formal standard error), consistent with the inverse-square law.

Planetary perihelion precession places tighter constraints than Gaia on the power-law and Yukawa modifications of Newton's law considered here. Asteroid observations, however, can provide stronger constraints on gravitational modifications concentrated within the asteroid belt. For a Gaussian fractional excess centered at 2.7~AU with standard deviation 0.20~AU, our formal 95\% upper limit on the magnitude of the additional acceleration at the center is \(3.12\times10^{-13}\,\mathrm{m\,s^{-2}}\). Alternative models of astrometric uncertainties and asteroid dynamics yield limits of \((2.8\text{--}9.1)\times10^{-13}\,\mathrm{m\,s^{-2}}\).

Our reference constraint is approximately 1,200 times tighter than that inferred from Mars's residual perihelion precession. This advantage depends critically on how rapidly the additional acceleration decreases toward Mars. The two constraints become equally stringent when a second Gaussian with the same center and twice the width contributes only 4.4\% of the peak gravitational excess.
\end{abstract}


\section{Introduction}\label{sec:introduction}
The Sun's gravitational pull can be tested very precisely by tracking planets and spacecraft \citep{talm,r8,gravity,will,r10}. Which distances do those tests sample directly? One astronomical unit (AU) is approximately the mean Earth--Sun distance. On their mean orbits, Mars travels no farther than \(1.67\,\AU\) from the Sun and Jupiter comes no closer than \(4.95\,\AU\) \citep{jpl}. A force concentrated in the intervening asteroid belt could affect the motion of small bodies while having little direct effect at either planet. Radio ranging to the \textit{Dawn} spacecraft in orbit around Ceres also constrains the motion of a body within the belt \citep{ceres}. We do not include those data.

An eccentric asteroid passes through a range of solar distances on every revolution. If the Sun's pull departs from the inverse-square law within that range, the asteroid can arrive at successive points on its orbit slightly earlier or later than Newton's law predicts. A change in the starting velocity can produce a similar effect. How much can we learn about gravity once we have used the same observations to determine the orbit?

Small bodies have long provided tests of gravity, from the slow rotation of the orbit of Icarus (perihelion precession) to searches for extra forces on near-Earth asteroids \citep{r1,wallin,r3,r16,r13,r2}. Studies of many orbits together proposed tests of relativity, solar flattening and preferred directions \citep{hgaia,hees,verma,r24}. Earlier Gaia releases established the accuracy of measurements of sky position, known as astrometry \citep{r20,r21,r22}. Gaia Data Release 4 (DR4) provides long sequences of positions with uncertainties for individual observations \citep{r26,r23,dpac4}.

Using 1,777 DR4 asteroids, \citet{dr4} inferred limits on spherical dark matter distributions. That analysis included distinct radial shells, averages of density over Gaussian windows and simultaneous upper limits. The physical difference between a shell of matter and a peak in the force is important. A positive spherical shell strengthens the fractional pull at every distance outside it. A fractional change in the force could instead rise and fall within the belt.

We therefore fit the \emph{fractional acceleration itself}, allowing changes of either sign. We ask how well the data can distinguish a local peak or dip from a smooth trend after refitting the orbits. We report the answer as a function of distance, supply the covariance needed to test other combinations of radii, and calculate how the comparison with Mars changes as a force extends beyond the belt.

Sections~\ref{sec:field}--\ref{sec:joint} define the measurement and explain how we infer it from sky positions. Sections~\ref{sec:results} and \ref{sec:checks} present the reconstruction and test its reliability. Sections~\ref{sec:planets} and \ref{sec:physics} compare the asteroid and planetary measurements and discuss which forces they constrain.
\section{What do we measure at three distances from the Sun?}\label{sec:field}
\subsection{The fractional change in inward acceleration}\label{sec:fraction}
Let \(\mathbf r\) point from the Sun to an asteroid, let \(r=|\mathbf r|\) be their distance, and let \(\hat{\mathbf r}=\mathbf r/r\) point outward. The gravitational constant \(G\) and solar mass \(M_\odot\) enter Newton's law through the product \(\muS=GM_\odot\), the solar gravitational parameter. The inward acceleration of a test body due to a spherical Newtonian Sun has magnitude \(g_{\rm N}(r)=\muS/r^2\).

We use \(g(r)\) for the inward acceleration due to the spherical part of the solar force being tested. We model the effects of the planets, solar rotation and general relativity separately. We assume the same law at all times and for every asteroid. Let \(\mathbf a_\odot\) denote the corresponding acceleration vector. Taking the inward component as positive, we write
\begin{equation}\label{eq:force}
 \Delta(r)=\frac{g(r)-g_{\rm N}(r)}{g_{\rm N}(r)},\qquad
 \mathbf a_\odot=-g(r)\hat{\mathbf r}
 =-\frac{\muS}{r^2}[1+\Delta(r)]\hat{\mathbf r}.
\end{equation}
A value \(\Delta=10^{-9}\) means that the pull is stronger by one part in a billion. A negative value means a weaker pull. The minus sign in the vector acceleration points toward the Sun.

\lead{Why compare distances}Suppose the pull were stronger by the same fraction \(u\) everywhere. Increasing the fitted \(\muS\) by that fraction would explain the observations equally well. Indeed, replacing \(\muS\) by \(\muS(1+u)\) and \(\Delta(r)\) by \(\Delta(r)-u\) leaves Eq.~\eqref{eq:force} unchanged to first order. Differences in \(\Delta\) remove this ambiguity.

\subsection{Measuring a trend and a local peak}
We choose \(r_c=2.7\,\AU\) as a reference distance in the main asteroid belt. To follow the overall trend, we define \(D(r)\) as the difference between the fractional excess at \(r\) and at \(r_c\). To look for a local peak or dip, we define a contrast \(K_h(r)\) by subtracting the mean fractional excess at two neighboring radii, each a distance \(h\) away,
\begin{align}
 D(r)&=\Delta(r)-\Delta(r_c),\label{eq:D}\\
 K_h(r)&=\Delta(r)-\tfrac12\big[\Delta(r-h)+\Delta(r+h)\big].\label{eq:K}
\end{align}
We normally take \(h=0.4\,\AU\) and write \(K(r)=K_{0.4\,\mathrm{AU}}(r)\) and \(K_c=K(r_c)\). A positive \(K_c\) indicates an excess above the straight line joining the two neighboring fractions. A negative \(K_c\) indicates a deficit. The arithmetic mean gives equal weight to the two radii, regardless of how many asteroids Gaia observed there.

Figure~\ref{fig:orbit} shows how one asteroid can sample all three radii. Its distance from the Sun increases and then decreases, so it crosses each radius twice per revolution. Gaia measures directions on the sky. We infer the distances and the force from the motion along the fitted orbit.

\figplot{\begingroup\setlength{\unitlength}{1pt}\sffamily\fontsize{8.4}{9.1}\selectfont\color{ink}%
\begin{picture}(458,192)%
\put(15.0,182.0){\makebox(0,0)[l]{\color{ink}\textbf{A   One asteroid orbit}}}%
{\color{muted}\linethickness{0.55pt}\curvepts(133.39,87.00)(133.38,87.61)(133.36,88.22)(133.32,88.84)(133.26,89.44)(133.19,90.05)(133.10,90.66)(133.00,91.26)(132.88,91.86)(132.74,92.46)(132.59,93.05)(132.43,93.64)(132.24,94.23)(132.05,94.81)(131.84,95.38)(131.61,95.95)(131.37,96.51)(131.11,97.07)(130.84,97.62)(130.55,98.16)(130.26,98.69)(129.94,99.22)(129.62,99.74)(129.28,100.25)(128.92,100.75)(128.56,101.24)(128.18,101.72)(127.79,102.19)(127.38,102.65)(126.97,103.10)(126.54,103.54)(126.10,103.97)(125.65,104.38)(125.19,104.79)(124.72,105.18)(124.24,105.56)(123.75,105.92)(123.25,106.28)(122.74,106.62)(122.22,106.94)(121.69,107.26)(121.16,107.55)(120.62,107.84)(120.07,108.11)(119.51,108.37)(118.95,108.61)(118.38,108.84)(117.81,109.05)(117.23,109.24)(116.64,109.43)(116.05,109.59)(115.46,109.74)(114.86,109.88)(114.26,110.00)(113.66,110.10)(113.05,110.19)(112.44,110.26)(111.84,110.32)(111.22,110.36)(110.61,110.38)(110.00,110.39)(109.39,110.38)(108.78,110.36)(108.16,110.32)(107.56,110.26)(106.95,110.19)(106.34,110.10)(105.74,110.00)(105.14,109.88)(104.54,109.74)(103.95,109.59)(103.36,109.43)(102.77,109.24)(102.19,109.05)(101.62,108.84)(101.05,108.61)(100.49,108.37)(99.93,108.11)(99.38,107.84)(98.84,107.55)(98.31,107.26)(97.78,106.94)(97.26,106.62)(96.75,106.28)(96.25,105.92)(95.76,105.56)(95.28,105.18)(94.81,104.79)(94.35,104.38)(93.90,103.97)(93.46,103.54)(93.03,103.10)(92.62,102.65)(92.21,102.19)(91.82,101.72)(91.44,101.24)(91.08,100.75)(90.72,100.25)(90.38,99.74)(90.06,99.22)(89.74,98.69)(89.45,98.16)(89.16,97.62)(88.89,97.07)(88.63,96.51)(88.39,95.95)(88.16,95.38)(87.95,94.81)(87.76,94.23)(87.57,93.64)(87.41,93.05)(87.26,92.46)(87.12,91.86)(87.00,91.26)(86.90,90.66)(86.81,90.05)(86.74,89.44)(86.68,88.84)(86.64,88.22)(86.62,87.61)(86.61,87.00)(86.62,86.39)(86.64,85.78)(86.68,85.16)(86.74,84.56)(86.81,83.95)(86.90,83.34)(87.00,82.74)(87.12,82.14)(87.26,81.54)(87.41,80.95)(87.57,80.36)(87.76,79.77)(87.95,79.19)(88.16,78.62)(88.39,78.05)(88.63,77.49)(88.89,76.93)(89.16,76.38)(89.45,75.84)(89.74,75.31)(90.06,74.78)(90.38,74.26)(90.72,73.75)(91.08,73.25)(91.44,72.76)(91.82,72.28)(92.21,71.81)(92.62,71.35)(93.03,70.90)(93.46,70.46)(93.90,70.03)(94.35,69.62)(94.81,69.21)(95.28,68.82)(95.76,68.44)(96.25,68.08)(96.75,67.72)(97.26,67.38)(97.78,67.06)(98.31,66.74)(98.84,66.45)(99.38,66.16)(99.93,65.89)(100.49,65.63)(101.05,65.39)(101.62,65.16)(102.19,64.95)(102.77,64.76)(103.36,64.57)(103.95,64.41)(104.54,64.26)(105.14,64.12)(105.74,64.00)(106.34,63.90)(106.95,63.81)(107.56,63.74)(108.16,63.68)(108.78,63.64)(109.39,63.62)(110.00,63.61)(110.61,63.62)(111.22,63.64)(111.84,63.68)(112.44,63.74)(113.05,63.81)(113.66,63.90)(114.26,64.00)(114.86,64.12)(115.46,64.26)(116.05,64.41)(116.64,64.57)(117.23,64.76)(117.81,64.95)(118.38,65.16)(118.95,65.39)(119.51,65.63)(120.07,65.89)(120.62,66.16)(121.16,66.45)(121.69,66.74)(122.22,67.06)(122.74,67.38)(123.25,67.72)(123.75,68.08)(124.24,68.44)(124.72,68.82)(125.19,69.21)(125.65,69.62)(126.10,70.03)(126.54,70.46)(126.97,70.90)(127.38,71.35)(127.79,71.81)(128.18,72.28)(128.56,72.76)(128.92,73.25)(129.28,73.75)(129.62,74.26)(129.94,74.78)(130.26,75.31)(130.55,75.84)(130.84,76.38)(131.11,76.93)(131.37,77.49)(131.61,78.05)(131.84,78.62)(132.05,79.19)(132.24,79.77)(132.43,80.36)(132.59,80.95)(132.74,81.54)(132.88,82.14)(133.00,82.74)(133.10,83.34)(133.19,83.95)(133.26,84.56)(133.32,85.16)(133.36,85.78)(133.38,86.39)(133.39,87.00)!}%
\put(110.0,63.6){\makebox(0,0)[]{\setlength{\fboxsep}{1.3pt}\colorbox{white}{\color{muted}Mars}}}%
{\color{muted}\linethickness{0.55pt}\curvepts(189.86,87.00)(189.84,89.09)(189.75,91.18)(189.62,93.27)(189.43,95.35)(189.18,97.42)(188.88,99.49)(188.53,101.55)(188.12,103.60)(187.66,105.64)(187.14,107.67)(186.58,109.68)(185.96,111.68)(185.28,113.66)(184.56,115.62)(183.79,117.56)(182.96,119.48)(182.08,121.38)(181.16,123.26)(180.19,125.11)(179.16,126.93)(178.10,128.73)(176.98,130.50)(175.82,132.24)(174.61,133.94)(173.36,135.62)(172.07,137.26)(170.73,138.87)(169.35,140.44)(167.93,141.97)(166.47,143.47)(164.97,144.93)(163.44,146.35)(161.87,147.73)(160.26,149.07)(158.62,150.36)(156.94,151.61)(155.24,152.82)(153.50,153.98)(151.73,155.10)(149.93,156.16)(148.11,157.19)(146.26,158.16)(144.38,159.08)(142.48,159.96)(140.56,160.79)(138.62,161.56)(136.66,162.28)(134.68,162.96)(132.68,163.58)(130.67,164.14)(128.64,164.66)(126.60,165.12)(124.55,165.53)(122.49,165.88)(120.42,166.18)(118.35,166.43)(116.27,166.62)(114.18,166.75)(112.09,166.84)(110.00,166.86)(107.91,166.84)(105.82,166.75)(103.73,166.62)(101.65,166.43)(99.58,166.18)(97.51,165.88)(95.45,165.53)(93.40,165.12)(91.36,164.66)(89.33,164.14)(87.32,163.58)(85.32,162.96)(83.34,162.28)(81.38,161.56)(79.44,160.79)(77.52,159.96)(75.62,159.08)(73.74,158.16)(71.89,157.19)(70.07,156.16)(68.27,155.10)(66.50,153.98)(64.76,152.82)(63.06,151.61)(61.38,150.36)(59.74,149.07)(58.13,147.73)(56.56,146.35)(55.03,144.93)(53.53,143.47)(52.07,141.97)(50.65,140.44)(49.27,138.87)(47.93,137.26)(46.64,135.62)(45.39,133.94)(44.18,132.24)(43.02,130.50)(41.90,128.73)(40.84,126.93)(39.81,125.11)(38.84,123.26)(37.92,121.38)(37.04,119.48)(36.21,117.56)(35.44,115.62)(34.72,113.66)(34.04,111.68)(33.42,109.68)(32.86,107.67)(32.34,105.64)(31.88,103.60)(31.47,101.55)(31.12,99.49)(30.82,97.42)(30.57,95.35)(30.38,93.27)(30.25,91.18)(30.16,89.09)(30.14,87.00)(30.16,84.91)(30.25,82.82)(30.38,80.73)(30.57,78.65)(30.82,76.58)(31.12,74.51)(31.47,72.45)(31.88,70.40)(32.34,68.36)(32.86,66.33)(33.42,64.32)(34.04,62.32)(34.72,60.34)(35.44,58.38)(36.21,56.44)(37.04,54.52)(37.92,52.62)(38.84,50.74)(39.81,48.89)(40.84,47.07)(41.90,45.27)(43.02,43.50)(44.18,41.76)(45.39,40.06)(46.64,38.38)(47.93,36.74)(49.27,35.13)(50.65,33.56)(52.07,32.03)(53.53,30.53)(55.03,29.07)(56.56,27.65)(58.13,26.27)(59.74,24.93)(61.38,23.64)(63.06,22.39)(64.76,21.18)(66.50,20.02)(68.27,18.90)(70.07,17.84)(71.89,16.81)(73.74,15.84)(75.62,14.92)(77.52,14.04)(79.44,13.21)(81.38,12.44)(83.34,11.72)(85.32,11.04)(87.32,10.42)(89.33,9.86)(91.36,9.34)(93.40,8.88)(95.45,8.47)(97.51,8.12)(99.58,7.82)(101.65,7.57)(103.73,7.38)(105.82,7.25)(107.91,7.16)(110.00,7.14)(112.09,7.16)(114.18,7.25)(116.27,7.38)(118.35,7.57)(120.42,7.82)(122.49,8.12)(124.55,8.47)(126.60,8.88)(128.64,9.34)(130.67,9.86)(132.68,10.42)(134.68,11.04)(136.66,11.72)(138.62,12.44)(140.56,13.21)(142.48,14.04)(144.38,14.92)(146.26,15.84)(148.11,16.81)(149.93,17.84)(151.73,18.90)(153.50,20.02)(155.24,21.18)(156.94,22.39)(158.62,23.64)(160.26,24.93)(161.87,26.27)(163.44,27.65)(164.97,29.07)(166.47,30.53)(167.93,32.03)(169.35,33.56)(170.73,35.13)(172.07,36.74)(173.36,38.38)(174.61,40.06)(175.82,41.76)(176.98,43.50)(178.10,45.27)(179.16,47.07)(180.19,48.89)(181.16,50.74)(182.08,52.62)(182.96,54.52)(183.79,56.44)(184.56,58.38)(185.28,60.34)(185.96,62.32)(186.58,64.32)(187.14,66.33)(187.66,68.36)(188.12,70.40)(188.53,72.45)(188.88,74.51)(189.18,76.58)(189.43,78.65)(189.62,80.73)(189.75,82.82)(189.84,84.91)(189.86,87.00)!}%
\put(110.0,7.1){\makebox(0,0)[]{\setlength{\fboxsep}{1.3pt}\colorbox{white}{\color{muted}Jupiter}}}%
{\color{deep}\linethickness{1.5pt}\curvepts(141.50,87.00)(141.48,88.05)(141.44,89.11)(141.37,90.16)(141.27,91.21)(141.14,92.25)(140.99,93.29)(140.80,94.33)(140.59,95.37)(140.35,96.39)(140.09,97.41)(139.79,98.43)(139.47,99.43)(139.12,100.43)(138.75,101.42)(138.34,102.40)(137.92,103.36)(137.46,104.32)(136.98,105.27)(136.48,106.20)(135.95,107.12)(135.39,108.02)(134.81,108.91)(134.21,109.79)(133.58,110.65)(132.93,111.49)(132.26,112.32)(131.57,113.13)(130.85,113.92)(130.12,114.70)(129.36,115.45)(128.58,116.18)(127.79,116.90)(126.97,117.59)(126.14,118.27)(125.28,118.92)(124.41,119.55)(123.53,120.16)(122.63,120.74)(121.71,121.30)(120.78,121.84)(119.83,122.36)(118.87,122.85)(117.90,123.31)(116.91,123.76)(115.91,124.17)(114.91,124.56)(113.89,124.93)(112.86,125.26)(111.82,125.58)(110.78,125.86)(109.73,126.12)(108.67,126.35)(107.61,126.56)(106.54,126.74)(105.46,126.89)(104.39,127.01)(103.30,127.11)(102.22,127.18)(101.14,127.22)(100.05,127.23)(98.97,127.22)(97.88,127.18)(96.80,127.11)(95.72,127.01)(94.64,126.89)(93.57,126.74)(92.50,126.56)(91.44,126.35)(90.38,126.12)(89.33,125.86)(88.28,125.58)(87.25,125.26)(86.22,124.93)(85.20,124.56)(84.19,124.17)(83.20,123.76)(82.21,123.31)(81.24,122.85)(80.28,122.36)(79.33,121.84)(78.40,121.30)(77.48,120.74)(76.58,120.16)(75.69,119.55)(74.82,118.92)(73.97,118.27)(73.14,117.59)(72.32,116.90)(71.52,116.18)(70.75,115.45)(69.99,114.70)(69.25,113.92)(68.54,113.13)(67.84,112.32)(67.17,111.49)(66.52,110.65)(65.90,109.79)(65.29,108.91)(64.72,108.02)(64.16,107.12)(63.63,106.20)(63.13,105.27)(62.65,104.32)(62.19,103.36)(61.76,102.40)(61.36,101.42)(60.99,100.43)(60.64,99.43)(60.31,98.43)(60.02,97.41)(59.75,96.39)(59.51,95.37)(59.30,94.33)(59.12,93.29)(58.96,92.25)(58.84,91.21)(58.74,90.16)(58.66,89.11)(58.62,88.05)(58.61,87.00)(58.62,85.95)(58.66,84.89)(58.74,83.84)(58.84,82.79)(58.96,81.75)(59.12,80.71)(59.30,79.67)(59.51,78.63)(59.75,77.61)(60.02,76.59)(60.31,75.57)(60.64,74.57)(60.99,73.57)(61.36,72.58)(61.76,71.60)(62.19,70.64)(62.65,69.68)(63.13,68.73)(63.63,67.80)(64.16,66.88)(64.72,65.98)(65.29,65.09)(65.90,64.21)(66.52,63.35)(67.17,62.51)(67.84,61.68)(68.54,60.87)(69.25,60.08)(69.99,59.30)(70.75,58.55)(71.52,57.82)(72.32,57.10)(73.14,56.41)(73.97,55.73)(74.82,55.08)(75.69,54.45)(76.58,53.84)(77.48,53.26)(78.40,52.70)(79.33,52.16)(80.28,51.64)(81.24,51.15)(82.21,50.69)(83.20,50.24)(84.19,49.83)(85.20,49.44)(86.22,49.07)(87.25,48.74)(88.28,48.42)(89.33,48.14)(90.38,47.88)(91.44,47.65)(92.50,47.44)(93.57,47.26)(94.64,47.11)(95.72,46.99)(96.80,46.89)(97.88,46.82)(98.97,46.78)(100.05,46.77)(101.14,46.78)(102.22,46.82)(103.30,46.89)(104.39,46.99)(105.46,47.11)(106.54,47.26)(107.61,47.44)(108.67,47.65)(109.73,47.88)(110.78,48.14)(111.82,48.42)(112.86,48.74)(113.89,49.07)(114.91,49.44)(115.91,49.83)(116.91,50.24)(117.90,50.69)(118.87,51.15)(119.83,51.64)(120.78,52.16)(121.71,52.70)(122.63,53.26)(123.53,53.84)(124.41,54.45)(125.28,55.08)(126.14,55.73)(126.97,56.41)(127.79,57.10)(128.58,57.82)(129.36,58.55)(130.12,59.30)(130.85,60.08)(131.57,60.87)(132.26,61.68)(132.93,62.51)(133.58,63.35)(134.21,64.21)(134.81,65.09)(135.39,65.98)(135.95,66.88)(136.48,67.80)(136.98,68.73)(137.46,69.68)(137.92,70.64)(138.34,71.60)(138.75,72.58)(139.12,73.57)(139.47,74.57)(139.79,75.57)(140.09,76.59)(140.35,77.61)(140.59,78.63)(140.80,79.67)(140.99,80.71)(141.14,81.75)(141.27,82.79)(141.37,83.84)(141.44,84.89)(141.48,85.95)(141.50,87.00)!}%
{\color{deep}\polygon*(139.77,98.50)(138.95,91.98)(144.11,93.56)}%
{\color{deep}\linethickness{0.65pt}\Line(69.97,59.33)(47.00,48.00)}%
\put(45.0,45.0){\makebox(0,0)[]{\setlength{\fboxsep}{1.3pt}\colorbox{white}{\color{deep}Asteroid}}}%
{\color{deep}\linethickness{0.7pt}\Line(110.00,87.00)(125.64,118.65)}%
\put(125.64,118.65){\color{deep}\circle*{5}}%
\put(139.6,126.7){\makebox(0,0)[]{\setlength{\fboxsep}{1.3pt}\colorbox{white}{\color{deep}2.3 AU}}}%
{\color{orange}\linethickness{0.7pt}\Line(110.00,87.00)(100.05,127.23)}%
\put(100.05,127.23){\color{orange}\circle*{5}}%
\put(100.1,137.2){\makebox(0,0)[]{\setlength{\fboxsep}{1.3pt}\colorbox{white}{\color{orange}2.7 AU}}}%
{\color{deep}\linethickness{0.7pt}\Line(110.00,87.00)(74.47,118.65)}%
\put(74.47,118.65){\color{deep}\circle*{5}}%
\put(59.5,126.7){\makebox(0,0)[]{\setlength{\fboxsep}{1.3pt}\colorbox{white}{\color{deep}3.1 AU}}}%
\put(110.00,87.00){\color{orange}\circle*{6.3}}%
\put(110.0,77.0){\makebox(0,0)[]{\color{ink}Sun}}%
\put(238.0,180.0){\makebox(0,0)[l]{\color{ink}\textbf{B   Distance from the Sun (AU)}}}%
\put(342.0,11.0){\makebox(0,0)[]{\color{ink}Fraction of one orbital period}}%
\put(233.0,45.2){\makebox(0,0)[r]{\color{ink}$2.05$}}%
{\color{grid}\linethickness{0.45pt}\Line(238.00,45.17)(446.00,45.17)}%
\put(233.0,66.6){\makebox(0,0)[r]{\color{ink}$2.3$}}%
{\color{grid}\linethickness{0.45pt}\Line(238.00,66.64)(446.00,66.64)}%
\put(233.0,101.0){\makebox(0,0)[r]{\color{ink}$2.7$}}%
{\color{grid}\linethickness{0.45pt}\Line(238.00,101.00)(446.00,101.00)}%
\put(233.0,135.4){\makebox(0,0)[r]{\color{ink}$3.1$}}%
{\color{grid}\linethickness{0.45pt}\Line(238.00,135.36)(446.00,135.36)}%
\put(233.0,156.8){\makebox(0,0)[r]{\color{ink}$3.35$}}%
{\color{grid}\linethickness{0.45pt}\Line(238.00,156.83)(446.00,156.83)}%
\put(238.0,25.0){\makebox(0,0)[]{\color{ink}0}}%
{\color{ink}\linethickness{0.45pt}\Line(238.00,34.00)(238.00,32.00)}%
\put(290.0,25.0){\makebox(0,0)[]{\color{ink}0.25}}%
{\color{ink}\linethickness{0.45pt}\Line(290.00,34.00)(290.00,32.00)}%
\put(342.0,25.0){\makebox(0,0)[]{\color{ink}0.5}}%
{\color{ink}\linethickness{0.45pt}\Line(342.00,34.00)(342.00,32.00)}%
\put(394.0,25.0){\makebox(0,0)[]{\color{ink}0.75}}%
{\color{ink}\linethickness{0.45pt}\Line(394.00,34.00)(394.00,32.00)}%
\put(446.0,25.0){\makebox(0,0)[]{\color{ink}1}}%
{\color{ink}\linethickness{0.45pt}\Line(446.00,34.00)(446.00,32.00)}%
{\color{ink}\linethickness{0.45pt}\Line(238.00,34.00)(238.00,168.00)}%
{\color{ink}\linethickness{0.45pt}\Line(238.00,34.00)(446.00,34.00)}%
{\color{deep}\linethickness{1.55pt}\curvepts(238.00,45.34)(238.66,45.36)(239.32,45.41)(239.98,45.51)(240.64,45.64)(241.30,45.81)(241.96,46.02)(242.62,46.27)(243.28,46.55)(243.95,46.88)(244.61,47.24)(245.28,47.63)(245.94,48.06)(246.61,48.53)(247.29,49.04)(247.96,49.58)(248.64,50.15)(249.31,50.76)(249.99,51.41)(250.68,52.08)(251.36,52.80)(252.05,53.54)(252.74,54.32)(253.43,55.13)(254.13,55.97)(254.83,56.84)(255.53,57.74)(256.24,58.67)(256.95,59.64)(257.66,60.62)(258.38,61.64)(259.10,62.69)(259.83,63.76)(260.56,64.85)(261.29,65.97)(262.03,67.12)(262.77,68.28)(263.52,69.47)(264.27,70.68)(265.03,71.92)(265.79,73.17)(266.55,74.44)(267.32,75.73)(268.10,77.04)(268.88,78.36)(269.66,79.70)(270.45,81.05)(271.24,82.42)(272.04,83.80)(272.85,85.19)(273.66,86.59)(274.47,88.01)(275.30,89.43)(276.12,90.86)(276.95,92.29)(277.79,93.73)(278.63,95.18)(279.48,96.63)(280.33,98.09)(281.19,99.54)(282.05,101.00)(282.92,102.46)(283.80,103.91)(284.68,105.37)(285.57,106.82)(286.46,108.27)(287.35,109.71)(288.25,111.14)(289.16,112.57)(290.07,113.99)(290.99,115.41)(291.92,116.81)(292.84,118.20)(293.78,119.58)(294.72,120.95)(295.66,122.30)(296.61,123.64)(297.56,124.96)(298.52,126.27)(299.48,127.56)(300.45,128.83)(301.43,130.08)(302.40,131.32)(303.39,132.53)(304.37,133.72)(305.36,134.88)(306.36,136.03)(307.36,137.15)(308.36,138.24)(309.37,139.31)(310.38,140.36)(311.40,141.38)(312.42,142.36)(313.44,143.33)(314.47,144.26)(315.50,145.16)(316.53,146.03)(317.57,146.87)(318.61,147.68)(319.65,148.46)(320.69,149.20)(321.74,149.92)(322.79,150.59)(323.85,151.24)(324.90,151.85)(325.96,152.42)(327.02,152.96)(328.08,153.47)(329.14,153.94)(330.21,154.37)(331.28,154.76)(332.35,155.12)(333.41,155.45)(334.49,155.73)(335.56,155.98)(336.63,156.19)(337.70,156.36)(338.78,156.49)(339.85,156.59)(340.93,156.64)(342.00,156.66)(343.07,156.64)(344.15,156.59)(345.22,156.49)(346.30,156.36)(347.37,156.19)(348.44,155.98)(349.51,155.73)(350.59,155.45)(351.65,155.12)(352.72,154.76)(353.79,154.37)(354.86,153.94)(355.92,153.47)(356.98,152.96)(358.04,152.42)(359.10,151.85)(360.15,151.24)(361.21,150.59)(362.26,149.92)(363.31,149.20)(364.35,148.46)(365.39,147.68)(366.43,146.87)(367.47,146.03)(368.50,145.16)(369.53,144.26)(370.56,143.33)(371.58,142.36)(372.60,141.38)(373.62,140.36)(374.63,139.31)(375.64,138.24)(376.64,137.15)(377.64,136.03)(378.64,134.88)(379.63,133.72)(380.61,132.53)(381.60,131.32)(382.57,130.08)(383.55,128.83)(384.52,127.56)(385.48,126.27)(386.44,124.96)(387.39,123.64)(388.34,122.30)(389.28,120.95)(390.22,119.58)(391.16,118.20)(392.08,116.81)(393.01,115.41)(393.93,113.99)(394.84,112.57)(395.75,111.14)(396.65,109.71)(397.54,108.27)(398.43,106.82)(399.32,105.37)(400.20,103.91)(401.08,102.46)(401.95,101.00)(402.81,99.54)(403.67,98.09)(404.52,96.63)(405.37,95.18)(406.21,93.73)(407.05,92.29)(407.88,90.86)(408.70,89.43)(409.53,88.01)(410.34,86.59)(411.15,85.19)(411.96,83.80)(412.76,82.42)(413.55,81.05)(414.34,79.70)(415.12,78.36)(415.90,77.04)(416.68,75.73)(417.45,74.44)(418.21,73.17)(418.97,71.92)(419.73,70.68)(420.48,69.47)(421.23,68.28)(421.97,67.12)(422.71,65.97)(423.44,64.85)(424.17,63.76)(424.90,62.69)(425.62,61.64)(426.34,60.62)(427.05,59.64)(427.76,58.67)(428.47,57.74)(429.17,56.84)(429.87,55.97)(430.57,55.13)(431.26,54.32)(431.95,53.54)(432.64,52.80)(433.32,52.08)(434.01,51.41)(434.69,50.76)(435.36,50.15)(436.04,49.58)(436.71,49.04)(437.39,48.53)(438.06,48.06)(438.72,47.63)(439.39,47.24)(440.05,46.88)(440.72,46.55)(441.38,46.27)(442.04,46.02)(442.70,45.81)(443.36,45.64)(444.02,45.51)(444.68,45.41)(445.34,45.36)(446.00,45.34)!}%
\put(261.73,66.64){\color{deep}\circle*{5.3}}%
\put(422.27,66.64){\color{deep}\circle*{5.3}}%
\put(422.27,66.64){\color{white}\circle*{2.8}}%
\put(282.05,101.00){\color{orange}\circle*{5.3}}%
\put(401.95,101.00){\color{orange}\circle*{5.3}}%
\put(401.95,101.00){\color{white}\circle*{2.8}}%
\put(305.77,135.36){\color{deep}\circle*{5.3}}%
\put(378.23,135.36){\color{deep}\circle*{5.3}}%
\put(378.23,135.36){\color{white}\circle*{2.8}}%
\put(315.0,76.9){\makebox(0,0)[]{\color{muted}Outward}}%
\put(373.2,76.9){\makebox(0,0)[]{\color{muted}Inward}}%
\end{picture}\endgroup}
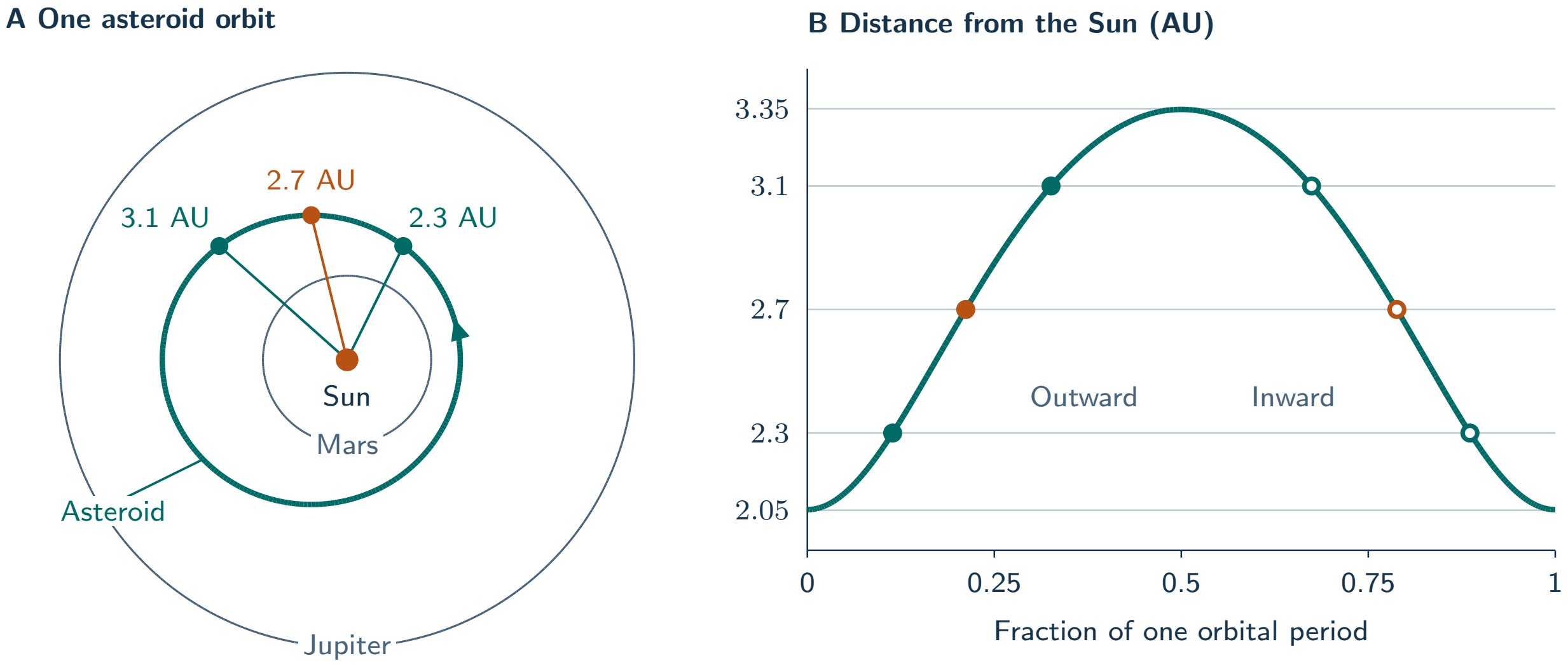
\capfig{fig:orbit}{\textbf{One orbit samples three solar distances.} A shows an illustrative ellipse with the Sun at one focus. The gray circles mark the mean orbital scales of Mars and Jupiter. The asteroid travels from 2.05 to \(3.35\,\AU\). B shows the same orbit in time. Filled and open dots mark the outward and inward crossings of the three radii used in \(K_c\). The example uses an ellipse with semimajor axis \(2.7\,\AU\) and eccentricity 0.24. OpenAI Codex assisted with the plotting code.}

\finding{\textbf{A numerical example.} Suppose the inferred inward pull exceeds the local Newtonian value by \(4\), \(10\) and \(6\) parts in ten billion at \(2.3\), \(2.7\) and \(3.1\,\AU\), respectively. The fractions at 2.3 and 3.1 AU average to \(5\) in these units. The central contrast is therefore \([10-(4+6)/2]\ee{-10}=5\ee{-10}\). Each acceleration has its \emph{own} Newtonian denominator. Averaging the accelerations themselves would give a nonzero contrast even for Newton's law.}

Figure~\ref{fig:front} illustrates the contrast and the cost in precision of fitting other effects. Any linear trend in \(\Delta\) cancels from \(K_h\). For a smooth profile, Taylor expansion gives \(K_h(r)=-h^2\Delta''(r)/2+O(h^4)\), where primes denote radial derivatives and the omitted terms start at fourth order in \(h\). This explains why the contrast measures bending of the profile. We use the exact finite difference in Eq.~\eqref{eq:K} throughout.

\figplot{\begingroup\setlength{\unitlength}{1pt}\sffamily\fontsize{8.4}{9.1}\selectfont\color{ink}%
\begin{picture}(458,130)%
\put(28.0,123.0){\makebox(0,0)[l]{\color{ink}\textbf{A   Example of a peak in $\Delta(r)$}}}%
\put(119.0,6.0){\makebox(0,0)[]{\color{ink}Solar distance (AU)}}%
\put(23.0,29.0){\makebox(0,0)[r]{\color{ink}$0$}}%
{\color{ink}\linethickness{0.45pt}\Line(28.00,29.00)(210.00,29.00)}%
\put(23.0,66.3){\makebox(0,0)[r]{\color{ink}$0.5$}}%
{\color{grid}\linethickness{0.45pt}\Line(28.00,66.27)(210.00,66.27)}%
\put(23.0,103.5){\makebox(0,0)[r]{\color{ink}$1$}}%
{\color{grid}\linethickness{0.45pt}\Line(28.00,103.55)(210.00,103.55)}%
\put(28.0,20.0){\makebox(0,0)[]{\color{ink}2.1}}%
{\color{ink}\linethickness{0.45pt}\Line(28.00,29.00)(28.00,27.00)}%
\put(58.3,20.0){\makebox(0,0)[]{\color{ink}2.3}}%
{\color{ink}\linethickness{0.45pt}\Line(58.33,29.00)(58.33,27.00)}%
\put(88.7,20.0){\makebox(0,0)[]{\color{ink}2.5}}%
{\color{ink}\linethickness{0.45pt}\Line(88.67,29.00)(88.67,27.00)}%
\put(119.0,20.0){\makebox(0,0)[]{\color{ink}2.7}}%
{\color{ink}\linethickness{0.45pt}\Line(119.00,29.00)(119.00,27.00)}%
\put(149.3,20.0){\makebox(0,0)[]{\color{ink}2.9}}%
{\color{ink}\linethickness{0.45pt}\Line(149.33,29.00)(149.33,27.00)}%
\put(179.7,20.0){\makebox(0,0)[]{\color{ink}3.1}}%
{\color{ink}\linethickness{0.45pt}\Line(179.67,29.00)(179.67,27.00)}%
\put(210.0,20.0){\makebox(0,0)[]{\color{ink}3.3}}%
{\color{ink}\linethickness{0.45pt}\Line(210.00,29.00)(210.00,27.00)}%
{\color{ink}\linethickness{0.45pt}\Line(28.00,29.00)(28.00,111.00)}%
{\color{ink}\linethickness{0.45pt}\Line(28.00,29.00)(210.00,29.00)}%
{\color{deep}\linethickness{1.45pt}\curvepts(28.00,29.83)(29.52,29.96)(31.03,30.11)(32.55,30.28)(34.07,30.48)(35.58,30.70)(37.10,30.95)(38.62,31.23)(40.13,31.54)(41.65,31.89)(43.17,32.28)(44.68,32.71)(46.20,33.18)(47.72,33.71)(49.23,34.29)(50.75,34.93)(52.27,35.63)(53.78,36.39)(55.30,37.22)(56.82,38.12)(58.33,39.09)(59.85,40.14)(61.37,41.26)(62.88,42.47)(64.40,43.75)(65.92,45.12)(67.43,46.57)(68.95,48.11)(70.47,49.73)(71.98,51.42)(73.50,53.20)(75.02,55.05)(76.53,56.98)(78.05,58.97)(79.57,61.02)(81.08,63.13)(82.60,65.29)(84.12,67.48)(85.63,69.71)(87.15,71.96)(88.67,74.21)(90.18,76.47)(91.70,78.72)(93.22,80.94)(94.73,83.13)(96.25,85.27)(97.77,87.35)(99.28,89.35)(100.80,91.27)(102.32,93.08)(103.83,94.79)(105.35,96.37)(106.87,97.81)(108.38,99.12)(109.90,100.27)(111.42,101.25)(112.93,102.07)(114.45,102.71)(115.97,103.17)(117.48,103.45)(119.00,103.55)(120.52,103.45)(122.03,103.17)(123.55,102.71)(125.07,102.07)(126.58,101.25)(128.10,100.27)(129.62,99.12)(131.13,97.81)(132.65,96.37)(134.17,94.79)(135.68,93.08)(137.20,91.27)(138.72,89.35)(140.23,87.35)(141.75,85.27)(143.27,83.13)(144.78,80.94)(146.30,78.72)(147.82,76.47)(149.33,74.21)(150.85,71.96)(152.37,69.71)(153.88,67.48)(155.40,65.29)(156.92,63.13)(158.43,61.02)(159.95,58.97)(161.47,56.98)(162.98,55.05)(164.50,53.20)(166.02,51.42)(167.53,49.73)(169.05,48.11)(170.57,46.57)(172.08,45.12)(173.60,43.75)(175.12,42.47)(176.63,41.26)(178.15,40.14)(179.67,39.09)(181.18,38.12)(182.70,37.22)(184.22,36.39)(185.73,35.63)(187.25,34.93)(188.77,34.29)(190.28,33.71)(191.80,33.18)(193.32,32.71)(194.83,32.28)(196.35,31.89)(197.87,31.54)(199.38,31.23)(200.90,30.95)(202.42,30.70)(203.93,30.48)(205.45,30.28)(206.97,30.11)(208.48,29.96)(210.00,29.83)!}%
{\color{muted}\linethickness{0.9pt}\Line(58.33,39.09)(179.67,39.09)}%
{\color{orange}\linethickness{1.45pt}\Line(119.00,39.09)(119.00,103.55)}%
\put(58.33,39.09){\color{orange}\circle*{4.5}}%
\put(119.00,103.55){\color{orange}\circle*{4.5}}%
\put(179.67,39.09){\color{orange}\circle*{4.5}}%
\put(124.0,64.8){\makebox(0,0)[l]{\setlength{\fboxsep}{1.3pt}\colorbox{white}{\color{orange}$K_c$}}}%
\put(207.0,93.9){\makebox(0,0)[r]{\setlength{\fboxsep}{1.3pt}\colorbox{white}{\color{deep}Unit peak}}}%
\put(238.0,123.0){\makebox(0,0)[l]{\color{ink}\textbf{B   Standard error of $K_c$}}}%
\put(384.0,6.0){\makebox(0,0)[]{\color{ink}Standard error ($10^{-10}$)}}%
{\color{grid}\linethickness{0.45pt}\Line(329.00,28.00)(329.00,108.00)}%
\put(329.0,19.0){\makebox(0,0)[]{\color{ink}0}}%
{\color{grid}\linethickness{0.45pt}\Line(357.00,28.00)(357.00,108.00)}%
\put(357.0,19.0){\makebox(0,0)[]{\color{ink}1}}%
{\color{grid}\linethickness{0.45pt}\Line(385.00,28.00)(385.00,108.00)}%
\put(385.0,19.0){\makebox(0,0)[]{\color{ink}2}}%
{\color{grid}\linethickness{0.45pt}\Line(413.00,28.00)(413.00,108.00)}%
\put(413.0,19.0){\makebox(0,0)[]{\color{ink}3}}%
{\color{grid}\linethickness{0.45pt}\Line(441.00,28.00)(441.00,108.00)}%
\put(441.0,19.0){\makebox(0,0)[]{\color{ink}4}}%
\put(238.0,99.0){\makebox(0,0)[l]{\color{muted}No adjustments}}%
{\color{muted}\linethickness{6.6pt}\Line(329.00,99.00)(335.25,99.00)}%
\put(339.2,99.0){\makebox(0,0)[l]{\setlength{\fboxsep}{1.3pt}\colorbox{white}{\color{muted}0.22}}}%
\put(238.0,79.0){\makebox(0,0)[l]{\color{muted}Fit orbits}}%
{\color{muted}\linethickness{6.6pt}\Line(329.00,79.00)(362.97,79.00)}%
\put(367.0,79.0){\makebox(0,0)[l]{\setlength{\fboxsep}{1.3pt}\colorbox{white}{\color{muted}1.21}}}%
\put(238.0,59.0){\makebox(0,0)[l]{\color{muted}Fit individual effects}}%
{\color{muted}\linethickness{6.6pt}\Line(329.00,59.00)(431.14,59.00)}%
\put(435.1,59.0){\makebox(0,0)[l]{\setlength{\fboxsep}{1.3pt}\colorbox{white}{\color{muted}3.65}}}%
\put(238.0,39.0){\makebox(0,0)[l]{\color{deep}Fit all effects}}%
{\color{deep}\linethickness{6.6pt}\Line(329.00,39.00)(432.23,39.00)}%
\put(436.2,39.0){\makebox(0,0)[l]{\setlength{\fboxsep}{1.3pt}\colorbox{white}{\color{deep}3.69}}}%
\end{picture}\endgroup}
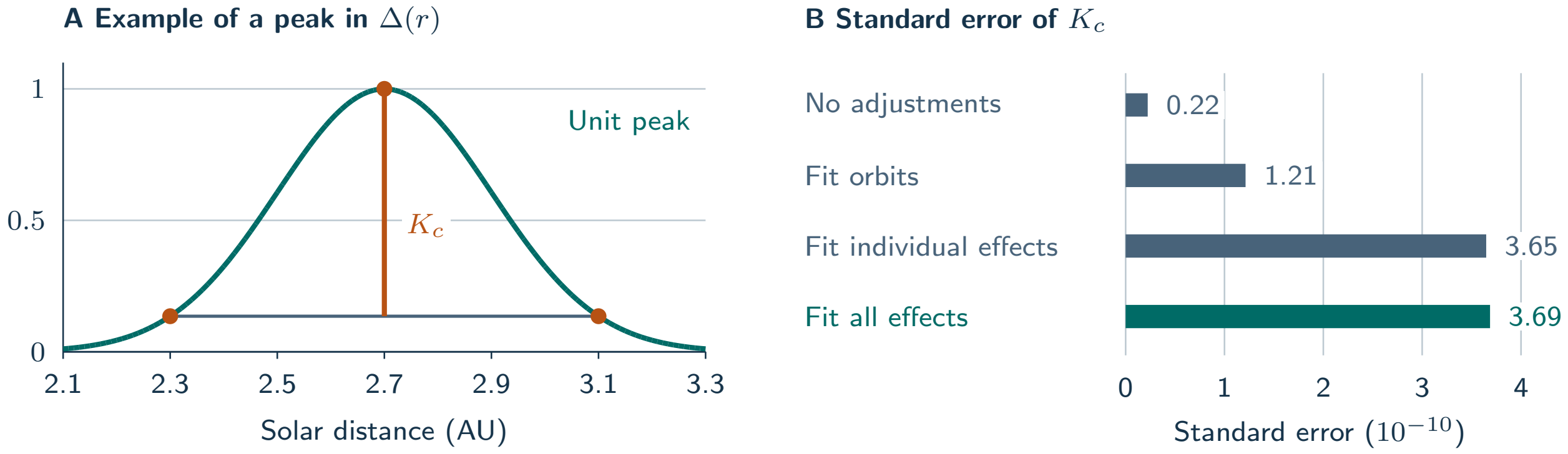
\capfig{fig:front}{\textbf{Measuring a peak after refitting the orbits.} A shows a hypothetical excess scaled to one at its peak. The orange segment is \(K_c\) in units of the peak height. B shows the formal standard error of \(K_c\), the spread expected in repeated measurements under the assumed error model. We first hold the orbits fixed, then fit starting positions and velocities, additional effects specific to each asteroid, and quantities shared by all orbits (Section~\ref{sec:checks}). OpenAI Codex assisted with the plotting code.}

\subsection{Which radial features can the orbits resolve?}\label{sec:basis}
Every asteroid responds to the force along its entire path. To infer a continuous profile from these paths, we place overlapping bell-shaped curves, or Gaussians, at regular distances from the Sun. We fit the height of each curve independently, allowing either sign.

Let \(m\) be the number of curves, \(c_j\) the center of curve \(j\), \(w\) its standard deviation in distance and \(b_j\) its dimensionless amplitude. The unit-height functions \(F_j\) form our radial basis. For the reference fit,
\begin{equation}\label{eq:basis}
 \begin{aligned}
 \Delta(r)&=\sum_{j=1}^{m} b_j F_j(r),\qquad
 F_j(r)=\exp\!\left[-\frac{(r-c_j)^2}{2w^2}\right],\\
 c_j&=[1.7+0.2(j-1)]\,\AU,\qquad w=0.20\,\AU,\qquad m=11 .
 \end{aligned}
\end{equation}
The sixth curve peaks at \(2.7\,\AU\). Several nearby curves also contribute there, so \(b_6\), the height of that one component, generally differs from both the total fraction \(\Delta(r_c)\) and the contrast \(K_c\).

\lead{Width, spacing and choice of neighbors}At a distance \(w\) from its center, a Gaussian falls to 61\% of its peak. The spacing \(c_{j+1}-c_j\) sets how frequently we place a new curve. Both are \(0.20\,\AU\) here. Changing either requires a new fit. In contrast, the distance \(h\) to each neighbor can be chosen after fitting the profile.

\lead{Weighted sums and contrasts}Choose \(N\) distances \(r_1,\ldots,r_N\). Multiply each fractional excess \(\Delta(r_k)\) by a fixed number \(a_k\), called its weight, and add the results. This weighted sum is a \emph{linear combination}. A \emph{linear contrast} is the special case in which the weights sum to zero,
\[
 C=\sum_{k=1}^{N}a_k\Delta(r_k),\qquad \sum_{k=1}^{N}a_k=0 .
\]
For \(D(r)\) the weights are \(+1\) at \(r\) and \(-1\) at \(r_c\). For \(K_c\) they are \(-\tfrac12,+1,-\tfrac12\) at \(2.3\), \(2.7\) and \(3.1\,\AU\), respectively. Adding the same fraction \(u\) at every distance changes \(C\) by \(u\sum_k a_k=0\). This is why both contrasts are insensitive to the fitted solar mass scale.

We report \(K\) only where the center and both neighbors lie within the range of curve centers, giving \(2.1\) to \(3.3\,\AU\) for the reference fit. Adding six outer curves extends the last center to \(4.9\,\AU\) and lets us evaluate \(K\) out to \(4.5\,\AU\).

Figure~\ref{fig:coverage} shows why precision falls so rapidly in the outer belt.

\figplot{\begingroup\setlength{\unitlength}{1pt}\sffamily\fontsize{8.4}{9.1}\selectfont\color{ink}%
\begin{picture}(458,152)%
\put(30.0,142.0){\makebox(0,0)[l]{\color{ink}\textbf{A   Asteroids seen on both sides}}}%
\put(122.5,7.0){\makebox(0,0)[]{\color{ink}Solar distance (AU)}}%
\put(25.0,30.0){\makebox(0,0)[r]{\color{ink}$0$}}%
{\color{ink}\linethickness{0.45pt}\Line(30.00,30.00)(215.00,30.00)}%
\put(25.0,53.8){\makebox(0,0)[r]{\color{ink}$500$}}%
{\color{grid}\linethickness{0.45pt}\Line(30.00,53.81)(215.00,53.81)}%
\put(25.0,77.6){\makebox(0,0)[r]{\color{ink}$1000$}}%
{\color{grid}\linethickness{0.45pt}\Line(30.00,77.62)(215.00,77.62)}%
\put(25.0,101.4){\makebox(0,0)[r]{\color{ink}$1500$}}%
{\color{grid}\linethickness{0.45pt}\Line(30.00,101.43)(215.00,101.43)}%
\put(25.0,125.2){\makebox(0,0)[r]{\color{ink}$2000$}}%
{\color{grid}\linethickness{0.45pt}\Line(30.00,125.24)(215.00,125.24)}%
\put(30.0,21.0){\makebox(0,0)[]{\color{ink}1.5}}%
{\color{ink}\linethickness{0.45pt}\Line(30.00,30.00)(30.00,28.00)}%
\put(76.2,21.0){\makebox(0,0)[]{\color{ink}2.5}}%
{\color{ink}\linethickness{0.45pt}\Line(76.25,30.00)(76.25,28.00)}%
\put(122.5,21.0){\makebox(0,0)[]{\color{ink}3.5}}%
{\color{ink}\linethickness{0.45pt}\Line(122.50,30.00)(122.50,28.00)}%
\put(168.8,21.0){\makebox(0,0)[]{\color{ink}4.5}}%
{\color{ink}\linethickness{0.45pt}\Line(168.75,30.00)(168.75,28.00)}%
\put(215.0,21.0){\makebox(0,0)[]{\color{ink}5.5}}%
{\color{ink}\linethickness{0.45pt}\Line(215.00,30.00)(215.00,28.00)}%
{\color{ink}\linethickness{0.45pt}\Line(30.00,30.00)(30.00,130.00)}%
{\color{ink}\linethickness{0.45pt}\Line(30.00,30.00)(215.00,30.00)}%
{\color{pale}\polygon*(30.00,30.00)(30.00,44.38)(31.16,45.62)(32.31,46.95)(33.47,48.71)(34.63,49.76)(35.78,52.38)(36.94,55.33)(38.09,58.33)(39.25,59.71)(40.41,61.29)(41.56,63.38)(42.72,65.19)(43.88,67.52)(45.03,70.76)(46.19,74.14)(47.34,77.52)(48.50,80.19)(49.66,82.67)(50.81,84.33)(51.97,86.52)(53.12,89.48)(54.28,92.71)(55.44,94.62)(56.59,97.48)(57.75,99.43)(58.91,100.95)(60.06,103.43)(61.22,105.48)(62.38,107.57)(63.53,109.48)(64.69,111.29)(65.84,112.81)(67.00,114.29)(68.16,115.71)(69.31,116.38)(70.47,117.95)(71.62,119.00)(72.78,119.62)(73.94,120.71)(75.09,121.38)(76.25,122.05)(77.41,122.67)(78.56,122.57)(79.72,123.24)(80.88,123.43)(82.03,123.57)(83.19,123.62)(84.34,124.05)(85.50,124.38)(86.66,124.48)(87.81,125.57)(88.97,126.38)(90.12,126.62)(91.28,126.52)(92.44,126.14)(93.59,126.14)(94.75,124.33)(95.91,123.00)(97.06,120.62)(98.22,118.29)(99.38,116.05)(100.53,113.38)(101.69,110.67)(102.84,108.10)(104.00,105.00)(105.16,102.29)(106.31,99.81)(107.47,96.67)(108.63,94.05)(109.78,91.43)(110.94,88.48)(112.09,85.71)(113.25,83.10)(114.41,80.81)(115.56,78.14)(116.72,76.10)(117.88,73.67)(119.03,70.76)(120.19,68.33)(121.34,65.95)(122.50,63.62)(123.66,61.52)(124.81,59.24)(125.97,57.14)(127.12,55.33)(128.28,53.43)(129.44,51.81)(130.59,49.86)(131.75,47.86)(132.91,46.48)(134.06,45.10)(135.22,43.71)(136.38,42.33)(137.53,41.29)(138.69,40.38)(139.84,39.86)(141.00,39.00)(142.16,38.05)(143.31,37.05)(144.47,36.00)(145.62,35.52)(146.78,35.24)(147.94,34.76)(149.09,34.19)(150.25,33.67)(151.41,33.29)(152.56,32.95)(153.72,32.71)(154.88,32.57)(156.03,32.52)(157.19,32.48)(158.34,32.38)(159.50,32.24)(160.66,32.29)(161.81,32.19)(162.97,32.10)(164.13,32.00)(165.28,31.86)(166.44,31.81)(167.59,31.71)(168.75,31.76)(169.91,31.71)(171.06,31.67)(172.22,31.71)(173.37,31.71)(174.53,31.76)(175.69,31.76)(176.84,31.76)(178.00,31.67)(179.16,31.76)(180.31,32.00)(181.47,32.00)(182.63,32.24)(183.78,32.57)(184.94,33.14)(186.09,33.33)(187.25,33.67)(188.41,34.24)(189.56,34.86)(190.72,35.33)(191.88,35.71)(193.03,36.33)(194.19,37.29)(195.34,38.29)(196.50,38.95)(197.66,39.33)(198.81,39.86)(199.97,40.52)(201.12,40.90)(202.28,41.57)(203.44,42.38)(204.59,42.76)(205.75,43.14)(206.91,43.52)(208.06,43.38)(209.22,43.33)(210.38,43.33)(211.53,42.90)(212.69,42.67)(213.84,42.05)(215.00,41.62)(215.00,30.00)}%
{\color{deep}\linethickness{1.15pt}\curvepts(30.00,44.38)(31.16,45.62)(32.31,46.95)(33.47,48.71)(34.63,49.76)(35.78,52.38)(36.94,55.33)(38.09,58.33)(39.25,59.71)(40.41,61.29)(41.56,63.38)(42.72,65.19)(43.88,67.52)(45.03,70.76)(46.19,74.14)(47.34,77.52)(48.50,80.19)(49.66,82.67)(50.81,84.33)(51.97,86.52)(53.12,89.48)(54.28,92.71)(55.44,94.62)(56.59,97.48)(57.75,99.43)(58.91,100.95)(60.06,103.43)(61.22,105.48)(62.38,107.57)(63.53,109.48)(64.69,111.29)(65.84,112.81)(67.00,114.29)(68.16,115.71)(69.31,116.38)(70.47,117.95)(71.62,119.00)(72.78,119.62)(73.94,120.71)(75.09,121.38)(76.25,122.05)(77.41,122.67)(78.56,122.57)(79.72,123.24)(80.88,123.43)(82.03,123.57)(83.19,123.62)(84.34,124.05)(85.50,124.38)(86.66,124.48)(87.81,125.57)(88.97,126.38)(90.12,126.62)(91.28,126.52)(92.44,126.14)(93.59,126.14)(94.75,124.33)(95.91,123.00)(97.06,120.62)(98.22,118.29)(99.38,116.05)(100.53,113.38)(101.69,110.67)(102.84,108.10)(104.00,105.00)(105.16,102.29)(106.31,99.81)(107.47,96.67)(108.63,94.05)(109.78,91.43)(110.94,88.48)(112.09,85.71)(113.25,83.10)(114.41,80.81)(115.56,78.14)(116.72,76.10)(117.88,73.67)(119.03,70.76)(120.19,68.33)(121.34,65.95)(122.50,63.62)(123.66,61.52)(124.81,59.24)(125.97,57.14)(127.12,55.33)(128.28,53.43)(129.44,51.81)(130.59,49.86)(131.75,47.86)(132.91,46.48)(134.06,45.10)(135.22,43.71)(136.38,42.33)(137.53,41.29)(138.69,40.38)(139.84,39.86)(141.00,39.00)(142.16,38.05)(143.31,37.05)(144.47,36.00)(145.62,35.52)(146.78,35.24)(147.94,34.76)(149.09,34.19)(150.25,33.67)(151.41,33.29)(152.56,32.95)(153.72,32.71)(154.88,32.57)(156.03,32.52)(157.19,32.48)(158.34,32.38)(159.50,32.24)(160.66,32.29)(161.81,32.19)(162.97,32.10)(164.13,32.00)(165.28,31.86)(166.44,31.81)(167.59,31.71)(168.75,31.76)(169.91,31.71)(171.06,31.67)(172.22,31.71)(173.37,31.71)(174.53,31.76)(175.69,31.76)(176.84,31.76)(178.00,31.67)(179.16,31.76)(180.31,32.00)(181.47,32.00)(182.63,32.24)(183.78,32.57)(184.94,33.14)(186.09,33.33)(187.25,33.67)(188.41,34.24)(189.56,34.86)(190.72,35.33)(191.88,35.71)(193.03,36.33)(194.19,37.29)(195.34,38.29)(196.50,38.95)(197.66,39.33)(198.81,39.86)(199.97,40.52)(201.12,40.90)(202.28,41.57)(203.44,42.38)(204.59,42.76)(205.75,43.14)(206.91,43.52)(208.06,43.38)(209.22,43.33)(210.38,43.33)(211.53,42.90)(212.69,42.67)(213.84,42.05)(215.00,41.62)!}%
\put(85.50,124.38){\color{orange}\circle*{4}}%
\put(99.5,119.4){\makebox(0,0)[l]{\setlength{\fboxsep}{1.3pt}\colorbox{white}{\color{orange}1,982}}}%
\put(168.75,31.76){\color{orange}\circle*{4}}%
\put(182.8,41.8){\makebox(0,0)[l]{\setlength{\fboxsep}{1.3pt}\colorbox{white}{\color{orange}37}}}%
{\color{orange}\linethickness{2.4pt}\Line(30.00,30.00)(37.68,30.00)}%
\put(40.6,39.0){\makebox(0,0)[]{\color{orange}Mars}}%
{\color{orange}\linethickness{2.4pt}\Line(189.62,30.00)(212.90,30.00)}%
\put(201.3,51.0){\makebox(0,0)[]{\color{orange}Jupiter}}%
\put(257.0,142.0){\makebox(0,0)[l]{\color{ink}\textbf{B   Standard error of $K(r)$ ($10^{-10}$)}}}%
\put(352.5,7.0){\makebox(0,0)[]{\color{ink}Central radius (AU)}}%
\put(252.0,30.0){\makebox(0,0)[r]{\color{ink}$2$}}%
{\color{grid}\linethickness{0.45pt}\Line(257.00,30.00)(448.00,30.00)}%
\put(252.0,50.6){\makebox(0,0)[r]{\color{ink}$5$}}%
{\color{grid}\linethickness{0.45pt}\Line(257.00,50.62)(448.00,50.62)}%
\put(252.0,66.2){\makebox(0,0)[r]{\color{ink}$10$}}%
{\color{grid}\linethickness{0.45pt}\Line(257.00,66.23)(448.00,66.23)}%
\put(252.0,81.8){\makebox(0,0)[r]{\color{ink}$20$}}%
{\color{grid}\linethickness{0.45pt}\Line(257.00,81.83)(448.00,81.83)}%
\put(252.0,102.5){\makebox(0,0)[r]{\color{ink}$50$}}%
{\color{grid}\linethickness{0.45pt}\Line(257.00,102.45)(448.00,102.45)}%
\put(252.0,118.1){\makebox(0,0)[r]{\color{ink}$100$}}%
{\color{grid}\linethickness{0.45pt}\Line(257.00,118.06)(448.00,118.06)}%
\put(257.0,21.0){\makebox(0,0)[]{\color{ink}2.1}}%
{\color{ink}\linethickness{0.45pt}\Line(257.00,30.00)(257.00,28.00)}%
\put(304.8,21.0){\makebox(0,0)[]{\color{ink}2.7}}%
{\color{ink}\linethickness{0.45pt}\Line(304.75,30.00)(304.75,28.00)}%
\put(352.5,21.0){\makebox(0,0)[]{\color{ink}3.3}}%
{\color{ink}\linethickness{0.45pt}\Line(352.50,30.00)(352.50,28.00)}%
\put(400.2,21.0){\makebox(0,0)[]{\color{ink}3.9}}%
{\color{ink}\linethickness{0.45pt}\Line(400.25,30.00)(400.25,28.00)}%
\put(448.0,21.0){\makebox(0,0)[]{\color{ink}4.5}}%
{\color{ink}\linethickness{0.45pt}\Line(448.00,30.00)(448.00,28.00)}%
{\color{ink}\linethickness{0.45pt}\Line(257.00,30.00)(257.00,130.00)}%
{\color{ink}\linethickness{0.45pt}\Line(257.00,30.00)(448.00,30.00)}%
{\color{deep}\linethickness{1.15pt}\curvepts(257.00,33.51)(257.80,34.49)(258.59,35.44)(259.39,36.34)(260.18,37.17)(260.98,37.92)(261.77,38.58)(262.57,39.14)(263.37,39.62)(264.16,40.00)(264.96,40.29)(265.75,40.48)(266.55,40.59)(267.35,40.61)(268.14,40.55)(268.94,40.41)(269.73,40.20)(270.53,39.92)(271.32,39.60)(272.12,39.22)(272.92,38.82)(273.71,38.39)(274.51,37.97)(275.30,37.56)(276.10,37.19)(276.90,36.88)(277.69,36.63)(278.49,36.47)(279.28,36.40)(280.08,36.43)(280.88,36.55)(281.67,36.75)(282.47,37.03)(283.26,37.36)(284.06,37.73)(284.85,38.13)(285.65,38.54)(286.45,38.95)(287.24,39.35)(288.04,39.73)(288.83,40.09)(289.63,40.43)(290.43,40.75)(291.22,41.03)(292.02,41.29)(292.81,41.53)(293.61,41.75)(294.40,41.95)(295.20,42.13)(296.00,42.29)(296.79,42.44)(297.59,42.59)(298.38,42.72)(299.18,42.85)(299.98,42.98)(300.77,43.10)(301.57,43.23)(302.36,43.36)(303.16,43.49)(303.95,43.63)(304.75,43.79)(305.55,43.95)(306.34,44.13)(307.14,44.32)(307.93,44.53)(308.73,44.75)(309.52,44.98)(310.32,45.22)(311.12,45.46)(311.91,45.72)(312.71,45.98)(313.50,46.24)(314.30,46.51)(315.10,46.78)(315.89,47.05)(316.69,47.33)(317.48,47.62)(318.28,47.93)(319.07,48.24)(319.87,48.58)(320.67,48.93)(321.46,49.30)(322.26,49.69)(323.05,50.09)(323.85,50.51)(324.65,50.93)(325.44,51.37)(326.24,51.79)(327.03,52.22)(327.83,52.63)(328.62,53.02)(329.42,53.40)(330.22,53.75)(331.01,54.09)(331.81,54.40)(332.60,54.70)(333.40,54.99)(334.20,55.28)(334.99,55.56)(335.79,55.86)(336.58,56.17)(337.38,56.50)(338.18,56.86)(338.97,57.25)(339.77,57.68)(340.56,58.13)(341.36,58.60)(342.15,59.10)(342.95,59.62)(343.75,60.15)(344.54,60.68)(345.34,61.21)(346.13,61.74)(346.93,62.27)(347.73,62.79)(348.52,63.30)(349.32,63.81)(350.11,64.32)(350.91,64.82)(351.70,65.33)(352.50,65.85)(353.30,66.37)(354.09,66.90)(354.89,67.44)(355.68,67.98)(356.48,68.53)(357.27,69.09)(358.07,69.64)(358.87,70.19)(359.66,70.75)(360.46,71.29)(361.25,71.84)(362.05,72.38)(362.85,72.92)(363.64,73.48)(364.44,74.04)(365.23,74.61)(366.03,75.21)(366.82,75.83)(367.62,76.48)(368.42,77.16)(369.21,77.87)(370.01,78.60)(370.80,79.36)(371.60,80.12)(372.40,80.89)(373.19,81.66)(373.99,82.41)(374.78,83.15)(375.58,83.85)(376.38,84.53)(377.17,85.17)(377.97,85.77)(378.76,86.34)(379.56,86.87)(380.35,87.37)(381.15,87.85)(381.95,88.32)(382.74,88.79)(383.54,89.27)(384.33,89.78)(385.13,90.32)(385.93,90.91)(386.72,91.56)(387.52,92.26)(388.31,93.04)(389.11,93.87)(389.90,94.75)(390.70,95.68)(391.50,96.64)(392.29,97.61)(393.09,98.58)(393.88,99.55)(394.68,100.49)(395.48,101.41)(396.27,102.28)(397.07,103.10)(397.86,103.87)(398.66,104.59)(399.45,105.24)(400.25,105.83)(401.05,106.36)(401.84,106.83)(402.64,107.23)(403.43,107.58)(404.23,107.88)(405.02,108.12)(405.82,108.32)(406.62,108.49)(407.41,108.63)(408.21,108.75)(409.00,108.86)(409.80,108.98)(410.60,109.12)(411.39,109.28)(412.19,109.49)(412.98,109.74)(413.78,110.06)(414.58,110.43)(415.37,110.87)(416.17,111.36)(416.96,111.90)(417.76,112.49)(418.55,113.10)(419.35,113.74)(420.15,114.38)(420.94,115.02)(421.74,115.64)(422.53,116.24)(423.33,116.80)(424.12,117.33)(424.92,117.82)(425.72,118.26)(426.51,118.65)(427.31,118.99)(428.10,119.29)(428.90,119.55)(429.70,119.76)(430.49,119.95)(431.29,120.10)(432.08,120.24)(432.88,120.36)(433.68,120.47)(434.47,120.59)(435.27,120.72)(436.06,120.87)(436.86,121.05)(437.65,121.25)(438.45,121.48)(439.25,121.74)(440.04,122.03)(440.84,122.34)(441.63,122.67)(442.43,123.00)(443.23,123.34)(444.02,123.68)(444.82,124.00)(445.61,124.30)(446.41,124.58)(447.20,124.83)(448.00,125.04)!}%
\put(304.75,43.79){\color{orange}\circle*{4}}%
\put(298.8,49.8){\makebox(0,0)[r]{\setlength{\fboxsep}{1.3pt}\colorbox{white}{\color{orange}3.7}}}%
\put(368.42,77.16){\color{orange}\circle*{4}}%
\put(362.4,83.2){\makebox(0,0)[r]{\setlength{\fboxsep}{1.3pt}\colorbox{white}{\color{orange}16.3}}}%
\put(448.00,125.04){\color{orange}\circle*{4}}%
\put(442.0,131.0){\makebox(0,0)[r]{\setlength{\fboxsep}{1.3pt}\colorbox{white}{\color{orange}136.4}}}%
\end{picture}\endgroup}
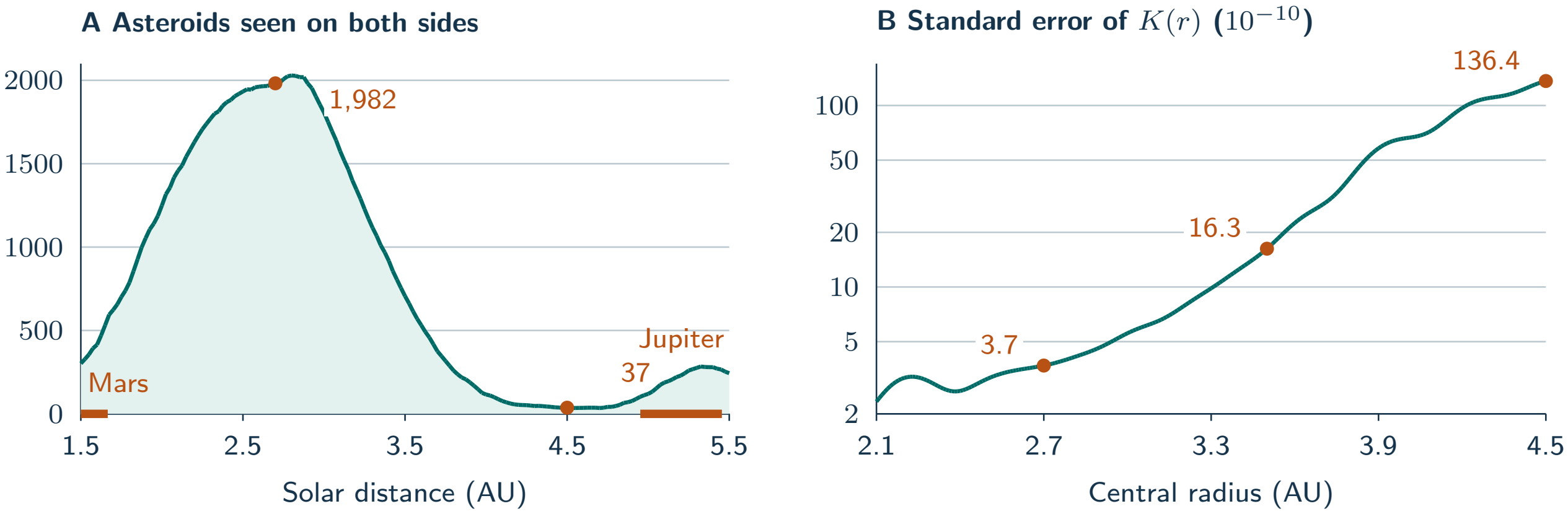
\capfig{fig:coverage}{\textbf{Why precision decreases toward Jupiter.} A counts asteroids observed on both sides of each radius. The orange segments show the parts of the mean orbits of Mars and Jupiter within the plotted distance range. B gives the formal standard error of \(K(r)\) in the 17-component fit on a logarithmic scale. A value of 3.7 means \(3.7\ee{-10}\). OpenAI Codex assisted with the plotting code.}

Only 37 of our asteroids were observed on both sides of \(4.5\,\AU\), compared with 1,982 at \(2.7\,\AU\). The fit also uses the motion between observations. The number of crossings alone cannot predict the precision.

We chose \(r_c\) and \(h\) while exploring the main sample. Section~\ref{sec:comparisons} explains how we account for that choice. We fixed the distances and model before obtaining the separate sample in Section~\ref{sec:validation}.
\section{From Gaia sky positions to asteroid orbits}\label{sec:data}
\subsection{Which asteroids enter the sample?}\label{sec:selection}
One passage across Gaia's detectors is a \emph{transit}. Each detector, a charge-coupled device (CCD), supplies a sky position. We combine the CCD measurements into one angular position per transit. The time between the first and last observations is the observing arc. Long arcs help distinguish a sustained acceleration from a change of starting velocity \citep{r25,r24,dr4}.

We take each asteroid's state (position and velocity) from \texttt{gaiadr4.sso\_source} and the CCD data from \texttt{gaiadr4.sso\_observation} \citep{r23,r28,r27}. We select numbered asteroids (archive type 3). The initial sample covers Minor Planet Center (MPC) numbers 1--2,200. Its 2,198 entries represent 2,197 distinct objects. We kept the more recent state for the duplicate. A number in parentheses, such as (6170), identifies an asteroid by its MPC number.

\lead{Extending the radial range}We screened 176,760 further catalog states with MPC numbers 2,201--999,999. We required an observing arc \(T_{\rm arc}\) of at least 900 days and a count \(N_{\rm fit}\) of at least 95 CCD measurements used in the catalog orbit. Each state defines an instantaneous orbital ellipse. Its semimajor axis \(a\) is half its longest diameter. The eccentricity \(e\) measures elongation, with \(e=0\) for a circle. The closest solar distance is \(q=a(1-e)\) (perihelion) and the farthest is \(Q=a(1+e)\) (aphelion).

We ranked candidates in each group by multiplying \(w_{\rm sel}=(T_{\rm arc}/2000\,{\rm days})^2\sqrt{N_{\rm fit}/300}\) by the factor in Table~\ref{tab:selection} and selected the highest scores. This favors long arcs, small perihelia, large changes in distance or distant aphelia. The score serves only for selection.

\begin{table}[!ht]
\caption{Selection by orbit. Distances are numerical values in AU. We requested all 282 candidates with \(q\le1.30\) in the expansion. Final counts refer to usable data after all cuts.}\label{tab:selection}
\centering\small\renewcommand{\arraystretch}{1.05}
\begin{tabular*}{\linewidth}{@{\extracolsep{\fill}}llrrrr@{}}
\toprule
Selection & Factor & Requested & Retained & Transits & CCDs\\
\midrule
Initial sample & --- & 2,197 & 2,172 & 117,913 & 743,496\\
\(q\le1.30\) & \((1+e)/q^2\) & 282 & 265 & 7,574 & 37,260\\
\(1.30<q\le1.67\) & \(e/q^2\) & 400 & 400 & 19,589 & 111,613\\
\(q>1.67,\ a<3.6\) & \(e^2\) & 300 & 300 & 18,639 & 114,061\\
\(q>1.67,\ 3.6\le a<7\) & \(Q^2\) & 300 & 300 & 19,782 & 138,084\\
\midrule
\textbf{Total} & & 3,479 & \textbf{3,437} & \textbf{183,497} & \textbf{1,144,514}\\
\bottomrule
\end{tabular*}
\end{table}

Of 1,522,637 retrieved CCD rows we used those with both astrometric outcome flags equal to one and \texttt{obs\_rejected\_by\_fit} false. The last condition removes observations rejected by Gaia's orbit fit. Following \citet{dr4}, we required a valid state and at least 15 usable transits spanning 900 days or more. We applied no further rejection. The median observing arc is 1,865 days. The median difference between the largest and smallest observed solar distances rises from \(0.74\,\AU\) in the initial sample to \(1.33\,\AU\) in the additions. We reserve 999 other asteroids for Section~\ref{sec:validation}.

\subsection{Combining measurements within a transit}\label{sec:transit}
For the \(m_j\) accepted CCDs in transit \(j\) we average the observation times, Gaia positions relative to Earth and declinations (sky latitudes). We average right ascensions (sky longitudes) around the circle so that \(359^\circ\) and \(1^\circ\) average to \(0^\circ\). We express small angular shifts east and north in milliarcseconds (mas), where 1 mas is \(1/3{,}600{,}000\) of a degree. The archive's eastward uncertainty already includes the cosine of declination \citep{r27,r38}.

For random and systematic errors separately, Gaia provides two standard deviations \(s_1,s_2\) and their correlation \(\rho\). Let \(C_{\rm ran}\) and \(C_{\rm sys}\) denote the corresponding covariance matrices, with a bar indicating their CCD average. We add an uncertainty \(s_0\) in quadrature to each coordinate. With \(I_k\) the identity matrix of size \(k\), the individual covariance \(C\) and the covariance of the transit mean \(C_j\) are
\begin{equation}\label{eq:transitcov}
 C(s_1,s_2,\rho)=
 \begin{pmatrix}s_1^2&\rho s_1s_2\\ \rho s_1s_2&s_2^2\end{pmatrix},\qquad
 C_j=\overline C_{{\rm sys},j}+\frac{\overline C_{{\rm ran},j}}{m_j}
        +s_0^2 I_2,\qquad s_0=0.5\,{\rm mas}.
\end{equation}
Independent random errors partly cancel. A pointing error common to a transit persists \citep{r38,r33,dr4}. The extra uncertainty, or error floor, follows \citet[Eq.~(9)]{dr4} and limits the weight of very precise measurements. Its size lacks independent calibration. Section~\ref{sec:axis} tests other choices.

\subsection{Predicting the direction observed by Gaia}\label{sec:nominal}
An ephemeris gives the positions and velocities of Solar System bodies as functions of time. We express positions relative to the Solar System's center of mass, the barycenter. At each asteroid's starting time \(t_0\), we convert the catalog state to the units of the ephemeris and add the Sun's barycentric state. The catalog state serves as a starting guess. Its uncertainty derives from the Gaia measurements and would count them twice if imposed as a separate constraint.

The catalog uses barycentric coordinate time (TCB). We convert it to the barycentric dynamical time (TDB) used by the ephemeris \citep{iau,scale}. The associated conversion multiplies positions by \(1-L_B\), with \(L_B=1.550519768\ee{-8}\), and leaves velocities unchanged.

\lead{Motion of the asteroid}At time \(t\), let \(\mathbf x\) and \(\mathbf x_\odot\) be the asteroid's and Sun's barycentric positions. The Sun-relative position is \(\mathbf r=\mathbf x-\mathbf x_\odot\), its time derivative is the velocity \(\mathbf v=\dot{\mathbf r}\), and \(v=|\mathbf v|\). Each perturbing body \(k\) of mass \(M_k\) at \(\mathbf x_k\) pulls the asteroid along \(\mathbf d_k=\mathbf x_k-\mathbf x\). With \(\mu_k=GM_k\) and \(c\) the speed of light, the reference force model including the trial excess is
\begin{equation}\label{eq:dynamics}
 \ddot{\mathbf x}=-\frac{\muS\mathbf r}{r^3}[1+\Delta(r)]
 +\sum_k\frac{\mu_k\mathbf d_k}{|\mathbf d_k|^3}
 +\frac{\muS}{c^2r^3}\left[\left(\frac{4\muS}{r}-v^2\right)\mathbf r
                  +4(\mathbf r\cdot\mathbf v)\mathbf v\right].
\end{equation}
The three terms describe the spherical solar force, the attraction of other bodies and the leading relativistic correction from the Sun \citep{r5}. We first compute a reference trajectory with \(\Delta=0\). We then calculate how a change of force or starting state would alter the predicted positions.

Following \citet[Sec.~9.2]{dr4}, we use the DE440s ephemeris for the Sun, planets and Moon and the CODES ephemeris for 300 perturbing asteroids, excluding self-attraction \citep{r40,r41}. The CODES trajectories were calculated with the older DE405 planetary ephemeris \citep{r41}. Placing them around the DE440s Sun introduces a possible inconsistency. We test its importance by changing the trajectories of the 16 most massive perturbers in Appendix~\ref{sec:stepcheck}. We integrate forward and backward from \(t_0\) with the eighth-order Runge--Kutta method DOP853 \citep{dop}. Appendix~\ref{app:implementation} details the step sizes and numerical checks.

\lead{Travel time and bending of light}Gaia receives at time \(t\) the light emitted by the asteroid at \(t-\tau\), where \(\tau\) is the light travel time. Let \(\mathbf x_G(t)\) be Gaia's barycentric position, obtained by adding Earth's position to Gaia's position relative to Earth. Define the separation vector \(\mathbf R\), its length \(R\) and the straight-line direction \(\mathbf p\) by
\begin{equation}\label{eq:delay}
 \mathbf R=\mathbf x(t-\tau)-\mathbf x_G(t),\qquad R=|\mathbf R|=c\tau,\qquad
 \mathbf p=\mathbf R/R.
\end{equation}
We update \(\tau\) three times using a quadratic position expansion with the solar acceleration. Gaia's directions already account for the apparent shift caused by the observer's motion (aberration). They retain gravitational light bending \citep{r27,r54}. Let \(r_G\) be Gaia's solar distance and let \(\mathbf e_G,\mathbf e_A\) point from the Sun at reception to Gaia at reception and the asteroid at emission. With both vectors of unit length, the predicted direction is
\begin{equation}\label{eq:sky}
 \mathbf u_{\rm calc}=\mathbf p+\frac{2\muS}{c^2 r_G}
 \frac{\mathbf p\times(\mathbf e_G\times\mathbf e_A)}{1+\mathbf e_A\cdot\mathbf e_G}.
\end{equation}

\subsection{Comparing prediction and measurement}\label{sec:weight}
The uncertainty ellipse of a transit has a short and a long axis. Their median standard deviations are \(0.724\) and \(231.5\) mas. To give more weight to the better measured direction we express the observed minus predicted position, the \emph{residual}, in units of its uncertainty.

For observed unit direction \(\mathbf u_j\), let the rows of \(B_j\) be unit vectors pointing east and north on the sky. Factor \(C_j=L_j L_j^{\mathsf T}\), where \(L_j\) is lower triangular and \(\mathsf T\) denotes transpose. With \(\kappa\) the number of mas per radian, define the weighting matrix \(W_j\) and the dimensionless residual pair \(\mathbf y_j\) by
\begin{equation}\label{eq:residual}
 W_j=\kappa L_j^{-1}B_j,\qquad
 \mathbf y_j=W_j(\mathbf u_j-\mathbf u_{{\rm calc},j}).
\end{equation}
If the assigned covariance is correct, this operation (whitening) gives uncorrelated coordinate errors of unit variance. We iteratively minimize the sum of squared residuals for each orbit until the next correction changes every weighted coordinate by less than \(5\ee{-4}\) \citep{od}. The joint fit adjusts the states again.
\section{Fitting the orbits and solar gravity together}\label{sec:joint}
\subsection{Which other effects move the images?}\label{sec:nuisance}
The solar force acts on all asteroids. A change in one orbit, the displacement of an image by uneven illumination or a small rotation of Gaia's reference axes can mimic part of its signature. We fit the parameters of these effects, called \emph{nuisance parameters}, together with the common force. Our treatment of recoil, illumination, belt gravity and weekly orientations follows \citet[Sections~9.1--9.2]{dr4} with the extensions below.

\lead{Individual orbits}Each asteroid has six starting coordinates, three for position and three for velocity. Uneven thermal emission also produces recoil. Its component along the orbit, the Yarkovsky effect, changes the orbital period \citep{yark,r32,r31}. For body \(i\) denote the radial and transverse recoil accelerations at \(r_0=1\,\AU\) by \(A_{R,i}\) and \(A_{T,i}\). Let the unit vector \(\hat{\mathbf t}\) follow the velocity component perpendicular to \(\hat{\mathbf r}\). To model the decline of solar flux we use
\begin{equation}\label{eq:recoil}
 \mathbf a_{{\rm rec},i}=\left(\frac{r_0}{r}\right)^2
 (A_{R,i}\hat{\mathbf r}+A_{T,i}\hat{\mathbf t}).
\end{equation}
We fit \(A_{T,i}\) for all objects and extend the model by fitting \(A_{R,i}\) for the 285 with \(q<1.3\,\AU\). For (3200) Phaethon, possible material loss motivates three velocity changes at each of four perihelia, one per spatial direction \citep{hui,phaethon}. Eleven of these twelve responses are independent of the other fitted effects.

\lead{Center of light}Gaia measures the center of reflected sunlight, the photocenter, which can be displaced from the center of mass \citep{r21,r33,dr4}. Let \(\psi\) be the Sun--asteroid--Gaia angle in radians. We fit a sunward displacement \(p_{0,i}\) at zero angle and its change \(p_{1,i}\) per radian. The resulting length \(p_{0,i}+p_{1,i}\psi\) changes the image without accelerating the body. The change \(\delta\mathbf y_{{\rm model},j}\) in the weighted predicted position for transit \(j\) is
\begin{equation}\label{eq:photocenter}
 \delta\mathbf y_{{\rm model},j}=-\frac{p_{0,i}+p_{1,i}\psi}{R}\,W_j\mathbf e_A .
\end{equation}

\lead{Shared parameters}Solar flattening changes the attraction with solar latitude. We fit its dimensionless quadrupole coefficient \(J_2\) \citep{r10}, \(\muS\), the masses of Ceres, Pallas and Vesta, and a mass distributed over a ring at \(2.8\,\AU\) to represent additional belt matter \citep{r37}. We also fit the starting position and velocity of the Earth--Moon center of mass, three angular velocities of the reference axes and three orientation angles in each of 279 observing weeks. Appendix~\ref{app:implementation} details the force responses.

\subsection{Separating the force from changes of orbit}\label{sec:project}
Stack the weighted residuals of Eq.~\eqref{eq:residual} in a vector \(\mathbf y\). For each parameter we compute a column giving the change of every predicted coordinate per unit change of the parameter. Collect the \(m\) radial columns in \(\mathsf A_f\) and all others in \(\mathsf X\). Let \(\mathbf b\) contain the radial amplitudes and \(\boldsymbol\eta\) the nuisance corrections. For each trial force we minimize the sum of squared residuals, denoted by \(\chi^2\). With \(\|\cdot\|\) the Euclidean vector length,
\begin{equation}\label{eq:least}
 \chi^2(\mathbf b)=\min_{\boldsymbol\eta}
 \|\mathbf y-\mathsf X\boldsymbol\eta-\mathsf A_f\mathbf b\|^2 .
\end{equation}
The projection \(\mathsf P=I-\mathsf X\mathsf X^+\) removes the patterns that the nuisance corrections can explain. Here \(I\) is the identity on the data coordinates and \(\mathsf X^+\) is the Moore--Penrose inverse, giving the least-squares solution even for redundant columns. Apply the same projection to the data and to every force response, giving \(\mathbf d=\mathsf P\mathbf y\) and \(\mathsf U=\mathsf P\mathsf A_f\). A scalar \(S\), a vector \(\mathbf q\) and a matrix \(\mathsf H\) then summarize the fit,
\begin{equation}\label{eq:project}
 \begin{aligned}
 S&=\mathbf d^{\mathsf T}\mathbf d,\qquad
 \mathbf q=\mathsf U^{\mathsf T}\mathbf d,\qquad
 \mathsf H=\mathsf U^{\mathsf T}\mathsf U,\\
 \chi^2(\mathbf b)&=\|\mathbf d-\mathsf U\mathbf b\|^2
  = S-2\mathbf b^{\mathsf T}\mathbf q+\mathbf b^{\mathsf T}\mathsf H\mathbf b .
 \end{aligned}
\end{equation}
The projection therefore nearly removes the response to a uniform fractional change in solar gravity (Section~\ref{sec:fraction}). We remove individual effects first and shared effects second. With fixed linear responses, Gaussian noise of fixed scale and flat weights on independent nuisance parameters, integrating over those parameters (marginalization) gives the same relative likelihoods for \(\mathbf b\).

\subsection{What does the quoted uncertainty mean?}\label{sec:intervals}
A hat on a fitted parameter denotes its estimate. Hats on direction vectors indicate unit length. The degrees of freedom \(\nu\) count the independent coordinates left after fitting. Nine parameters per asteroid, 285 radial recoils and 11 independent velocity changes give 31,229 local parameters. Six gravitational, six observer and \(3+3(279)\) frame parameters give 852 shared parameters. Fitting eleven radial terms leaves \(\nu=2(183{,}497)-31{,}229-852-11=334{,}902\).

Assume initially that the weighted measurement errors are independent and have a common variance. Minimizing Eq.~\eqref{eq:project} gives the fitted amplitudes \(\hat{\mathbf b}\), residual standard deviation \(s\) (its square is the reduced chi-square) and formal covariance matrix \(\mathsf V\) of those amplitudes,
\begin{equation}\label{eq:fit}
 \hat{\mathbf b}=\mathsf H^{-1}\mathbf q,\qquad
 s^2=\frac{\chi^2(\hat{\mathbf b})}{\nu}=\frac{S-\mathbf q^{\mathsf T}\hat{\mathbf b}}{\nu},
 \qquad \mathsf V=s^2\mathsf H^{-1}.
\end{equation}
No prior limits are imposed on the force amplitudes or fitted perturber masses. The reference fit gives \(s=1.106\) and \(s^2=1.223\). We call the errors formal because they depend on the assumed noise model. We test that assumption in Section~\ref{sec:axis}.

\subsection{One specified contrast or a choice among many?}\label{sec:comparisons}
\lead{From radii to curve heights}To calculate the uncertainty of the contrast \(C\) defined in Section~\ref{sec:basis}, we first express it in terms of the fitted curve heights. Let \(\ell_j\) denote the weight of the \(j\)th curve and \(\boldsymbol\ell\) the vector of these weights. Substituting Eq.~\eqref{eq:basis} gives
\[
  C=\sum_{k=1}^{N}a_k\Delta(r_k)
   =\sum_{j=1}^{m}\ell_j b_j
   =\boldsymbol\ell^{\mathsf T}\mathbf b,\qquad
   \ell_j=\sum_{k=1}^{N}a_k F_j(r_k).
\]
The weights \(a_k\) on the radii sum to zero, but the weights \(\ell_j\) on the fitted curves need not. For \(K_c\), each curve enters with weight \(\ell_j=F_j(r_c)-[F_j(r_c-h)+F_j(r_c+h)]/2\). The sixth curve peaks at \(r_c\). Its value is one there and \(\exp(-2)\) at each neighbor, two standard deviations from the peak. Its weight is therefore \(\ell_6=1-\exp(-2)=0.8647\).

Neighboring heights can change in opposite directions while their sum varies very little. The off-diagonal entries of \(\mathsf V\) measure how the fitted heights vary together.

\lead{One comparison specified in advance}Denote the estimate by \(\widehat C\), its formal standard error by \(s_C\) and its two-sided 95\% interval by \(I_{95}(C)\). For independent Gaussian errors of equal variance after weighting, let \(t_{\nu,0.975}\) be the 97.5th percentile of Student's \(t\) distribution with \(\nu\) degrees of freedom. Then
\begin{equation}\label{eq:contrast}
 \widehat C=\boldsymbol\ell^{\mathsf T}\hat{\mathbf b},\qquad
 s_C=\sqrt{\boldsymbol\ell^{\mathsf T}\mathsf V\boldsymbol\ell},\qquad
 I_{95}(C)=\widehat C\pm t_{\nu,0.975}s_C .
\end{equation}
We call this a pointwise interval. We write \(s_K\) for the standard error of \(K_c\), or of \(K(r)\) when another radius is indicated. The largest magnitude in the interval is \(B(C)=|\widehat C|+t_{\nu,0.975}s_C\). For example, the interval from \(-3\) to \(+2\) gives \(B=3\).

\lead{Testing the whole profile}Under the inverse-square law all \(m\) amplitudes vanish. We call this the null hypothesis. Allowing them to vary reduces the sum of squares by \(\mathbf q^{\mathsf T}\hat{\mathbf b}\). We compare the reduction per amplitude with the remaining variance using \(\mathcal F=\mathbf q^{\mathsf T}\hat{\mathbf b}/(m s^2)\). Under the null hypothesis and the Gaussian assumptions, \(\mathcal F\) follows the \(F\) distribution with \(m\) and \(\nu\) degrees of freedom. Its \(p\)-value is the probability of a statistic at least as large as observed under those assumptions.

\lead{Choosing radii after examining the data}Noise has more chances to produce a striking difference when we inspect many radii. We therefore construct a 95\% confidence region for all \(m\) heights together. The range of each weighted sum in this region gives its own interval \citep{scheffe}. Whenever the region contains the true heights, all these intervals cover their respective true values. With \(F_{m,\nu;0.95}\) the 95th percentile of the \(F\) distribution, the simultaneous interval is
\begin{equation}\label{eq:simult}
 I_{95}^{\rm sim}(C)=\widehat C\pm\sqrt{m F_{m,\nu;0.95}}\,s_C .
\end{equation}
For \(m=11\), the multiplier increases from 1.96 to 4.436. Under the assumed Gaussian covariance and for this fixed set of functions, the formal 95\% guarantee applies to all weighted sums of the eleven heights at once, including every radial contrast above. It does not account for choosing the basis, sample or noise model after inspecting the data \citep{r36,gross}.
\section{How solar gravity varies across the asteroid belt}\label{sec:results}
\subsection{The measured contrast and its uncertainty}
\finding{\textbf{The principal measurement.} The fractional excess in inward solar acceleration at \(2.7\,\AU\) is consistent with the mean of the excesses at \(2.3\) and \(3.1\,\AU\). The fitted difference is \(\widehat K_c=(-0.22\pm3.69)\ee{-10}\). Its pointwise 95\% interval is \([-7.45,7.00]\ee{-10}\). For the eleven fixed curves and adopted position errors, the formal simultaneous 95\% interval allowing for our choice of radii is \(\boldsymbol{[-1.66,1.61]\ee{-9}}\).}

Figure~\ref{fig:profile} shows two complementary views of the same fit. The first compares each distance with a fixed reference. The second compares it with its two neighbors.

\figplot{\begingroup\setlength{\unitlength}{1pt}\sffamily\fontsize{8.4}{9.1}\selectfont\color{ink}%
\begin{picture}(458,176)%
\put(26.0,167.0){\makebox(0,0)[l]{\color{ink}\textbf{A   Difference $D(r)$  $(10^{-10})$}}}%
\put(120.5,7.0){\makebox(0,0)[]{\color{ink}Solar distance (AU)}}%
\put(21.0,42.5){\makebox(0,0)[r]{\color{ink}$-40$}}%
{\color{grid}\linethickness{0.45pt}\Line(26.00,42.50)(215.00,42.50)}%
\put(21.0,67.5){\makebox(0,0)[r]{\color{ink}$-20$}}%
{\color{grid}\linethickness{0.45pt}\Line(26.00,67.50)(215.00,67.50)}%
\put(21.0,92.5){\makebox(0,0)[r]{\color{ink}$0$}}%
{\color{ink}\linethickness{0.45pt}\Line(26.00,92.50)(215.00,92.50)}%
\put(21.0,117.5){\makebox(0,0)[r]{\color{ink}$20$}}%
{\color{grid}\linethickness{0.45pt}\Line(26.00,117.50)(215.00,117.50)}%
\put(21.0,142.5){\makebox(0,0)[r]{\color{ink}$40$}}%
{\color{grid}\linethickness{0.45pt}\Line(26.00,142.50)(215.00,142.50)}%
\put(26.0,21.0){\makebox(0,0)[]{\color{ink}2.1}}%
{\color{ink}\linethickness{0.45pt}\Line(26.00,30.00)(26.00,28.00)}%
\put(57.5,21.0){\makebox(0,0)[]{\color{ink}2.3}}%
{\color{ink}\linethickness{0.45pt}\Line(57.50,30.00)(57.50,28.00)}%
\put(89.0,21.0){\makebox(0,0)[]{\color{ink}2.5}}%
{\color{ink}\linethickness{0.45pt}\Line(89.00,30.00)(89.00,28.00)}%
\put(120.5,21.0){\makebox(0,0)[]{\color{ink}2.7}}%
{\color{ink}\linethickness{0.45pt}\Line(120.50,30.00)(120.50,28.00)}%
\put(152.0,21.0){\makebox(0,0)[]{\color{ink}2.9}}%
{\color{ink}\linethickness{0.45pt}\Line(152.00,30.00)(152.00,28.00)}%
\put(183.5,21.0){\makebox(0,0)[]{\color{ink}3.1}}%
{\color{ink}\linethickness{0.45pt}\Line(183.50,30.00)(183.50,28.00)}%
\put(215.0,21.0){\makebox(0,0)[]{\color{ink}3.3}}%
{\color{ink}\linethickness{0.45pt}\Line(215.00,30.00)(215.00,28.00)}%
{\color{ink}\linethickness{0.45pt}\Line(26.00,30.00)(26.00,155.00)}%
{\color{ink}\linethickness{0.45pt}\Line(26.00,30.00)(215.00,30.00)}%
{\color{outerband}\polygon*(26.00,112.26)(27.57,112.34)(29.15,112.42)(30.72,112.51)(32.30,112.62)(33.87,112.74)(35.45,112.88)(37.02,113.05)(38.60,113.23)(40.17,113.42)(41.75,113.61)(43.32,113.79)(44.90,113.96)(46.47,114.10)(48.05,114.21)(49.62,114.28)(51.20,114.33)(52.77,114.34)(54.35,114.33)(55.92,114.30)(57.50,114.28)(59.08,114.27)(60.65,114.28)(62.23,114.33)(63.80,114.41)(65.38,114.54)(66.95,114.71)(68.53,114.92)(70.10,115.15)(71.68,115.39)(73.25,115.63)(74.83,115.85)(76.40,116.04)(77.98,116.17)(79.55,116.23)(81.13,116.21)(82.70,116.10)(84.28,115.88)(85.85,115.56)(87.43,115.12)(89.00,114.58)(90.57,113.93)(92.15,113.19)(93.72,112.35)(95.30,111.44)(96.87,110.46)(98.45,109.42)(100.02,108.35)(101.60,107.26)(103.17,106.16)(104.75,105.04)(106.32,103.93)(107.90,102.83)(109.47,101.71)(111.05,100.58)(112.62,99.42)(114.20,98.21)(115.78,96.93)(117.35,95.57)(118.92,94.09)(120.50,92.50)(122.08,93.85)(123.65,95.24)(125.23,96.68)(126.80,98.16)(128.38,99.68)(129.95,101.23)(131.53,102.79)(133.10,104.35)(134.68,105.89)(136.25,107.39)(137.83,108.83)(139.40,110.19)(140.98,111.47)(142.55,112.63)(144.13,113.69)(145.70,114.61)(147.28,115.42)(148.85,116.09)(150.43,116.65)(152.00,117.09)(153.58,117.44)(155.15,117.72)(156.73,117.93)(158.30,118.12)(159.88,118.29)(161.45,118.47)(163.03,118.68)(164.60,118.92)(166.18,119.20)(167.75,119.51)(169.32,119.84)(170.90,120.17)(172.47,120.47)(174.05,120.73)(175.62,120.90)(177.20,120.97)(178.78,120.92)(180.35,120.74)(181.93,120.43)(183.50,120.01)(185.07,119.49)(186.65,118.92)(188.22,118.34)(189.80,117.79)(191.38,117.34)(192.95,117.02)(194.53,116.89)(196.10,116.96)(197.68,117.24)(199.25,117.72)(200.83,118.36)(202.40,119.12)(203.98,119.98)(205.55,120.87)(207.13,121.77)(208.70,122.64)(210.28,123.45)(211.85,124.19)(213.43,124.85)(215.00,125.42)(215.00,44.19)(213.43,44.76)(211.85,45.59)(210.28,46.65)(208.70,47.94)(207.13,49.41)(205.55,51.04)(203.98,52.76)(202.40,54.51)(200.83,56.24)(199.25,57.87)(197.68,59.35)(196.10,60.64)(194.53,61.69)(192.95,62.49)(191.38,63.04)(189.80,63.38)(188.22,63.53)(186.65,63.53)(185.07,63.43)(183.50,63.27)(181.93,63.07)(180.35,62.86)(178.78,62.66)(177.20,62.47)(175.62,62.28)(174.05,62.10)(172.47,61.90)(170.90,61.68)(169.32,61.42)(167.75,61.12)(166.18,60.78)(164.60,60.38)(163.03,59.96)(161.45,59.53)(159.88,59.11)(158.30,58.74)(156.73,58.44)(155.15,58.27)(153.58,58.24)(152.00,58.38)(150.43,58.72)(148.85,59.28)(147.28,60.07)(145.70,61.09)(144.13,62.33)(142.55,63.79)(140.98,65.45)(139.40,67.29)(137.83,69.29)(136.25,71.41)(134.68,73.62)(133.10,75.89)(131.53,78.18)(129.95,80.46)(128.38,82.70)(126.80,84.88)(125.23,86.96)(123.65,88.93)(122.08,90.78)(120.50,92.50)(118.92,91.19)(117.35,89.90)(115.78,88.63)(114.20,87.34)(112.62,86.03)(111.05,84.68)(109.47,83.28)(107.90,81.81)(106.32,80.28)(104.75,78.70)(103.17,77.07)(101.60,75.42)(100.02,73.76)(98.45,72.13)(96.87,70.54)(95.30,69.03)(93.72,67.62)(92.15,66.34)(90.57,65.21)(89.00,64.25)(87.43,63.47)(85.85,62.89)(84.28,62.51)(82.70,62.33)(81.13,62.34)(79.55,62.54)(77.98,62.91)(76.40,63.44)(74.83,64.11)(73.25,64.88)(71.68,65.74)(70.10,66.66)(68.53,67.61)(66.95,68.57)(65.38,69.52)(63.80,70.43)(62.23,71.30)(60.65,72.12)(59.08,72.87)(57.50,73.56)(55.92,74.19)(54.35,74.77)(52.77,75.29)(51.20,75.76)(49.62,76.18)(48.05,76.55)(46.47,76.86)(44.90,77.12)(43.32,77.31)(41.75,77.42)(40.17,77.46)(38.60,77.41)(37.02,77.26)(35.45,77.02)(33.87,76.69)(32.30,76.28)(30.72,75.79)(29.15,75.23)(27.57,74.63)(26.00,74.00)}%
{\color{innerband}\polygon*(26.00,101.58)(27.57,101.82)(29.15,102.04)(30.72,102.26)(32.30,102.48)(33.87,102.68)(35.45,102.87)(37.02,103.06)(38.60,103.23)(40.17,103.38)(41.75,103.51)(43.32,103.61)(44.90,103.68)(46.47,103.71)(48.05,103.70)(49.62,103.65)(51.20,103.56)(52.77,103.44)(54.35,103.29)(55.92,103.11)(57.50,102.92)(59.08,102.71)(60.65,102.51)(62.23,102.32)(63.80,102.14)(65.38,101.98)(66.95,101.84)(68.53,101.72)(70.10,101.62)(71.68,101.54)(73.25,101.47)(74.83,101.41)(76.40,101.36)(77.98,101.31)(79.55,101.25)(81.13,101.18)(82.70,101.09)(84.28,100.99)(85.85,100.86)(87.43,100.71)(89.00,100.54)(90.57,100.34)(92.15,100.11)(93.72,99.87)(95.30,99.60)(96.87,99.32)(98.45,99.02)(100.02,98.70)(101.60,98.38)(103.17,98.04)(104.75,97.69)(106.32,97.33)(107.90,96.96)(109.47,96.57)(111.05,96.14)(112.62,95.69)(114.20,95.18)(115.78,94.62)(117.35,93.99)(118.92,93.28)(120.50,92.50)(122.08,92.99)(123.65,93.48)(125.23,93.96)(126.80,94.45)(128.38,94.94)(129.95,95.43)(131.53,95.92)(133.10,96.40)(134.68,96.88)(136.25,97.34)(137.83,97.79)(139.40,98.22)(140.98,98.63)(142.55,99.00)(144.13,99.35)(145.70,99.68)(147.28,99.97)(148.85,100.24)(150.43,100.48)(152.00,100.71)(153.58,100.92)(155.15,101.13)(156.73,101.33)(158.30,101.55)(159.88,101.77)(161.45,102.02)(163.03,102.29)(164.60,102.58)(166.18,102.89)(167.75,103.21)(169.32,103.54)(170.90,103.85)(172.47,104.13)(174.05,104.36)(175.62,104.54)(177.20,104.64)(178.78,104.66)(180.35,104.59)(181.93,104.42)(183.50,104.17)(185.07,103.85)(186.65,103.46)(188.22,103.04)(189.80,102.60)(191.38,102.18)(192.95,101.80)(194.53,101.49)(196.10,101.24)(197.68,101.09)(199.25,101.02)(200.83,101.02)(202.40,101.09)(203.98,101.22)(205.55,101.38)(207.13,101.58)(208.70,101.79)(210.28,102.02)(211.85,102.26)(213.43,102.50)(215.00,102.75)(215.00,66.86)(213.43,67.11)(211.85,67.52)(210.28,68.08)(208.70,68.79)(207.13,69.61)(205.55,70.53)(203.98,71.52)(202.40,72.54)(200.83,73.57)(199.25,74.57)(197.68,75.51)(196.10,76.36)(194.53,77.09)(192.95,77.71)(191.38,78.19)(189.80,78.56)(188.22,78.82)(186.65,78.99)(185.07,79.08)(183.50,79.10)(181.93,79.08)(180.35,79.01)(178.78,78.92)(177.20,78.79)(175.62,78.64)(174.05,78.46)(172.47,78.25)(170.90,78.00)(169.32,77.73)(167.75,77.42)(166.18,77.08)(164.60,76.72)(163.03,76.35)(161.45,75.98)(159.88,75.62)(158.30,75.31)(156.73,75.05)(155.15,74.86)(153.58,74.76)(152.00,74.76)(150.43,74.89)(148.85,75.14)(147.28,75.51)(145.70,76.02)(144.13,76.66)(142.55,77.42)(140.98,78.29)(139.40,79.26)(137.83,80.32)(136.25,81.45)(134.68,82.62)(133.10,83.83)(131.53,85.05)(129.95,86.26)(128.38,87.44)(126.80,88.58)(125.23,89.67)(123.65,90.69)(122.08,91.64)(120.50,92.50)(118.92,92.00)(117.35,91.48)(115.78,90.95)(114.20,90.38)(112.62,89.77)(111.05,89.12)(109.47,88.42)(107.90,87.68)(106.32,86.88)(104.75,86.05)(103.17,85.19)(101.60,84.31)(100.02,83.42)(98.45,82.54)(96.87,81.68)(95.30,80.86)(93.72,80.10)(92.15,79.41)(90.57,78.81)(89.00,78.30)(87.43,77.89)(85.85,77.59)(84.28,77.40)(82.70,77.33)(81.13,77.37)(79.55,77.52)(77.98,77.78)(76.40,78.12)(74.83,78.55)(73.25,79.05)(71.68,79.60)(70.10,80.19)(68.53,80.81)(66.95,81.45)(65.38,82.08)(63.80,82.71)(62.23,83.31)(60.65,83.88)(59.08,84.42)(57.50,84.92)(55.92,85.39)(54.35,85.81)(52.77,86.19)(51.20,86.52)(49.62,86.81)(48.05,87.06)(46.47,87.25)(44.90,87.40)(43.32,87.49)(41.75,87.52)(40.17,87.49)(38.60,87.40)(37.02,87.25)(35.45,87.03)(33.87,86.75)(32.30,86.42)(30.72,86.04)(29.15,85.61)(27.57,85.16)(26.00,84.68)}%
{\color{muted}\linethickness{0.5pt}\Line(26.00,92.50)(215.00,92.50)}%
{\color{deep}\linethickness{1.45pt}\curvepts(26.00,93.13)(27.57,93.49)(29.15,93.83)(30.72,94.15)(32.30,94.45)(33.87,94.72)(35.45,94.95)(37.02,95.15)(38.60,95.32)(40.17,95.44)(41.75,95.52)(43.32,95.55)(44.90,95.54)(46.47,95.48)(48.05,95.38)(49.62,95.23)(51.20,95.04)(52.77,94.81)(54.35,94.55)(55.92,94.25)(57.50,93.92)(59.08,93.57)(60.65,93.20)(62.23,92.81)(63.80,92.42)(65.38,92.03)(66.95,91.64)(68.53,91.27)(70.10,90.91)(71.68,90.57)(73.25,90.26)(74.83,89.98)(76.40,89.74)(77.98,89.54)(79.55,89.38)(81.13,89.27)(82.70,89.21)(84.28,89.19)(85.85,89.22)(87.43,89.30)(89.00,89.42)(90.57,89.57)(92.15,89.76)(93.72,89.99)(95.30,90.23)(96.87,90.50)(98.45,90.78)(100.02,91.06)(101.60,91.34)(103.17,91.61)(104.75,91.87)(106.32,92.11)(107.90,92.32)(109.47,92.49)(111.05,92.63)(112.62,92.73)(114.20,92.78)(115.78,92.78)(117.35,92.74)(118.92,92.64)(120.50,92.50)(122.08,92.31)(123.65,92.08)(125.23,91.82)(126.80,91.52)(128.38,91.19)(129.95,90.84)(131.53,90.48)(133.10,90.12)(134.68,89.75)(136.25,89.40)(137.83,89.06)(139.40,88.74)(140.98,88.46)(142.55,88.21)(144.13,88.01)(145.70,87.85)(147.28,87.74)(148.85,87.69)(150.43,87.68)(152.00,87.74)(153.58,87.84)(155.15,87.99)(156.73,88.19)(158.30,88.43)(159.88,88.70)(161.45,89.00)(163.03,89.32)(164.60,89.65)(166.18,89.99)(167.75,90.32)(169.32,90.63)(170.90,90.92)(172.47,91.19)(174.05,91.41)(175.62,91.59)(177.20,91.72)(178.78,91.79)(180.35,91.80)(181.93,91.75)(183.50,91.64)(185.07,91.46)(186.65,91.22)(188.22,90.93)(189.80,90.58)(191.38,90.19)(192.95,89.76)(194.53,89.29)(196.10,88.80)(197.68,88.30)(199.25,87.79)(200.83,87.30)(202.40,86.82)(203.98,86.37)(205.55,85.96)(207.13,85.59)(208.70,85.29)(210.28,85.05)(211.85,84.89)(213.43,84.80)(215.00,84.80)!}%
\put(26.00,93.13){\color{deep}\circle*{4}}%
\put(57.50,93.92){\color{deep}\circle*{4}}%
\put(89.00,89.42){\color{deep}\circle*{4}}%
\put(120.50,92.50){\color{deep}\circle*{4}}%
\put(152.00,87.74){\color{deep}\circle*{4}}%
\put(183.50,91.64){\color{deep}\circle*{4}}%
\put(215.00,84.80){\color{deep}\circle*{4}}%
\put(32.0,136.5){\makebox(0,0)[l]{\color{muted}simultaneous 95\%}}%
\put(32.0,122.8){\makebox(0,0)[l]{\color{deep}pointwise 95\%}}%
{\color{outerband}\linethickness{5pt}\Line(109.00,136.50)(122.00,136.50)}%
{\color{innerband}\linethickness{5pt}\Line(109.00,122.75)(122.00,122.75)}%
\put(261.0,167.0){\makebox(0,0)[l]{\color{ink}\textbf{B   Contrast $K(r)$  $(10^{-10})$}}}%
\put(355.0,7.0){\makebox(0,0)[]{\color{ink}Solar distance (AU)}}%
\put(256.0,42.5){\makebox(0,0)[r]{\color{ink}$-40$}}%
{\color{grid}\linethickness{0.45pt}\Line(261.00,42.50)(449.00,42.50)}%
\put(256.0,67.5){\makebox(0,0)[r]{\color{ink}$-20$}}%
{\color{grid}\linethickness{0.45pt}\Line(261.00,67.50)(449.00,67.50)}%
\put(256.0,92.5){\makebox(0,0)[r]{\color{ink}$0$}}%
{\color{ink}\linethickness{0.45pt}\Line(261.00,92.50)(449.00,92.50)}%
\put(256.0,117.5){\makebox(0,0)[r]{\color{ink}$20$}}%
{\color{grid}\linethickness{0.45pt}\Line(261.00,117.50)(449.00,117.50)}%
\put(256.0,142.5){\makebox(0,0)[r]{\color{ink}$40$}}%
{\color{grid}\linethickness{0.45pt}\Line(261.00,142.50)(449.00,142.50)}%
\put(261.0,21.0){\makebox(0,0)[]{\color{ink}2.1}}%
{\color{ink}\linethickness{0.45pt}\Line(261.00,30.00)(261.00,28.00)}%
\put(292.3,21.0){\makebox(0,0)[]{\color{ink}2.3}}%
{\color{ink}\linethickness{0.45pt}\Line(292.33,30.00)(292.33,28.00)}%
\put(323.7,21.0){\makebox(0,0)[]{\color{ink}2.5}}%
{\color{ink}\linethickness{0.45pt}\Line(323.67,30.00)(323.67,28.00)}%
\put(355.0,21.0){\makebox(0,0)[]{\color{ink}2.7}}%
{\color{ink}\linethickness{0.45pt}\Line(355.00,30.00)(355.00,28.00)}%
\put(386.3,21.0){\makebox(0,0)[]{\color{ink}2.9}}%
{\color{ink}\linethickness{0.45pt}\Line(386.33,30.00)(386.33,28.00)}%
\put(417.7,21.0){\makebox(0,0)[]{\color{ink}3.1}}%
{\color{ink}\linethickness{0.45pt}\Line(417.67,30.00)(417.67,28.00)}%
\put(449.0,21.0){\makebox(0,0)[]{\color{ink}3.3}}%
{\color{ink}\linethickness{0.45pt}\Line(449.00,30.00)(449.00,28.00)}%
{\color{ink}\linethickness{0.45pt}\Line(261.00,30.00)(261.00,155.00)}%
{\color{ink}\linethickness{0.45pt}\Line(261.00,30.00)(449.00,30.00)}%
{\color{outerband}\polygon*(261.00,108.20)(262.57,109.14)(264.13,110.05)(265.70,110.92)(267.27,111.74)(268.83,112.49)(270.40,113.15)(271.97,113.73)(273.53,114.21)(275.10,114.58)(276.67,114.85)(278.23,115.01)(279.80,115.07)(281.37,115.03)(282.93,114.88)(284.50,114.65)(286.07,114.34)(287.63,113.95)(289.20,113.49)(290.77,112.99)(292.33,112.45)(293.90,111.88)(295.47,111.31)(297.03,110.75)(298.60,110.21)(300.17,109.70)(301.73,109.25)(303.30,108.85)(304.87,108.53)(306.43,108.27)(308.00,108.08)(309.57,107.96)(311.13,107.91)(312.70,107.91)(314.27,107.96)(315.83,108.05)(317.40,108.17)(318.97,108.32)(320.53,108.48)(322.10,108.66)(323.67,108.85)(325.23,109.03)(326.80,109.22)(328.37,109.41)(329.93,109.59)(331.50,109.78)(333.07,109.96)(334.63,110.14)(336.20,110.32)(337.77,110.50)(339.33,110.69)(340.90,110.88)(342.47,111.06)(344.03,111.26)(345.60,111.45)(347.17,111.65)(348.73,111.85)(350.30,112.05)(351.87,112.25)(353.43,112.45)(355.00,112.66)(356.57,112.87)(358.13,113.09)(359.70,113.31)(361.27,113.55)(362.83,113.79)(364.40,114.04)(365.97,114.30)(367.53,114.58)(369.10,114.87)(370.67,115.18)(372.23,115.50)(373.80,115.84)(375.37,116.18)(376.93,116.54)(378.50,116.90)(380.07,117.27)(381.63,117.65)(383.20,118.03)(384.77,118.41)(386.33,118.78)(387.90,119.15)(389.47,119.51)(391.03,119.87)(392.60,120.21)(394.17,120.54)(395.73,120.86)(397.30,121.16)(398.87,121.44)(400.43,121.71)(402.00,121.96)(403.57,122.20)(405.13,122.42)(406.70,122.62)(408.27,122.81)(409.83,122.99)(411.40,123.16)(412.97,123.32)(414.53,123.48)(416.10,123.64)(417.67,123.80)(419.23,123.97)(420.80,124.14)(422.37,124.33)(423.93,124.54)(425.50,124.76)(427.07,125.00)(428.63,125.27)(430.20,125.57)(431.77,125.90)(433.33,126.27)(434.90,126.70)(436.47,127.17)(438.03,127.72)(439.60,128.34)(441.17,129.06)(442.73,129.88)(444.30,130.82)(445.87,131.89)(447.43,133.11)(449.00,134.49)(449.00,34.77)(447.43,35.59)(445.87,36.41)(444.30,37.22)(442.73,38.04)(441.17,38.87)(439.60,39.72)(438.03,40.59)(436.47,41.50)(434.90,42.44)(433.33,43.41)(431.77,44.42)(430.20,45.45)(428.63,46.50)(427.07,47.58)(425.50,48.66)(423.93,49.74)(422.37,50.82)(420.80,51.89)(419.23,52.94)(417.67,53.96)(416.10,54.96)(414.53,55.93)(412.97,56.86)(411.40,57.75)(409.83,58.61)(408.27,59.43)(406.70,60.22)(405.13,60.96)(403.57,61.67)(402.00,62.34)(400.43,62.98)(398.87,63.59)(397.30,64.16)(395.73,64.71)(394.17,65.23)(392.60,65.72)(391.03,66.19)(389.47,66.64)(387.90,67.06)(386.33,67.47)(384.77,67.86)(383.20,68.23)(381.63,68.59)(380.07,68.92)(378.50,69.24)(376.93,69.55)(375.37,69.83)(373.80,70.09)(372.23,70.34)(370.67,70.56)(369.10,70.76)(367.53,70.95)(365.97,71.11)(364.40,71.25)(362.83,71.38)(361.27,71.48)(359.70,71.58)(358.13,71.65)(356.57,71.72)(355.00,71.78)(353.43,71.83)(351.87,71.87)(350.30,71.91)(348.73,71.95)(347.17,71.99)(345.60,72.02)(344.03,72.07)(342.47,72.11)(340.90,72.16)(339.33,72.23)(337.77,72.30)(336.20,72.39)(334.63,72.51)(333.07,72.64)(331.50,72.81)(329.93,73.00)(328.37,73.23)(326.80,73.49)(325.23,73.79)(323.67,74.12)(322.10,74.49)(320.53,74.89)(318.97,75.32)(317.40,75.77)(315.83,76.24)(314.27,76.71)(312.70,77.17)(311.13,77.62)(309.57,78.05)(308.00,78.43)(306.43,78.78)(304.87,79.07)(303.30,79.30)(301.73,79.48)(300.17,79.61)(298.60,79.69)(297.03,79.72)(295.47,79.71)(293.90,79.68)(292.33,79.64)(290.77,79.58)(289.20,79.53)(287.63,79.48)(286.07,79.45)(284.50,79.44)(282.93,79.46)(281.37,79.50)(279.80,79.58)(278.23,79.68)(276.67,79.83)(275.10,80.00)(273.53,80.20)(271.97,80.44)(270.40,80.69)(268.83,80.96)(267.27,81.25)(265.70,81.53)(264.13,81.81)(262.57,82.07)(261.00,82.29)}%
{\color{innerband}\polygon*(261.00,100.97)(262.57,101.58)(264.13,102.17)(265.70,102.72)(267.27,103.23)(268.83,103.69)(270.40,104.10)(271.97,104.44)(273.53,104.72)(275.10,104.93)(276.67,105.08)(278.23,105.15)(279.80,105.16)(281.37,105.11)(282.93,105.00)(284.50,104.83)(286.07,104.60)(287.63,104.33)(289.20,104.01)(290.77,103.67)(292.33,103.29)(293.90,102.90)(295.47,102.49)(297.03,102.09)(298.60,101.69)(300.17,101.31)(301.73,100.94)(303.30,100.61)(304.87,100.31)(306.43,100.04)(308.00,99.81)(309.57,99.61)(311.13,99.45)(312.70,99.33)(314.27,99.24)(315.83,99.17)(317.40,99.13)(318.97,99.11)(320.53,99.11)(322.10,99.13)(323.67,99.16)(325.23,99.20)(326.80,99.25)(328.37,99.31)(329.93,99.38)(331.50,99.46)(333.07,99.54)(334.63,99.64)(336.20,99.74)(337.77,99.84)(339.33,99.95)(340.90,100.07)(342.47,100.19)(344.03,100.32)(345.60,100.45)(347.17,100.58)(348.73,100.71)(350.30,100.85)(351.87,100.98)(353.43,101.12)(355.00,101.25)(356.57,101.39)(358.13,101.53)(359.70,101.67)(361.27,101.81)(362.83,101.95)(364.40,102.10)(365.97,102.25)(367.53,102.40)(369.10,102.56)(370.67,102.73)(372.23,102.90)(373.80,103.07)(375.37,103.25)(376.93,103.42)(378.50,103.60)(380.07,103.78)(381.63,103.96)(383.20,104.13)(384.77,104.30)(386.33,104.46)(387.90,104.61)(389.47,104.76)(391.03,104.89)(392.60,105.00)(394.17,105.10)(395.73,105.19)(397.30,105.25)(398.87,105.30)(400.43,105.32)(402.00,105.33)(403.57,105.31)(405.13,105.27)(406.70,105.21)(408.27,105.13)(409.83,105.03)(411.40,104.91)(412.97,104.78)(414.53,104.63)(416.10,104.47)(417.67,104.31)(419.23,104.15)(420.80,103.98)(422.37,103.82)(423.93,103.66)(425.50,103.52)(427.07,103.39)(428.63,103.29)(430.20,103.21)(431.77,103.16)(433.33,103.15)(434.90,103.18)(436.47,103.26)(438.03,103.40)(439.60,103.61)(441.17,103.89)(442.73,104.25)(444.30,104.70)(445.87,105.25)(447.43,105.90)(449.00,106.66)(449.00,62.59)(447.43,62.81)(445.87,63.06)(444.30,63.34)(442.73,63.67)(441.17,64.04)(439.60,64.45)(438.03,64.91)(436.47,65.41)(434.90,65.95)(433.33,66.54)(431.77,67.16)(430.20,67.81)(428.63,68.49)(427.07,69.18)(425.50,69.89)(423.93,70.61)(422.37,71.33)(420.80,72.05)(419.23,72.76)(417.67,73.45)(416.10,74.13)(414.53,74.78)(412.97,75.41)(411.40,76.01)(409.83,76.58)(408.27,77.12)(406.70,77.63)(405.13,78.11)(403.57,78.56)(402.00,78.98)(400.43,79.37)(398.87,79.73)(397.30,80.07)(395.73,80.38)(394.17,80.66)(392.60,80.93)(391.03,81.17)(389.47,81.39)(387.90,81.60)(386.33,81.79)(384.77,81.97)(383.20,82.13)(381.63,82.28)(380.07,82.42)(378.50,82.54)(376.93,82.66)(375.37,82.76)(373.80,82.86)(372.23,82.94)(370.67,83.01)(369.10,83.07)(367.53,83.12)(365.97,83.16)(364.40,83.19)(362.83,83.21)(361.27,83.22)(359.70,83.22)(358.13,83.22)(356.57,83.21)(355.00,83.19)(353.43,83.17)(351.87,83.14)(350.30,83.11)(348.73,83.08)(347.17,83.06)(345.60,83.03)(344.03,83.00)(342.47,82.98)(340.90,82.97)(339.33,82.96)(337.77,82.96)(336.20,82.98)(334.63,83.01)(333.07,83.06)(331.50,83.12)(329.93,83.21)(328.37,83.32)(326.80,83.46)(325.23,83.62)(323.67,83.81)(322.10,84.03)(320.53,84.27)(318.97,84.53)(317.40,84.81)(315.83,85.12)(314.27,85.43)(312.70,85.75)(311.13,86.07)(309.57,86.40)(308.00,86.71)(306.43,87.01)(304.87,87.29)(303.30,87.55)(301.73,87.79)(300.17,88.01)(298.60,88.20)(297.03,88.38)(295.47,88.53)(293.90,88.67)(292.33,88.79)(290.77,88.91)(289.20,89.01)(287.63,89.10)(286.07,89.19)(284.50,89.27)(282.93,89.34)(281.37,89.41)(279.80,89.48)(278.23,89.54)(276.67,89.60)(275.10,89.65)(273.53,89.69)(271.97,89.73)(270.40,89.75)(268.83,89.76)(267.27,89.76)(265.70,89.73)(264.13,89.69)(262.57,89.62)(261.00,89.52)}%
{\color{muted}\linethickness{0.5pt}\Line(261.00,92.50)(449.00,92.50)}%
{\color{deep}\linethickness{1.45pt}\curvepts(261.00,95.25)(262.57,95.60)(264.13,95.93)(265.70,96.23)(267.27,96.49)(268.83,96.73)(270.40,96.92)(271.97,97.08)(273.53,97.21)(275.10,97.29)(276.67,97.34)(278.23,97.35)(279.80,97.32)(281.37,97.26)(282.93,97.17)(284.50,97.05)(286.07,96.89)(287.63,96.71)(289.20,96.51)(290.77,96.29)(292.33,96.04)(293.90,95.78)(295.47,95.51)(297.03,95.23)(298.60,94.95)(300.17,94.66)(301.73,94.37)(303.30,94.08)(304.87,93.80)(306.43,93.52)(308.00,93.26)(309.57,93.00)(311.13,92.76)(312.70,92.54)(314.27,92.33)(315.83,92.14)(317.40,91.97)(318.97,91.82)(320.53,91.69)(322.10,91.58)(323.67,91.48)(325.23,91.41)(326.80,91.35)(328.37,91.32)(329.93,91.30)(331.50,91.29)(333.07,91.30)(334.63,91.32)(336.20,91.36)(337.77,91.40)(339.33,91.46)(340.90,91.52)(342.47,91.59)(344.03,91.66)(345.60,91.74)(347.17,91.82)(348.73,91.90)(350.30,91.98)(351.87,92.06)(353.43,92.14)(355.00,92.22)(356.57,92.30)(358.13,92.37)(359.70,92.45)(361.27,92.51)(362.83,92.58)(364.40,92.65)(365.97,92.71)(367.53,92.76)(369.10,92.82)(370.67,92.87)(372.23,92.92)(373.80,92.96)(375.37,93.01)(376.93,93.04)(378.50,93.07)(380.07,93.10)(381.63,93.12)(383.20,93.13)(384.77,93.13)(386.33,93.13)(387.90,93.11)(389.47,93.07)(391.03,93.03)(392.60,92.96)(394.17,92.88)(395.73,92.78)(397.30,92.66)(398.87,92.51)(400.43,92.35)(402.00,92.15)(403.57,91.93)(405.13,91.69)(406.70,91.42)(408.27,91.12)(409.83,90.80)(411.40,90.46)(412.97,90.09)(414.53,89.70)(416.10,89.30)(417.67,88.88)(419.23,88.45)(420.80,88.02)(422.37,87.58)(423.93,87.14)(425.50,86.71)(427.07,86.29)(428.63,85.89)(430.20,85.51)(431.77,85.16)(433.33,84.84)(434.90,84.57)(436.47,84.34)(438.03,84.16)(439.60,84.03)(441.17,83.96)(442.73,83.96)(444.30,84.02)(445.87,84.15)(447.43,84.35)(449.00,84.63)!}%
\put(261.00,95.25){\color{deep}\circle*{4}}%
\put(292.33,96.04){\color{deep}\circle*{4}}%
\put(323.67,91.48){\color{deep}\circle*{4}}%
\put(355.00,92.22){\color{deep}\circle*{4}}%
\put(386.33,93.13){\color{deep}\circle*{4}}%
\put(417.67,88.88){\color{deep}\circle*{4}}%
\put(449.00,84.63){\color{deep}\circle*{4}}%
\put(267.0,136.5){\makebox(0,0)[l]{\color{muted}simultaneous 95\%}}%
\put(267.0,122.8){\makebox(0,0)[l]{\color{deep}pointwise 95\%}}%
{\color{outerband}\linethickness{5pt}\Line(344.00,136.50)(357.00,136.50)}%
{\color{innerband}\linethickness{5pt}\Line(344.00,122.75)(357.00,122.75)}%
\end{picture}\endgroup}
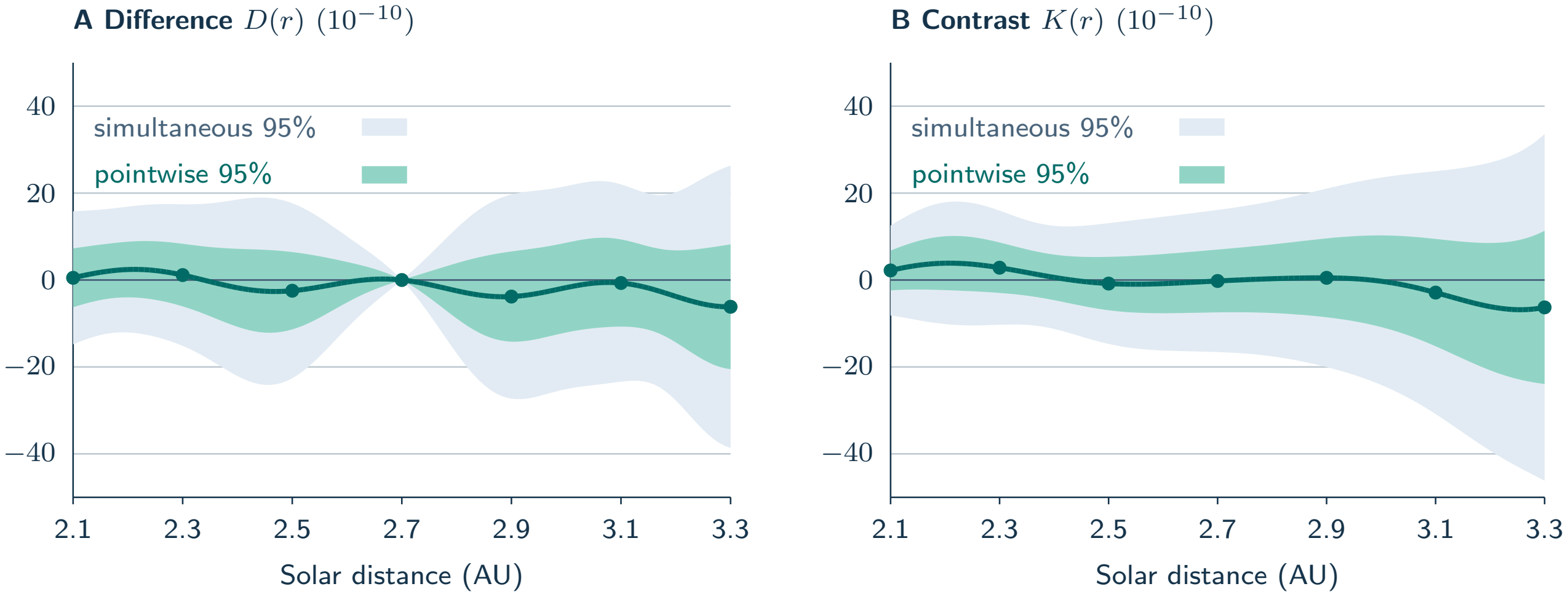
\capfig{fig:profile}{\textbf{Two ways of reading the same fit.} A shows the fractional excess relative to its value at \(2.7\,\AU\). B compares each radius with its two neighbors \(0.4\,\AU\) away. Dots mark curve centers. The darker band gives the pointwise 95\% intervals and the lighter band the simultaneous intervals. In A the reference value is subtracted from itself, so both the difference and its uncertainty vanish at \(2.7\,\AU\). In B the uncertainty remains finite. OpenAI Codex assisted with the plotting code.}

\calT{tab:radius}{Measurements in units of \(10^{-10}\), with one formal standard error. Count gives the number of asteroids observed on both sides of \(r\). The first two estimates use eleven radial components. The final column adds six components toward Jupiter. Dashes mark distances outside the displayed comparison range of the reference fit.}
\begin{tbl}
\begin{tabular*}{\linewidth}{@{\extracolsep{\fill}}rrrrr@{}}
\toprule
\(r/\AU\)& Count & \(D\), 11 terms & \(K\), 11 terms & \(K\), 17 terms\\ \midrule
2.1&1,458& \( 0.50\pm3.45\)& \( 2.20\pm2.34\)&\( 2.29\pm2.34\)\\
2.3&1,770& \( 1.14\pm3.67\)& \( 2.83\pm2.96\)&\( 2.82\pm2.96\)\\
2.5&1,933& \(-2.47\pm4.54\)& \(-0.81\pm3.13\)&\(-0.89\pm3.13\)\\
2.7&1,982& \(0\) by definition&\(-0.22\pm3.69\)&\(-0.01\pm3.69\)\\
2.9&1,981& \(-3.81\pm5.29\)& \( 0.50\pm4.63\)&\( 0.14\pm4.64\)\\
3.1&1,575& \(-0.69\pm5.12\)& \(-2.89\pm6.30\)&\(-3.37\pm6.40\)\\
3.3&1,115& \(-6.16\pm7.32\)& \(-6.30\pm8.99\)&\(-3.93\pm9.83\)\\
3.5&706&---&---&\(1.55\pm16.26\)\\
3.9&189&---&---&\(-40.17\pm58.09\)\\
4.5&37&---&---&\(47.16\pm136.38\)\\
\bottomrule
\end{tabular*}
\end{tbl}
\end{table}

\lead{Reading the numbers}Since \(D(2.7)=0\), the central contrast is the negative of the mean of the differences at \(2.3\) and \(3.1\,\AU\). Using more digits than shown in Table~\ref{tab:radius} and distances in AU, we obtain
\[
  \widehat K_c=-\frac{\widehat D(2.3)+\widehat D(3.1)}{2}
   =-\frac{1.13616-0.69014}{2}\ee{-10}=-0.22301\ee{-10}.
\]
The differences share the same fitted orbits, so their errors tend to move together. Including their covariance of \(7.3504\ee{-20}\) in the variance of the mean gives
\[
 s_K=\tfrac12\sqrt{3.6720^2+5.1169^2+2(7.3504)}\ee{-10}=3.69\ee{-10}.
\]

The joint test gives \(\mathcal F=0.390\), \(p=0.961\) for eleven amplitudes. Adding six outer components gives \(\mathcal F=0.529\), \(p=0.941\) with little change at the center. The error on \(K\) grows from \(3.69\ee{-10}\) at \(2.7\,\AU\) to \(136.38\ee{-10}\) at \(4.5\,\AU\), a factor of 37.

The reference contrast covers \(2.1\)--\(3.3\,\AU\). The extension to \(4.5\,\AU\) illustrates how sparse the information becomes near Jupiter.

At the center the Newtonian acceleration is \(a_c=g_{\rm N}(r_c)=8.13\ee{-4}\,{\rm m\,s^{-2}}\). Multiplying \(B(K_c)\) by \(a_c\) gives \(6.06\ee{-13}\,{\rm m\,s^{-2}}\). This is the contrast in local acceleration units. The force at \(2.7\,\AU\) alone remains undetermined.

\subsection{How tightly can we constrain a peak of known shape?}\label{sec:resolution}
Suppose an additional force produces a single peak in the fractional acceleration. Let \(F_*(r)\) be a Gaussian of unit height centered at \(r_c=2.7\,\AU\) with standard deviation \(w=0.20\,\AU\), and let \(b_*\) be its signed amplitude. We chose this example during the exploratory analysis. With its center and width now held fixed, we fit \(\Delta(r)=b_*F_*(r)\), keeping the orbital and nuisance parameters free. The fitted height and its pointwise 95\% interval are
\[
 \hat b_*=(0.109\pm1.899)\ee{-10},\qquad I_{95}(b_*)=[-3.61,3.83]\ee{-10}.
\]
\finding{\textbf{Physical scale of a localized force.} At the center of this specified feature, the magnitude of the extra acceleration is \(a_c|b_*|\). The largest value in the formal 95\% interval is \(3.12\ee{-13}\,{\rm m\,s^{-2}}\). This bound assumes a fixed shape and location.}

With only the sixth curve present, the weight derived in Section~\ref{sec:comparisons} gives \(K_c=0.8647b_*\). The corresponding pointwise 95\% limit on the magnitude of the \emph{contrast} is \(B(K_c)=3.31\ee{-10}\). Allowing the ten neighboring amplitudes to vary raises this limit to \(7.45\ee{-10}\), a factor of 2.25.

\lead{Choosing among eleven centers}Of the eleven single Gaussians centered on the reference grid, this one gives the smallest observed acceleration endpoint. Under the adopted Gaussian error model, requiring simultaneous coverage of the eleven separate projections raises the formal 95\% endpoint at \(2.7\,\AU\) to approximately \(4.3\ee{-13}\,{\rm m\,s^{-2}}\) (Appendix~\ref{sec:grid}). The guarantee applies to these eleven centers at the fixed width. Each projection describes a separate one-peak fit.

\lead{Testing the radial resolution}We can also add a known feature to the predicted positions and ask what the eleven curves recover. For any test shape \(F_*\), let \(\mathbf u_*\) be its weighted response per unit amplitude after projecting out the nuisance parameters. Write \(\mathcal R(F_*)\) for the expected recovered contrast per unit input and \(K_c[F_*]\) for the true contrast of that shape. For the weights \(\boldsymbol\ell\) in Section~\ref{sec:comparisons},
\begin{equation}\label{eq:transfer}
 \mathcal R(F_*)=\boldsymbol\ell^{\mathsf T}\mathsf H^{-1}\mathsf U^{\mathsf T}\mathbf u_*,
 \qquad K_c[F_*]=F_*(r_c)-\tfrac12\{F_*(r_c-h)+F_*(r_c+h)\}.
\end{equation}
Figure~\ref{fig:response} illustrates the effect of finite radial resolution. For a \(0.10\,\AU\) peak at \(r_c\), the true contrast is 0.9997 per unit height. The reference fit recovers 0.9145. Moving the narrow peak to \(3.0\,\AU\) gives a true contrast of \(-0.2922\) and a recovered value of \(-0.3673\). A profile outside the chosen family can therefore be underestimated or overestimated in magnitude. Halving both width and spacing recovers 0.9997 for the central feature but almost doubles the standard error (Table~\ref{tab:basis}).

\figplot{\begingroup\setlength{\unitlength}{1pt}\sffamily\fontsize{8.4}{9.1}\selectfont\color{ink}%
\begin{picture}(458,157)%
\put(25.0,147.0){\makebox(0,0)[l]{\color{ink}\textbf{A   Contrast per unit peak height}}}%
\put(120.5,7.0){\makebox(0,0)[]{\color{ink}Center of the test peak (AU)}}%
\put(20.0,39.0){\makebox(0,0)[r]{\color{ink}$-0.5$}}%
{\color{grid}\linethickness{0.45pt}\Line(25.00,39.00)(216.00,39.00)}%
\put(20.0,69.0){\makebox(0,0)[r]{\color{ink}$0$}}%
{\color{ink}\linethickness{0.45pt}\Line(25.00,69.00)(216.00,69.00)}%
\put(20.0,99.0){\makebox(0,0)[r]{\color{ink}$0.5$}}%
{\color{grid}\linethickness{0.45pt}\Line(25.00,99.00)(216.00,99.00)}%
\put(20.0,129.0){\makebox(0,0)[r]{\color{ink}$1$}}%
{\color{grid}\linethickness{0.45pt}\Line(25.00,129.00)(216.00,129.00)}%
\put(25.0,21.0){\makebox(0,0)[]{\color{ink}1.7}}%
{\color{ink}\linethickness{0.45pt}\Line(25.00,30.00)(25.00,28.00)}%
\put(63.2,21.0){\makebox(0,0)[]{\color{ink}2.1}}%
{\color{ink}\linethickness{0.45pt}\Line(63.20,30.00)(63.20,28.00)}%
\put(101.4,21.0){\makebox(0,0)[]{\color{ink}2.5}}%
{\color{ink}\linethickness{0.45pt}\Line(101.40,30.00)(101.40,28.00)}%
\put(139.6,21.0){\makebox(0,0)[]{\color{ink}2.9}}%
{\color{ink}\linethickness{0.45pt}\Line(139.60,30.00)(139.60,28.00)}%
\put(177.8,21.0){\makebox(0,0)[]{\color{ink}3.3}}%
{\color{ink}\linethickness{0.45pt}\Line(177.80,30.00)(177.80,28.00)}%
\put(216.0,21.0){\makebox(0,0)[]{\color{ink}3.7}}%
{\color{ink}\linethickness{0.45pt}\Line(216.00,30.00)(216.00,28.00)}%
{\color{ink}\linethickness{0.45pt}\Line(25.00,30.00)(25.00,135.00)}%
{\color{ink}\linethickness{0.45pt}\Line(25.00,30.00)(216.00,30.00)}%
{\color{orange}\linethickness{1pt}\curvepts(25.00,69.00)(25.96,69.00)(26.91,69.00)(27.87,69.00)(28.82,69.00)(29.78,69.00)(30.73,69.00)(31.69,69.00)(32.64,69.00)(33.60,69.00)(34.55,69.00)(35.51,69.00)(36.46,69.00)(37.42,69.00)(38.37,69.00)(39.32,69.00)(40.28,69.00)(41.23,69.00)(42.19,69.00)(43.14,68.99)(44.10,68.99)(45.05,68.99)(46.01,68.98)(46.97,68.97)(47.92,68.95)(48.88,68.93)(49.83,68.91)(50.78,68.87)(51.74,68.82)(52.70,68.75)(53.65,68.67)(54.60,68.55)(55.56,68.40)(56.51,68.22)(57.47,67.98)(58.42,67.68)(59.38,67.32)(60.33,66.87)(61.29,66.33)(62.24,65.69)(63.20,64.94)(64.16,64.07)(65.11,63.06)(66.06,61.93)(67.02,60.66)(67.97,59.26)(68.93,57.74)(69.88,56.11)(70.84,54.40)(71.80,52.62)(72.75,50.80)(73.70,48.99)(74.66,47.22)(75.62,45.52)(76.57,43.94)(77.53,42.53)(78.48,41.31)(79.44,40.33)(80.39,39.60)(81.34,39.16)(82.30,39.02)(83.26,39.18)(84.21,39.64)(85.17,40.38)(86.12,41.40)(87.08,42.66)(88.03,44.13)(88.99,45.78)(89.94,47.57)(90.90,49.48)(91.85,51.47)(92.81,53.51)(93.76,55.59)(94.71,57.68)(95.67,59.78)(96.63,61.90)(97.58,64.03)(98.53,66.19)(99.49,68.40)(100.45,70.68)(101.40,73.06)(102.35,75.56)(103.31,78.21)(104.27,81.01)(105.22,84.00)(106.17,87.16)(107.13,90.50)(108.08,93.99)(109.04,97.61)(109.99,101.32)(110.95,105.06)(111.90,108.77)(112.86,112.39)(113.81,115.83)(114.77,119.02)(115.72,121.88)(116.68,124.34)(117.63,126.33)(118.59,127.79)(119.55,128.68)(120.50,128.98)(121.45,128.68)(122.41,127.79)(123.37,126.33)(124.32,124.34)(125.28,121.88)(126.23,119.02)(127.19,115.83)(128.14,112.39)(129.10,108.77)(130.05,105.06)(131.00,101.32)(131.96,97.61)(132.92,93.99)(133.87,90.50)(134.83,87.16)(135.78,84.00)(136.74,81.01)(137.69,78.21)(138.64,75.56)(139.60,73.06)(140.56,70.68)(141.51,68.40)(142.46,66.19)(143.42,64.03)(144.38,61.90)(145.33,59.78)(146.28,57.68)(147.24,55.59)(148.20,53.51)(149.15,51.47)(150.10,49.48)(151.06,47.57)(152.02,45.78)(152.97,44.13)(153.92,42.66)(154.88,41.40)(155.84,40.38)(156.79,39.64)(157.75,39.18)(158.70,39.02)(159.66,39.16)(160.61,39.60)(161.56,40.33)(162.52,41.31)(163.47,42.53)(164.43,43.94)(165.38,45.52)(166.34,47.22)(167.29,48.99)(168.25,50.80)(169.21,52.62)(170.16,54.40)(171.12,56.11)(172.07,57.74)(173.03,59.26)(173.98,60.66)(174.94,61.93)(175.89,63.06)(176.84,64.07)(177.80,64.94)(178.75,65.69)(179.71,66.33)(180.67,66.87)(181.62,67.32)(182.58,67.68)(183.53,67.98)(184.49,68.22)(185.44,68.40)(186.39,68.55)(187.35,68.67)(188.31,68.75)(189.26,68.82)(190.21,68.87)(191.17,68.91)(192.13,68.93)(193.08,68.95)(194.03,68.97)(194.99,68.98)(195.95,68.99)(196.90,68.99)(197.85,68.99)(198.81,69.00)(199.77,69.00)(200.72,69.00)(201.67,69.00)(202.63,69.00)(203.59,69.00)(204.54,69.00)(205.50,69.00)(206.45,69.00)(207.41,69.00)(208.36,69.00)(209.31,69.00)(210.27,69.00)(211.22,69.00)(212.18,69.00)(213.13,69.00)(214.09,69.00)(215.04,69.00)(216.00,69.00)!}%
{\color{deep}\linethickness{1.3pt}\curvepts(25.00,68.67)(25.96,68.61)(26.91,68.55)(27.87,68.48)(28.82,68.41)(29.78,68.32)(30.73,68.22)(31.69,68.11)(32.64,67.98)(33.60,67.84)(34.55,67.68)(35.51,67.51)(36.46,67.32)(37.42,67.11)(38.37,66.88)(39.32,66.62)(40.28,66.34)(41.23,66.04)(42.19,65.71)(43.14,65.35)(44.10,64.96)(45.05,64.54)(46.01,64.10)(46.97,63.62)(47.92,63.11)(48.88,62.57)(49.83,61.99)(50.78,61.39)(51.74,60.75)(52.70,60.09)(53.65,59.39)(54.60,58.67)(55.56,57.93)(56.51,57.16)(57.47,56.37)(58.42,55.57)(59.38,54.76)(60.33,53.93)(61.29,53.11)(62.24,52.29)(63.20,51.47)(64.16,50.67)(65.11,49.89)(66.06,49.13)(67.02,48.41)(67.97,47.72)(68.93,47.09)(69.88,46.50)(70.84,45.98)(71.80,45.53)(72.75,45.16)(73.70,44.87)(74.66,44.67)(75.62,44.57)(76.57,44.58)(77.53,44.69)(78.48,44.92)(79.44,45.28)(80.39,45.76)(81.34,46.37)(82.30,47.11)(83.26,47.99)(84.21,49.00)(85.17,50.16)(86.12,51.45)(87.08,52.87)(88.03,54.43)(88.99,56.12)(89.94,57.94)(90.90,59.88)(91.85,61.94)(92.81,64.10)(93.76,66.37)(94.71,68.72)(95.67,71.16)(96.63,73.67)(97.58,76.24)(98.53,78.86)(99.49,81.51)(100.45,84.18)(101.40,86.86)(102.35,89.54)(103.31,92.19)(104.27,94.81)(105.22,97.37)(106.17,99.87)(107.13,102.29)(108.08,104.62)(109.04,106.84)(109.99,108.93)(110.95,110.89)(111.90,112.71)(112.86,114.36)(113.81,115.85)(114.77,117.16)(115.72,118.28)(116.68,119.21)(117.63,119.94)(118.59,120.46)(119.55,120.77)(120.50,120.88)(121.45,120.77)(122.41,120.46)(123.37,119.94)(124.32,119.21)(125.28,118.28)(126.23,117.16)(127.19,115.85)(128.14,114.36)(129.10,112.71)(130.05,110.89)(131.00,108.93)(131.96,106.84)(132.92,104.62)(133.87,102.29)(134.83,99.87)(135.78,97.37)(136.74,94.81)(137.69,92.19)(138.64,89.54)(139.60,86.86)(140.56,84.18)(141.51,81.51)(142.46,78.86)(143.42,76.24)(144.38,73.67)(145.33,71.16)(146.28,68.72)(147.24,66.37)(148.20,64.10)(149.15,61.94)(150.10,59.88)(151.06,57.94)(152.02,56.12)(152.97,54.43)(153.92,52.87)(154.88,51.45)(155.84,50.16)(156.79,49.00)(157.75,47.99)(158.70,47.11)(159.66,46.37)(160.61,45.76)(161.56,45.28)(162.52,44.92)(163.47,44.69)(164.43,44.58)(165.38,44.57)(166.34,44.67)(167.29,44.87)(168.25,45.16)(169.21,45.53)(170.16,45.98)(171.12,46.50)(172.07,47.09)(173.03,47.72)(173.98,48.41)(174.94,49.13)(175.89,49.89)(176.84,50.67)(177.80,51.47)(178.75,52.29)(179.71,53.11)(180.67,53.93)(181.62,54.76)(182.58,55.57)(183.53,56.37)(184.49,57.16)(185.44,57.93)(186.39,58.67)(187.35,59.39)(188.31,60.09)(189.26,60.75)(190.21,61.39)(191.17,61.99)(192.13,62.57)(193.08,63.11)(194.03,63.62)(194.99,64.10)(195.95,64.54)(196.90,64.96)(197.85,65.35)(198.81,65.71)(199.77,66.04)(200.72,66.34)(201.67,66.62)(202.63,66.88)(203.59,67.11)(204.54,67.32)(205.50,67.51)(206.45,67.68)(207.41,67.84)(208.36,67.98)(209.31,68.11)(210.27,68.22)(211.22,68.32)(212.18,68.41)(213.13,68.48)(214.09,68.55)(215.04,68.61)(216.00,68.67)!}%
\put(25.00,68.77){\color{orange}\circle*{3.3}}%
\put(34.55,67.53){\color{orange}\circle*{3.3}}%
\put(44.10,69.51){\color{orange}\circle*{3.3}}%
\put(53.65,70.46){\color{orange}\circle*{3.3}}%
\put(63.20,63.06){\color{orange}\circle*{3.3}}%
\put(72.75,50.29){\color{orange}\circle*{3.3}}%
\put(82.30,41.88){\color{orange}\circle*{3.3}}%
\put(91.85,48.30){\color{orange}\circle*{3.3}}%
\put(101.40,74.10){\color{orange}\circle*{3.3}}%
\put(110.95,107.65){\color{orange}\circle*{3.3}}%
\put(120.50,123.87){\color{orange}\circle*{3.3}}%
\put(130.05,108.56){\color{orange}\circle*{3.3}}%
\put(139.60,74.53){\color{orange}\circle*{3.3}}%
\put(149.15,46.96){\color{orange}\circle*{3.3}}%
\put(158.70,41.47){\color{orange}\circle*{3.3}}%
\put(168.25,51.90){\color{orange}\circle*{3.3}}%
\put(177.80,63.32){\color{orange}\circle*{3.3}}%
\put(187.35,68.71){\color{orange}\circle*{3.3}}%
\put(196.90,69.52){\color{orange}\circle*{3.3}}%
\put(206.45,69.03){\color{orange}\circle*{3.3}}%
\put(216.00,68.83){\color{orange}\circle*{3.3}}%
\put(30.0,123.6){\makebox(0,0)[l]{\setlength{\fboxsep}{1.3pt}\colorbox{white}{\color{orange}0.10 AU}}}%
\put(30.0,110.4){\makebox(0,0)[l]{\setlength{\fboxsep}{1.3pt}\colorbox{white}{\color{deep}0.20 AU}}}%
\put(259.0,147.0){\makebox(0,0)[l]{\color{ink}\textbf{B   Equivalent peak error from $K_h$ $(10^{-10})$}}}%
\put(353.5,7.0){\makebox(0,0)[]{\color{ink}Distance to each neighbor $h$ (AU)}}%
\put(254.0,39.0){\makebox(0,0)[r]{\color{ink}$4$}}%
{\color{grid}\linethickness{0.45pt}\Line(259.00,39.03)(448.00,39.03)}%
\put(254.0,60.8){\makebox(0,0)[r]{\color{ink}$8$}}%
{\color{grid}\linethickness{0.45pt}\Line(259.00,60.80)(448.00,60.80)}%
\put(254.0,82.6){\makebox(0,0)[r]{\color{ink}$16$}}%
{\color{grid}\linethickness{0.45pt}\Line(259.00,82.56)(448.00,82.56)}%
\put(254.0,104.3){\makebox(0,0)[r]{\color{ink}$32$}}%
{\color{grid}\linethickness{0.45pt}\Line(259.00,104.33)(448.00,104.33)}%
\put(254.0,126.1){\makebox(0,0)[r]{\color{ink}$64$}}%
{\color{grid}\linethickness{0.45pt}\Line(259.00,126.09)(448.00,126.09)}%
\put(259.0,21.0){\makebox(0,0)[]{\color{ink}0.1}}%
{\color{ink}\linethickness{0.45pt}\Line(259.00,30.00)(259.00,28.00)}%
\put(286.0,21.0){\makebox(0,0)[]{\color{ink}0.2}}%
{\color{ink}\linethickness{0.45pt}\Line(286.00,30.00)(286.00,28.00)}%
\put(313.0,21.0){\makebox(0,0)[]{\color{ink}0.3}}%
{\color{ink}\linethickness{0.45pt}\Line(313.00,30.00)(313.00,28.00)}%
\put(340.0,21.0){\makebox(0,0)[]{\color{ink}0.4}}%
{\color{ink}\linethickness{0.45pt}\Line(340.00,30.00)(340.00,28.00)}%
\put(367.0,21.0){\makebox(0,0)[]{\color{ink}0.5}}%
{\color{ink}\linethickness{0.45pt}\Line(367.00,30.00)(367.00,28.00)}%
\put(394.0,21.0){\makebox(0,0)[]{\color{ink}0.6}}%
{\color{ink}\linethickness{0.45pt}\Line(394.00,30.00)(394.00,28.00)}%
\put(421.0,21.0){\makebox(0,0)[]{\color{ink}0.7}}%
{\color{ink}\linethickness{0.45pt}\Line(421.00,30.00)(421.00,28.00)}%
\put(448.0,21.0){\makebox(0,0)[]{\color{ink}0.8}}%
{\color{ink}\linethickness{0.45pt}\Line(448.00,30.00)(448.00,28.00)}%
{\color{ink}\linethickness{0.45pt}\Line(259.00,30.00)(259.00,135.00)}%
{\color{ink}\linethickness{0.45pt}\Line(259.00,30.00)(448.00,30.00)}%
{\color{deep}\linethickness{1.15pt}\curvepts(259.00,82.41)(260.35,82.06)(261.70,81.68)(263.05,81.29)(264.40,80.88)(265.75,80.45)(267.10,80.00)(268.45,79.54)(269.80,79.05)(271.15,78.54)(272.50,78.02)(273.85,77.48)(275.20,76.91)(276.55,76.33)(277.90,75.73)(279.25,75.11)(280.60,74.47)(281.95,73.81)(283.30,73.13)(284.65,72.43)(286.00,71.72)(287.35,70.98)(288.70,70.23)(290.05,69.46)(291.40,68.67)(292.75,67.87)(294.10,67.06)(295.45,66.22)(296.80,65.38)(298.15,64.52)(299.50,63.65)(300.85,62.78)(302.20,61.89)(303.55,61.00)(304.90,60.10)(306.25,59.20)(307.60,58.30)(308.95,57.40)(310.30,56.51)(311.65,55.62)(313.00,54.73)(314.35,53.86)(315.70,53.00)(317.05,52.16)(318.40,51.33)(319.75,50.52)(321.10,49.74)(322.45,48.97)(323.80,48.22)(325.15,47.50)(326.50,46.81)(327.85,46.13)(329.20,45.48)(330.55,44.85)(331.90,44.25)(333.25,43.67)(334.60,43.10)(335.95,42.56)(337.30,42.03)(338.65,41.53)(340.00,41.04)(341.35,40.57)(342.70,40.11)(344.05,39.67)(345.40,39.25)(346.75,38.85)(348.10,38.47)(349.45,38.12)(350.80,37.78)(352.15,37.48)(353.50,37.21)(354.85,36.97)(356.20,36.77)(357.55,36.61)(358.90,36.50)(360.25,36.43)(361.60,36.41)(362.95,36.43)(364.30,36.51)(365.65,36.63)(367.00,36.80)(368.35,37.01)(369.70,37.27)(371.05,37.56)(372.40,37.88)(373.75,38.23)(375.10,38.60)(376.45,39.00)(377.80,39.40)(379.15,39.81)(380.50,40.22)(381.85,40.64)(383.20,41.04)(384.55,41.44)(385.90,41.83)(387.25,42.20)(388.60,42.55)(389.95,42.89)(391.30,43.20)(392.65,43.49)(394.00,43.76)(395.35,44.00)(396.70,44.23)(398.05,44.43)(399.40,44.60)(400.75,44.76)(402.10,44.90)(403.45,45.01)(404.80,45.11)(406.15,45.20)(407.50,45.27)(408.85,45.34)(410.20,45.39)(411.55,45.44)(412.90,45.48)(414.25,45.53)(415.60,45.57)(416.95,45.62)(418.30,45.68)(419.65,45.74)(421.00,45.81)(422.35,45.89)(423.70,45.98)(425.05,46.08)(426.40,46.20)(427.75,46.32)(429.10,46.46)(430.45,46.61)(431.80,46.76)(433.15,46.92)(434.50,47.09)(435.85,47.25)(437.20,47.42)(438.55,47.59)(439.90,47.75)(441.25,47.91)(442.60,48.06)(443.95,48.19)(445.30,48.32)(446.65,48.43)(448.00,48.53)!}%
\put(340.00,41.04){\color{deep}\circle*{4}}%
{\color{orange}\linethickness{1.15pt}\curvepts(259.00,130.86)(260.35,128.72)(261.70,126.48)(263.05,124.14)(264.40,121.72)(265.75,119.21)(267.10,116.64)(268.45,114.01)(269.80,111.34)(271.15,108.66)(272.50,105.97)(273.85,103.32)(275.20,100.70)(276.55,98.16)(277.90,95.70)(279.25,93.33)(280.60,91.07)(281.95,88.90)(283.30,86.82)(284.65,84.83)(286.00,82.92)(287.35,81.08)(288.70,79.31)(290.05,77.63)(291.40,76.06)(292.75,74.62)(294.10,73.36)(295.45,72.30)(296.80,71.47)(298.15,70.89)(299.50,70.54)(300.85,70.41)(302.20,70.45)(303.55,70.60)(304.90,70.83)(306.25,71.08)(307.60,71.31)(308.95,71.48)(310.30,71.57)(311.65,71.57)(313.00,71.47)(314.35,71.26)(315.70,70.94)(317.05,70.54)(318.40,70.06)(319.75,69.51)(321.10,68.92)(322.45,68.31)(323.80,67.70)(325.15,67.10)(326.50,66.54)(327.85,66.01)(329.20,65.52)(330.55,65.06)(331.90,64.62)(333.25,64.20)(334.60,63.77)(335.95,63.31)(337.30,62.82)(338.65,62.28)(340.00,61.69)(341.35,61.06)(342.70,60.40)(344.05,59.74)(345.40,59.10)(346.75,58.53)(348.10,58.07)(349.45,57.75)(350.80,57.61)(352.15,57.67)(353.50,57.91)(354.85,58.32)(356.20,58.87)(357.55,59.50)(358.90,60.17)(360.25,60.84)(361.60,61.46)(362.95,62.01)(364.30,62.46)(365.65,62.80)(367.00,63.02)(368.35,63.13)(369.70,63.13)(371.05,63.03)(372.40,62.85)(373.75,62.61)(375.10,62.34)(376.45,62.06)(377.80,61.80)(379.15,61.58)(380.50,61.41)(381.85,61.30)(383.20,61.25)(384.55,61.26)(385.90,61.30)(387.25,61.36)(388.60,61.42)(389.95,61.46)(391.30,61.46)(392.65,61.42)(394.00,61.32)(395.35,61.18)(396.70,61.00)(398.05,60.80)(399.40,60.62)(400.75,60.47)(402.10,60.40)(403.45,60.42)(404.80,60.56)(406.15,60.83)(407.50,61.23)(408.85,61.73)(410.20,62.32)(411.55,62.95)(412.90,63.59)(414.25,64.22)(415.60,64.79)(416.95,65.27)(418.30,65.67)(419.65,65.95)(421.00,66.11)(422.35,66.16)(423.70,66.11)(425.05,65.96)(426.40,65.74)(427.75,65.49)(429.10,65.22)(430.45,64.99)(431.80,64.81)(433.15,64.73)(434.50,64.76)(435.85,64.92)(437.20,65.19)(438.55,65.57)(439.90,66.03)(441.25,66.52)(442.60,67.02)(443.95,67.50)(445.30,67.91)(446.65,68.24)(448.00,68.46)!}%
\put(340.00,61.69){\color{orange}\circle*{4}}%
\put(444.0,127.1){\makebox(0,0)[r]{\setlength{\fboxsep}{1.3pt}\colorbox{white}{\color{deep}11 curves}}}%
\put(444.0,113.6){\makebox(0,0)[r]{\setlength{\fboxsep}{1.3pt}\colorbox{white}{\color{orange}21 narrower curves}}}%
\end{picture}\endgroup}
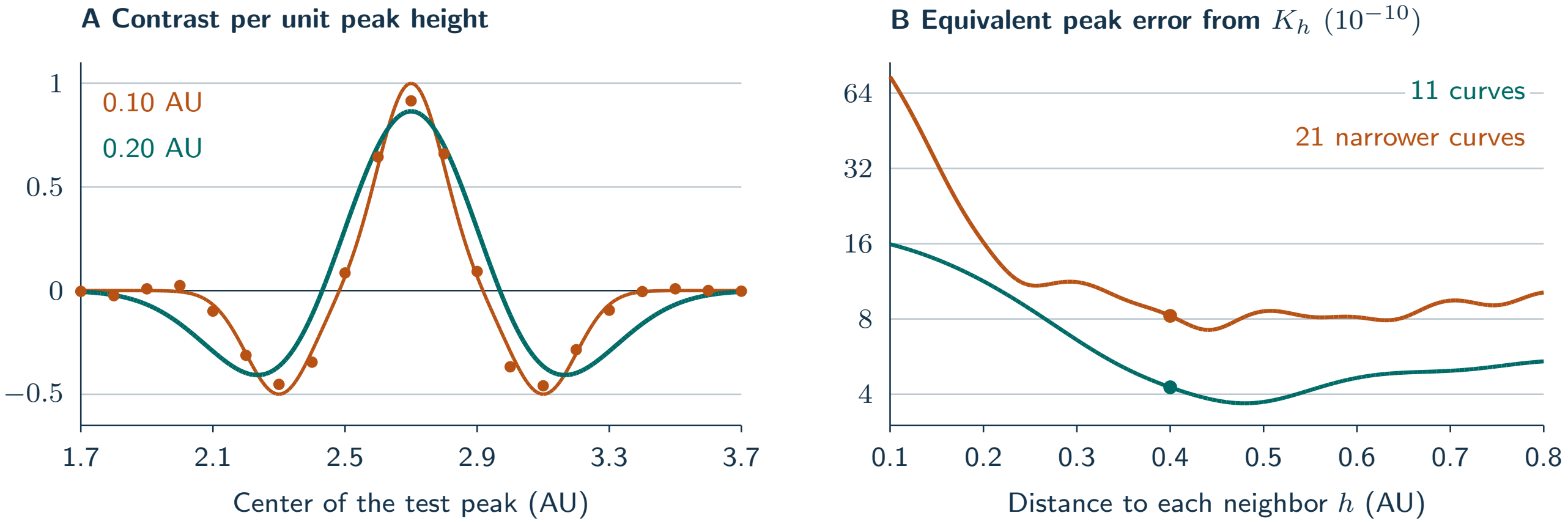
\capfig{fig:response}{\textbf{Recovering an artificial peak.} A shows the true contrast as a peak of either width moves across the belt. Dots show the eleven-curve response to the narrower peak. B converts the error of \(K_h(r_c)\) to the equivalent error in the height of a \(0.20\,\AU\) peak by dividing by \(1-\exp[-h^2/(2w^2)]\), with \(w=0.20\,\AU\). This conversion uses the contrast alone. The direct peak fit uses the whole pattern of sky positions. Dots mark \(h=0.4\,\AU\). The vertical axis in B is logarithmic. OpenAI Codex assisted with the plotting code.}

\calT{tab:basis}{Sensitivity to the radial model. Each row fits \(m\) amplitudes. Gaussian width and spacing are \(0.20\,\AU\) unless indicated. Compact cubics are smooth curves vanishing \(0.4\,\AU\) from each center. With \(x=r/(1\,\AU)\), the last row adds \(\ln x,x^3,(1+x)\exp(-x)\). The last three columns use units of \(10^{-10}\).}
\begin{tbl}
\begin{tabular*}{\linewidth}{@{\extracolsep{\fill}}lrrrrr@{}}
\toprule
Specification & \(m\)& Centers (AU)& \(\widehat K_c\)& \(s_K\)& \(B(K_c)\)\\ \midrule
Fixed peak &1&2.7& 0.09&1.64&3.31\\
Reference &11&1.7--3.7&\(-0.22\)&3.69&7.45\\
Extended outward &17&1.7--4.9&\(-0.01\)&3.69&7.24\\
Extended both ways &21&1.1--5.1&\(-0.05\)&3.69&7.29\\
Compact cubics &11&1.7--3.7&\(-0.08\)&3.80&7.54\\
Width 0.10 AU, original spacing &11&1.7--3.7&\(-0.21\)&4.09&8.22\\
Width and spacing 0.10 AU &21&1.7--3.7&\(-2.20\)&7.12&16.15\\
Reference plus three smooth terms &14&1.7--3.7&\(-0.21\)&3.69&7.43\\
\bottomrule
\end{tabular*}
\end{tbl}
\end{table}
\section{How reliable is the reconstruction?}\label{sec:checks}
\subsection{How much precision is lost in refitting the orbits?}
We hold the residual scale at \(s=1.106\) and first fit only the radial amplitudes (Figure~\ref{fig:front}B). Relative to this baseline, the standard error of \(K_c\) increases by a factor of 5.44 when we refit the orbital starting states and by 16.5 in the full fit. Recoil and photocenter shifts account for most of the additional loss of precision.

\subsection{Do the assigned position errors describe the observations?}\label{sec:axis}
Observations of one asteroid can share an error in the orbit model. Different asteroids observed in the same week can share a calibration error. We allow for both sources of correlation with a two-way cluster standard error \(s_{\rm cl}\) \citep[Sec.~S6.3]{dr4}. A cluster is a group of observations whose errors may be related. Appendix~\ref{app:implementation} gives the calculation \citep{cluster}.

We also check the two directions of each uncertainty ellipse separately. We divide the residual along each axis by the standard deviation assigned to that axis, square it, and average with a correction for the fitted parameters. Write \(M_p\) for the resulting mean square along the more precise direction and \(M_i\) for the less precise one. Each should be close to one if the assigned errors describe the data.

Figure~\ref{fig:weights} shows the change in \(K_c\) when we vary the orbit or error model. Table~\ref{tab:floor} follows both \(K_c\) and the peak height \(b_*\) of Section~\ref{sec:resolution}. The two measurements use the same positions, but the peak fit permits only one shape. It can therefore respond differently to a common calibration error.

\panel{\resizebox{0.90\linewidth}{!}{\begingroup\setlength{\unitlength}{1pt}\sffamily\fontsize{8.4}{9.1}\selectfont\color{ink}%
\begin{picture}(458,167)%
{\color{grid}\linethickness{0.45pt}\Line(180.88,20.00)(180.88,144.00)}%
\put(180.9,11.0){\makebox(0,0)[]{\color{ink}$-2$}}%
{\color{grid}\linethickness{0.45pt}\Line(235.69,20.00)(235.69,144.00)}%
\put(235.7,11.0){\makebox(0,0)[]{\color{ink}$-1$}}%
{\color{ink}\linethickness{0.45pt}\Line(290.50,20.00)(290.50,144.00)}%
\put(290.5,11.0){\makebox(0,0)[]{\color{ink}$0$}}%
{\color{grid}\linethickness{0.45pt}\Line(345.31,20.00)(345.31,144.00)}%
\put(345.3,11.0){\makebox(0,0)[]{\color{ink}$1$}}%
{\color{grid}\linethickness{0.45pt}\Line(400.12,20.00)(400.12,144.00)}%
\put(400.1,11.0){\makebox(0,0)[]{\color{ink}$2$}}%
\put(8.0,157.0){\makebox(0,0)[l]{\color{ink}\textbf{Fit specification}}}%
\put(290.0,157.0){\makebox(0,0)[]{\color{ink}\textbf{$K_c$ and pointwise 95\% interval}  $(10^{-9})$}}%
\put(8.0,135.0){\makebox(0,0)[l]{\color{ink}Reference}}%
{\color{deep}\linethickness{1.3pt}\Line(249.67,135.00)(328.88,135.00)}%
{\color{deep}\linethickness{1.1pt}\Line(249.67,132.00)(249.67,138.00)}%
{\color{deep}\linethickness{1.1pt}\Line(328.88,132.00)(328.88,138.00)}%
\put(289.28,135.00){\color{deep}\circle*{5}}%
\put(8.0,117.0){\makebox(0,0)[l]{\color{ink}14-day rotations}}%
{\color{deep}\linethickness{1.3pt}\Line(250.57,117.00)(329.65,117.00)}%
{\color{deep}\linethickness{1.1pt}\Line(250.57,114.00)(250.57,120.00)}%
{\color{deep}\linethickness{1.1pt}\Line(329.65,114.00)(329.65,120.00)}%
\put(290.11,117.00){\color{deep}\circle*{5}}%
\put(8.0,99.0){\makebox(0,0)[l]{\color{ink}Four more belt rings}}%
{\color{deep}\linethickness{1.3pt}\Line(243.70,99.00)(327.57,99.00)}%
{\color{deep}\linethickness{1.1pt}\Line(243.70,96.00)(243.70,102.00)}%
{\color{deep}\linethickness{1.1pt}\Line(327.57,96.00)(327.57,102.00)}%
\put(285.63,99.00){\color{deep}\circle*{5}}%
\put(8.0,81.0){\makebox(0,0)[l]{\color{ink}All radial recoils}}%
{\color{deep}\linethickness{1.3pt}\Line(257.06,81.00)(342.20,81.00)}%
{\color{deep}\linethickness{1.1pt}\Line(257.06,78.00)(257.06,84.00)}%
{\color{deep}\linethickness{1.1pt}\Line(342.20,78.00)(342.20,84.00)}%
\put(299.63,81.00){\color{deep}\circle*{5}}%
\put(8.0,63.0){\makebox(0,0)[l]{\color{ink}2 mas floor}}%
{\color{orange}\linethickness{1.3pt}\Line(192.99,63.00)(395.20,63.00)}%
{\color{orange}\linethickness{1.1pt}\Line(192.99,60.00)(192.99,66.00)}%
{\color{orange}\linethickness{1.1pt}\Line(395.20,60.00)(395.20,66.00)}%
\put(294.10,63.00){\color{orange}\circle*{5}}%
\put(8.0,45.0){\makebox(0,0)[l]{\color{ink}2 mas and all recoils}}%
{\color{orange}\linethickness{1.3pt}\Line(194.36,45.00)(412.05,45.00)}%
{\color{orange}\linethickness{1.1pt}\Line(194.36,42.00)(194.36,48.00)}%
{\color{orange}\linethickness{1.1pt}\Line(412.05,42.00)(412.05,48.00)}%
\put(303.21,45.00){\color{orange}\circle*{5}}%
\put(8.0,27.0){\makebox(0,0)[l]{\color{ink}2 mas, recoils and rings}}%
{\color{orange}\linethickness{1.3pt}\Line(183.22,27.00)(412.30,27.00)}%
{\color{orange}\linethickness{1.1pt}\Line(183.22,24.00)(183.22,30.00)}%
{\color{orange}\linethickness{1.1pt}\Line(412.30,24.00)(412.30,30.00)}%
\put(297.76,27.00){\color{orange}\circle*{5}}%
\end{picture}\endgroup}}
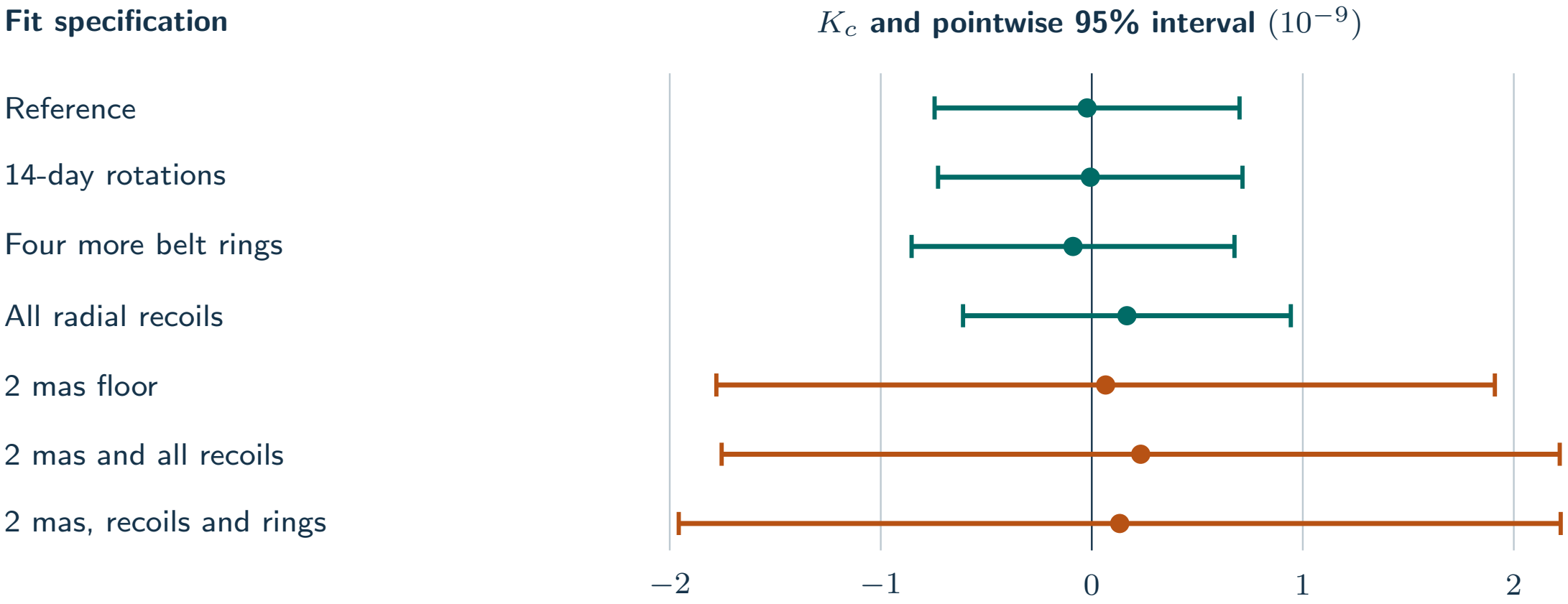
\capfig{fig:weights}{\textbf{The same observations under different assumptions.} Dots and bars show \(\widehat K_c\) and pointwise 95\% intervals. The second row changes weekly reference-frame rotations to rotations every 14 days. The added belt rings at 2.15, 2.50, 2.85 and \(3.20\,\AU\) each have an independent mass correction. The range spanned by the bars has no assigned confidence level. OpenAI Codex assisted with the plotting code.}

\calT{tab:floor}{Sensitivity to the added error per coordinate and to other accelerations. Estimates and errors are in \(10^{-10}\). The last column gives the largest magnitude of the extra central acceleration in the peak's pointwise 95\% interval, in \(10^{-13}\,{\rm m\,s^{-2}}\). The all-recoil fits allow radial recoil for every asteroid. The ring fits add the four rings in Figure~\ref{fig:weights}.}
\begin{tbl}
\begin{tabular*}{\linewidth}{@{\extracolsep{\fill}}llrrrrrrr@{}}
\toprule
Floor (mas)& Model & \(\widehat K_c\) & \(s_K\) & \(s_{\rm cl}(K_c)\) & \(\hat b_*\)& \(s_{b_*}\)& \(s_{\rm cl}(b_*)\)& \(a_c B(b_*)\)\\ \midrule
0 & Reference &0.77&2.50&3.91&\(-0.78\)&1.36&2.10&2.81\\
0.5 & Reference &\(-0.22\)&3.69&3.64&0.11&1.90&2.02&3.12\\
0.5 & All recoils &1.67&3.96&3.91&0.79&2.02&2.15&3.86\\
0.5 & Rings &\(-0.89\)&3.90&3.91&\(-0.91\)&2.03&2.17&3.98\\
2 & Reference &0.66&9.41&4.61&\(-0.81\)&4.55&2.73&7.92\\
2 & All recoils &2.32&10.13&5.21&\(-0.02\)&4.84&2.89&7.74\\
2 & All recoils and rings &1.32&10.66&5.41&\(-1.05\)&5.17&3.01&9.09\\
\bottomrule
\end{tabular*}
\end{tbl}
\end{table}

At 0.5 mas we find \(M_p=0.911\), \(M_i=1.482\) and \(\chi^2/\nu=1.223\). Independent Gaussian errors would give a scatter of only \(\sqrt{2/\nu}=0.00244\) about unity for the last quantity. A common rescaling cannot bring both axes to unity. This matters because the precise direction carries 99.48\% of the squared weights for \(K_c\) and 99.55\% for \(b_*\) (Appendix~\ref{sec:coverage}). With 2 mas added, \(M_p=0.197\) and \(M_i=1.464\). The extra error then greatly exceeds the scatter needed along the precise direction. Unequal residual variances also occur in the sample of \citet[Section~S6.5]{dr4}.

Bright images merit particular care \citep{r23}. Doubling the assigned errors in both coordinates for transits brighter than magnitude 16 in Gaia's broad optical band raises the peak endpoint from 3.12 to \(3.51\) in units of \(10^{-13}\,{\rm m\,s^{-2}}\).

The peak endpoint increases by a factor of 2.92 between the reference fit and the last row of Table~\ref{tab:floor}. Most of this change comes from the assigned position errors. These alternatives illustrate sensitivity to modeling choices. They give no probability distribution for the systematic error.

\lead{Testing the full profile}Let \(\mathsf V_{\rm cl}\) be the cluster covariance matrix of the fitted amplitudes. The Wald statistic \(W=\hat{\mathbf b}^{\mathsf T}\mathsf V_{\rm cl}^{-1}\hat{\mathbf b}\) measures their squared distance from zero in units of this covariance. For many groups its null distribution is approximately chi-square with eleven degrees of freedom. At the reference floor we find \(W=5.49\), \(p=0.905\), consistent with the formal null test. With no added floor, the formal test gives \(p=0.0115\) and the cluster test \(p=0.408\). The apparent discrepancy is sensitive to error correlations.

\subsection{Does the result persist in other samples?}\label{sec:validation}
\lead{Previously unused asteroids}Before obtaining new observations we fixed the radial model, the three distances and the 0.5 mas floor. Among previously unrequested objects with \(q>1.67\,\AU\), we chose the 200 largest values of \(e^2w_{\rm sel}\) in each of five semimajor-axis intervals with edges \(1.8,2.25,2.55,2.90,3.30,4.50\,\AU\). One object failed the transit requirements. Fitting the 57,365 transits of the remaining 999 separately gives
\begin{equation}\label{eq:held}
 \widehat K_{c,\rm check}=(2.58\pm1.81)\ee{-9},\qquad s_{\rm cl}=1.94\ee{-9}.
\end{equation}
The fixed peak gives \(\hat b_*=(3.49\pm3.79)\ee{-10}\), with a cluster error of \(4.04\ee{-10}\). Both samples share Gaia calibration, and 828 of the 999 meet the orbital cuts of the eccentric main-belt group in Table~\ref{tab:selection} but rank below its original selection threshold. The 4.91 times larger formal error on \(K_c\) limits the power of this check. Accounting for the 279 observing weeks common to the samples gives a difference of 1.32 cluster standard errors in \(K_c\). The test of equality of all eleven heights gives \(p=0.170\) (Appendix~\ref{sec:coverage}).

Estimating the position errors from the additional sample gives a similar peak limit of \(2.85\ee{-13}\,{\rm m\,s^{-2}}\), although that sample contains too few bright images to calibrate their errors separately (Appendix~\ref{sec:coverage}).

\lead{Orbital inclination}\label{sec:incline}A flattened belt may affect asteroids differently according to the tilt of their orbits relative to Earth's orbital plane. We matched 544 pairs observed on both sides of \(2.7\,\AU\), with one inclination below \(8^\circ\) and one at least \(12^\circ\). We matched both extremes of the observed solar distance, the arc and the number of transits to within \(0.12\,\AU\), 250 days and 20 transits, respectively. We found as many disjoint pairs as possible and then minimized the total squared mismatch after dividing each difference by its tolerance (Appendix~\ref{sec:coverage}).

Both central contrasts are consistent with zero. Testing whether all eleven heights vanish in the low-inclination group gives \(W=29.51\). The chi-square approximation gives \(p=0.0019\). We call this probability nominal because the approximation can overstate the evidence. This test asks whether one group departs from zero. To learn whether the groups differ, we must compare their profiles directly.

Fitting each group separately and accounting for errors shared in the same week gives \(W=16.65\) and nominal \(p=0.119\) for the difference. Allowing correlations to persist for eight weeks makes the result sensitive to where the blocks of weeks begin (Appendix~\ref{sec:coverage}).

Because both groups share Gaia's reference frame, we also fitted them together, with separate radial profiles but common calibration and gravitational nuisance parameters. The weekly test of equal profiles then gives a nominal \(p=0.027\). To see where they differ, recall that \(D(r)\) compares the fractional excess at \(r\) with that at \(2.7\,\AU\). The largest low-minus-high differences in \(D\), in units of their weekly cluster errors, are \(+2.80\) at 2.9, \(+2.63\) at 2.1 and \(+2.50\) at \(2.3\,\AU\). Because all share a reference, their contributions to the joint statistic cannot be separated this way. The test comparing just the two fixed peak heights gives \(p=0.77\).

We examined several such comparisons while exploring the data. Even with independent Gaussian errors, the nominal 5\% test of equal profiles in the shared fit rejected equality in 10.33\% of simulations (Appendix~\ref{sec:coverage}). The data give no reliable evidence for an inclination-dependent force.

\subsection{Can a single asteroid change the result?}\label{sec:restore}
Gaia's orbit fit can reject both bad positions and observations sensitive to an unmodeled force. We restored 17,600 rejected CCD observations that passed both astrometric outcome flags, keeping the same objects. The precise-axis mean square rose from 0.91 to 40.08.

Table~\ref{tab:rejection} shows that the two fits even move in opposite directions. A single peak must account for the whole signal, whereas a contrast is inferred in the presence of ten other freely varying components.

\calT{tab:rejection}{Effect of catalog rejection on the three-radius contrast and the specified peak. Estimates and errors are in \(10^{-10}\). The last two rows start from the restored sample and use different treatments of large residuals. The errors condition on the final weights or selection.}
\begin{tbl}
\begin{tabular*}{\linewidth}{@{\extracolsep{\fill}}lrrrrrrr@{}}
\toprule
Treatment & Transits &\(\widehat K_c\)& \(s_K\)& \(s_{\rm cl}(K_c)\)&\(\hat b_*\)&\(s_{b_*}\)&\(s_{\rm cl}(b_*)\)\\ \midrule
Catalog acceptance &183,497&\(-0.22\)&3.69&3.64&0.11&1.90&2.02\\
Restore usable rejections &185,926&\(-44.51\)&14.30&49.66&48.33&7.39&40.91\\
Restore and omit (6170) &185,873&5.73&13.75&6.37&7.16&7.10&5.26\\
Downweight outliers &185,926&\(-0.56\)&3.92&3.90&0.80&2.03&2.23\\
Single rejection pass &184,136&\(-2.01\)&3.68&3.86&1.35&1.91&2.19\\
\bottomrule
\end{tabular*}
\end{tbl}
\end{table}

In the accepted sample, the largest share of the squared coordinate weights of any one object is 0.86\% for \(K_c\), from (273), and 0.99\% for the peak, from (1110). A small share can still matter if the residual is large. Appendix~\ref{sec:coverage} tests the removal of influential observations in these accepted data.

The restored peak lies 6.54 formal but only 1.18 cluster standard errors above zero. The corresponding distances below zero for \(K_c\) are 3.11 and 0.90. One object, (6170), dominates both shifts. We selected it for removal after inspection. Downweighting outliers instead \citep{huber} gives estimates close to zero. A few weights were still changing at iteration 25.

As a separate check we applied a single rule to every restored orbit. After a joint eleven-component fit, we dropped the 1,650 transits whose weighted residual pairs had length greater than five. We reapplied the minimum arc and transit cuts and refitted the linear model for 3,420 remaining objects. The peak endpoint is \(4.14\ee{-13}\,{\rm m\,s^{-2}}\). These checks cannot establish whether the original orbit-based selection would retain a real signal.

\subsection{Can the analysis recover a known signal?}\label{sec:sim}
We integrated all 3,437 orbits with and without a Gaussian excess of height \(10^{-9}\) and width \(0.20\,\AU\) centered at \(2.7\,\AU\). After including the observer response and refitting the linear model, we recovered \(0.999998\)\unskip\ times the predicted change in \(K_c\) of \(8.64665\ee{-10}\). This checks the calculation using the same force model in both steps.

We tested \emph{coverage}, the fraction of trials in which a nominal 95\% interval contains its input. We first considered the two pointwise intervals. In 4,000 simulations per scenario, the combined extra errors reduced coverage to 93.60\% for \(K_c\) and 90.43\% for the peak. Doubling those disturbances reduced it to 89.45\% and 79.70\%, respectively (Appendix~\ref{sec:coverage}). In the combined test the scatter predicted for the peak grew by 17\%, while its mean quoted error grew by only 0.6\%. Appendix~\ref{sec:jointcoverage} tests simultaneous coverage. Under the same disturbances the wider interval for \(K_c\) alone can remain conservative even when the procedure fails to cover all weighted sums together. Actual Gaia coverage depends on the unknown size and structure of the errors.

To preserve real outlier magnitudes, we randomly reversed or retained the signs of the fitted residuals by asteroid or, separately, by week \citep{wild}. In 10,000 refits per grouping and sample, coverage for \(K_c\) was 95.22\% and 98.75\% for accepted data, and 0.40\% and 92.69\% after reinstatement. Reversing all residuals of (6170) together preserves its extreme influence. These conditional tests cannot predict how often such an object would occur.
\section{How does the asteroid measurement compare with planetary tests?}\label{sec:planets}
\subsection{Using the same force law for a planet and an asteroid}
The three radii in \(K_c\) all lie outside the orbit of Mars. To compare the asteroid and planetary measurements we must specify the force also at the distances sampled by the planets. We choose one function \(F(r)\) at a time and fit a single dimensionless amplitude \(b\) in \(\Delta(r)=bF(r)\), refitting the orbital and nuisance parameters.

\lead{What a planet measures}The point of closest approach to the Sun is called perihelion. An additional radial acceleration can slowly turn the ellipse, changing the longitude \(\varpi\) that locates perihelion. This rotation is called perihelion precession. We calculate the additional rate averaged over one orbit. On an ellipse of semimajor axis \(a\) and eccentricity \(e\), let \(f\) be the angle from perihelion to the planet as seen from the Sun (true anomaly). The distance is \(r(f)=a(1-e^2)/(1+e\cos f)\), and \(n=\sqrt{\muS/a^3}\) is the mean angular speed.

For a planet labeled \(p\), define \(\mathcal D_p\) as its mean additional precession rate per unit \(b\). Angle brackets denote the orbital average and a prime denotes a radial derivative. To first order in the added force \citep{adkins,schmidt,r8,bessel},
\begin{equation}\label{eq:planet}
 \mathcal D_p=\frac{\langle\dot\varpi\rangle}{b}=\frac{n}{2\pi e}
 \int_0^{2\pi}\!\![F(r(f))-F(a)]\cos f\,df,\qquad
 \lim_{e\to0}\mathcal D_p=-\frac{na}{2}F'(a).
\end{equation}
The time spent per unit angle grows as \(r^2\), canceling the \(r^{-2}\) in the force. Subtracting \(F(a)\) makes explicit that a constant fractional change gives no precession. The nearly circular limit shows that a planet probes the local slope of the fractional excess.

\lead{Converting a measured rate to an amplitude}The 2011 Ephemerides of Planets and the Moon (EPM2011) fit reports the extra rate \(v_p\) left after modeling known effects and its uncertainty \(s_p\) \citep{r9}. We estimate a comparison scale \(B_p=(|v_p|+1.96s_p)/|\mathcal D_p|\). For Mars the numerator is \(0.20+1.96(0.37)=0.9252\) microarcseconds per year. One microarcsecond is one thousandth of a milliarcsecond. The published uncertainties account for variations in the set of parameters fitted in EPM2011 \citep[Table~5]{r9}. We use 1.96 to define a common comparison scale. Assigning the entire residual to one force omits correlations among planets and readjustment of the ephemeris. Consequently \(B_p\) has no calibrated 95\% coverage for the new force.

\subsection{Power laws, exponentials and a Yukawa interaction}
Write \(x=r/r_0\), with \(r_0=1\,\AU\). A power \(F=x^k\) with exponent \(k\) gives an additional acceleration proportional to \(r^{k-2}\), since the fractional excess multiplies the Newtonian pull. A small shift \(\delta\) of the inverse-square exponent gives \(\Delta=x^\delta-1\simeq\delta\ln x\), so the first row measures \(b=\delta\) for an acceleration proportional to \(r^{-2+\delta}\) \citep{hall}.

In particular, \(x^2\) gives a constant additional acceleration and \(x^3\) gives one proportional to distance, as inside a sphere of uniform density.

Let \(\lambda\) denote the interaction range. An exponential change in the force fraction has \(F=\exp(-r/\lambda)\). A Yukawa interaction adds a potential per unit mass \(-\muS b\exp(-r/\lambda)/r\). Differentiating it gives the extra factor \(1+r/\lambda\) in the force \citep{yuk,bern,mari}. We fix \(\lambda=1\,\AU\) in both cases. Table~\ref{tab:benchmark} compares the fitted asteroid amplitudes with the smallest direct estimate among the six planets in Table~\ref{tab:rates}.

\calT{tab:benchmark}{One force shape per fit. The asteroid columns give the dimensionless amplitude, its formal standard error \(s_b\) and the largest magnitude \(B(b)\) in its pointwise 95\% interval. The last columns identify the smallest direct planetary estimate and the planet supplying it. Smaller values correspond to tighter restrictions.}
\begin{tbl}
\begin{tabular*}{\linewidth}{@{\extracolsep{\fill}}llrrrl@{}}
\toprule
Modification & \(F\) & \(\hat b\pm s_b\)& \(B(b)\)& Smallest \(B_p\)& Planet\\ \midrule
Exponent shift &\(\ln x\)&\((1.59\pm2.34)\ee{-10}\)&\(6.17\ee{-10}\)&\(2.68\ee{-12}\)&Mars\\
Steep power & \(x^{-4}\)&\((-1.13\pm1.82)\ee{-11}\)&\(4.71\ee{-11}\)&\(1.34\ee{-13}\)&Mercury\\
Constant acceleration & \(x^2\)&\((1.06\pm2.88)\ee{-11}\)&\(6.71\ee{-11}\)&\(5.81\ee{-13}\)&Mars\\
Uniform density & \(x^3\)&\((2.50\pm8.04)\ee{-12}\)&\(1.83\ee{-11}\)&\(2.17\ee{-13}\)&Saturn\\
Exponential force & \(\exp(-x)\)&\((-6.06\pm7.97)\ee{-10}\)&\(2.17\ee{-9}\)&\(8.06\ee{-12}\)&Mars\\
Yukawa potential &\((1+x)\exp(-x)\)&\((-2.99\pm4.92)\ee{-10}\)&\(1.26\ee{-9}\)&\(5.32\ee{-12}\)&Mars\\
\bottomrule
\end{tabular*}
\end{tbl}
\end{table}

\lead{Smooth forces}The planetary estimates are tighter for all six profiles. For a Yukawa interaction of range \(1\,\AU\), the direct Mars estimate is about 240 times smaller than the asteroid endpoint. In physical units, the asteroid data alone give a two-sided interval extending to \(3.98\ee{-13}\,{\rm m\,s^{-2}}\) for a constant inward acceleration and a one-sided 95\% upper limit of \(2.23\ee{-15}\,{\rm kg\,m^{-3}}\) for a uniform density (Appendix~\ref{app:physical}). The steep power law gives particular weight to close approaches to the Sun. Omitting asteroid (40267) raises its endpoint from \(4.71\ee{-11}\) to \(1.03\ee{-10}\), while the endpoint for \(K_c\) changes by less than 0.1\%.

\subsection{Why the part of a peak that reaches Mars matters}\label{sec:tails}
A force concentrated near \(2.7\,\AU\) can be strong in the asteroid belt and extremely weak over the orbit of Mars. To quantify how much the comparison depends on this assumption, let \(F_{0.20}\) and \(F_{0.40}\) be Gaussian functions of unit height centered at \(2.7\,\AU\), with standard deviations 0.20 and \(0.40\,\AU\). Let \(f_b\), between zero and one, be the fraction of the central height supplied by the broader function. We test
\[
 F(r)=(1-f_b)F_{0.20}(r)+f_b F_{0.40}(r).
\]
Mars reaches \(a(1+e)=1.666\,\AU\). The broad profile produces about 27,300 times the direct precession of the narrow one per unit central height. Changing \(f_b\) leaves the central height fixed. For each mixture we refit the asteroid amplitude and recompute the Mars response (Figure~\ref{fig:tail}).

\figplot{\begingroup\setlength{\unitlength}{1pt}\sffamily\fontsize{8.4}{9.1}\selectfont\color{ink}%
\begin{picture}(458,154)%
\put(27.0,143.0){\makebox(0,0)[l]{\color{ink}\textbf{A   Two peaks of equal height}}}%
\put(121.5,7.0){\makebox(0,0)[]{\color{ink}Solar distance (AU)}}%
\put(22.0,30.0){\makebox(0,0)[r]{\color{ink}$0$}}%
{\color{ink}\linethickness{0.45pt}\Line(27.00,30.00)(216.00,30.00)}%
\put(22.0,54.0){\makebox(0,0)[r]{\color{ink}$0.25$}}%
{\color{grid}\linethickness{0.45pt}\Line(27.00,54.05)(216.00,54.05)}%
\put(22.0,78.1){\makebox(0,0)[r]{\color{ink}$0.5$}}%
{\color{grid}\linethickness{0.45pt}\Line(27.00,78.10)(216.00,78.10)}%
\put(22.0,102.1){\makebox(0,0)[r]{\color{ink}$0.75$}}%
{\color{grid}\linethickness{0.45pt}\Line(27.00,102.14)(216.00,102.14)}%
\put(22.0,126.2){\makebox(0,0)[r]{\color{ink}$1$}}%
{\color{grid}\linethickness{0.45pt}\Line(27.00,126.19)(216.00,126.19)}%
\put(27.0,21.0){\makebox(0,0)[]{\color{ink}1.5}}%
{\color{ink}\linethickness{0.45pt}\Line(27.00,30.00)(27.00,28.00)}%
\put(58.5,21.0){\makebox(0,0)[]{\color{ink}1.9}}%
{\color{ink}\linethickness{0.45pt}\Line(58.50,30.00)(58.50,28.00)}%
\put(90.0,21.0){\makebox(0,0)[]{\color{ink}2.3}}%
{\color{ink}\linethickness{0.45pt}\Line(90.00,30.00)(90.00,28.00)}%
\put(121.5,21.0){\makebox(0,0)[]{\color{ink}2.7}}%
{\color{ink}\linethickness{0.45pt}\Line(121.50,30.00)(121.50,28.00)}%
\put(153.0,21.0){\makebox(0,0)[]{\color{ink}3.1}}%
{\color{ink}\linethickness{0.45pt}\Line(153.00,30.00)(153.00,28.00)}%
\put(184.5,21.0){\makebox(0,0)[]{\color{ink}3.5}}%
{\color{ink}\linethickness{0.45pt}\Line(184.50,30.00)(184.50,28.00)}%
\put(216.0,21.0){\makebox(0,0)[]{\color{ink}3.9}}%
{\color{ink}\linethickness{0.45pt}\Line(216.00,30.00)(216.00,28.00)}%
{\color{ink}\linethickness{0.45pt}\Line(27.00,30.00)(27.00,131.00)}%
{\color{ink}\linethickness{0.45pt}\Line(27.00,30.00)(216.00,30.00)}%
{\color{muted}\linethickness{0.85pt}\Line(40.07,30.00)(40.07,32.89)}%
{\color{muted}\linethickness{0.85pt}\Line(40.07,35.48)(40.07,38.37)}%
{\color{muted}\linethickness{0.85pt}\Line(40.07,40.97)(40.07,43.85)}%
{\color{muted}\linethickness{0.85pt}\Line(40.07,46.45)(40.07,49.33)}%
{\color{muted}\linethickness{0.85pt}\Line(40.07,51.93)(40.07,54.82)}%
{\color{muted}\linethickness{0.85pt}\Line(40.07,57.41)(40.07,60.30)}%
{\color{muted}\linethickness{0.85pt}\Line(40.07,62.90)(40.07,65.78)}%
{\color{muted}\linethickness{0.85pt}\Line(40.07,68.38)(40.07,71.27)}%
{\color{muted}\linethickness{0.85pt}\Line(40.07,73.86)(40.07,76.75)}%
{\color{muted}\linethickness{0.85pt}\Line(40.07,79.35)(40.07,82.23)}%
{\color{muted}\linethickness{0.85pt}\Line(40.07,84.83)(40.07,87.71)}%
{\color{muted}\linethickness{0.85pt}\Line(40.07,90.31)(40.07,93.20)}%
{\color{muted}\linethickness{0.85pt}\Line(40.07,95.79)(40.07,98.68)}%
{\color{muted}\linethickness{0.85pt}\Line(40.07,101.28)(40.07,104.16)}%
{\color{muted}\linethickness{0.85pt}\Line(40.07,106.76)(40.07,109.65)}%
\put(36.1,119.5){\makebox(0,0)[l]{\setlength{\fboxsep}{1.3pt}\colorbox{white}{\color{muted}Mars}}}%
\put(36.1,108.9){\makebox(0,0)[l]{\setlength{\fboxsep}{1.3pt}\colorbox{white}{\color{muted}1.666 AU}}}%
{\color{deep}\linethickness{1.45pt}\curvepts(27.00,30.00)(27.79,30.00)(28.58,30.00)(29.36,30.00)(30.15,30.00)(30.94,30.00)(31.73,30.00)(32.51,30.00)(33.30,30.00)(34.09,30.00)(34.88,30.00)(35.66,30.00)(36.45,30.00)(37.24,30.00)(38.03,30.00)(38.81,30.00)(39.60,30.00)(40.39,30.00)(41.17,30.00)(41.96,30.00)(42.75,30.00)(43.54,30.00)(44.33,30.00)(45.11,30.00)(45.90,30.00)(46.69,30.00)(47.48,30.00)(48.26,30.00)(49.05,30.00)(49.84,30.00)(50.62,30.00)(51.41,30.00)(52.20,30.01)(52.99,30.01)(53.78,30.01)(54.56,30.01)(55.35,30.01)(56.14,30.02)(56.92,30.02)(57.71,30.03)(58.50,30.03)(59.29,30.04)(60.07,30.05)(60.86,30.06)(61.65,30.07)(62.44,30.09)(63.23,30.10)(64.01,30.12)(64.80,30.15)(65.59,30.18)(66.38,30.21)(67.16,30.25)(67.95,30.30)(68.74,30.35)(69.53,30.42)(70.31,30.49)(71.10,30.57)(71.89,30.67)(72.68,30.79)(73.46,30.92)(74.25,31.07)(75.04,31.24)(75.83,31.44)(76.61,31.66)(77.40,31.91)(78.19,32.19)(78.98,32.51)(79.76,32.87)(80.55,33.28)(81.34,33.73)(82.13,34.23)(82.91,34.78)(83.70,35.40)(84.49,36.08)(85.28,36.83)(86.06,37.65)(86.85,38.55)(87.64,39.54)(88.43,40.61)(89.21,41.76)(90.00,43.02)(90.79,44.37)(91.58,45.82)(92.36,47.38)(93.15,49.04)(93.94,50.80)(94.72,52.68)(95.51,54.66)(96.30,56.74)(97.09,58.94)(97.88,61.23)(98.66,63.62)(99.45,66.10)(100.24,68.67)(101.03,71.32)(101.81,74.04)(102.60,76.82)(103.39,79.65)(104.17,82.53)(104.96,85.43)(105.75,88.34)(106.54,91.26)(107.33,94.16)(108.11,97.03)(108.90,99.85)(109.69,102.61)(110.48,105.29)(111.26,107.87)(112.05,110.35)(112.84,112.69)(113.62,114.89)(114.41,116.93)(115.20,118.80)(115.99,120.48)(116.78,121.96)(117.56,123.23)(118.35,124.29)(119.14,125.11)(119.92,125.71)(120.71,126.07)(121.50,126.19)(122.29,126.07)(123.07,125.71)(123.86,125.11)(124.65,124.29)(125.44,123.23)(126.22,121.96)(127.01,120.48)(127.80,118.80)(128.59,116.93)(129.38,114.89)(130.16,112.69)(130.95,110.35)(131.74,107.87)(132.52,105.29)(133.31,102.61)(134.10,99.85)(134.89,97.03)(135.68,94.16)(136.46,91.26)(137.25,88.34)(138.04,85.43)(138.82,82.53)(139.61,79.65)(140.40,76.82)(141.19,74.04)(141.98,71.32)(142.76,68.67)(143.55,66.10)(144.34,63.62)(145.12,61.23)(145.91,58.94)(146.70,56.74)(147.49,54.66)(148.28,52.68)(149.06,50.80)(149.85,49.04)(150.64,47.38)(151.43,45.82)(152.21,44.37)(153.00,43.02)(153.79,41.76)(154.57,40.61)(155.36,39.54)(156.15,38.55)(156.94,37.65)(157.73,36.83)(158.51,36.08)(159.30,35.40)(160.09,34.78)(160.88,34.23)(161.66,33.73)(162.45,33.28)(163.24,32.87)(164.03,32.51)(164.81,32.19)(165.60,31.91)(166.39,31.66)(167.18,31.44)(167.96,31.24)(168.75,31.07)(169.54,30.92)(170.33,30.79)(171.11,30.67)(171.90,30.57)(172.69,30.49)(173.48,30.42)(174.26,30.35)(175.05,30.30)(175.84,30.25)(176.63,30.21)(177.41,30.18)(178.20,30.15)(178.99,30.12)(179.78,30.10)(180.56,30.09)(181.35,30.07)(182.14,30.06)(182.92,30.05)(183.71,30.04)(184.50,30.03)(185.29,30.03)(186.08,30.02)(186.86,30.02)(187.65,30.01)(188.44,30.01)(189.23,30.01)(190.01,30.01)(190.80,30.01)(191.59,30.00)(192.38,30.00)(193.16,30.00)(193.95,30.00)(194.74,30.00)(195.53,30.00)(196.31,30.00)(197.10,30.00)(197.89,30.00)(198.68,30.00)(199.46,30.00)(200.25,30.00)(201.04,30.00)(201.83,30.00)(202.61,30.00)(203.40,30.00)(204.19,30.00)(204.98,30.00)(205.76,30.00)(206.55,30.00)(207.34,30.00)(208.13,30.00)(208.91,30.00)(209.70,30.00)(210.49,30.00)(211.28,30.00)(212.06,30.00)(212.85,30.00)(213.64,30.00)(214.43,30.00)(215.21,30.00)(216.00,30.00)!}%
{\color{orange}\linethickness{1.45pt}\curvepts(27.00,31.07)(27.79,31.15)(28.58,31.24)(29.36,31.33)(30.15,31.44)(30.94,31.54)(31.73,31.66)(32.51,31.78)(33.30,31.91)(34.09,32.05)(34.88,32.19)(35.66,32.35)(36.45,32.51)(37.24,32.69)(38.03,32.87)(38.81,33.07)(39.60,33.28)(40.39,33.49)(41.17,33.73)(41.96,33.97)(42.75,34.23)(43.54,34.50)(44.33,34.78)(45.11,35.08)(45.90,35.40)(46.69,35.73)(47.48,36.08)(48.26,36.45)(49.05,36.83)(49.84,37.23)(50.62,37.65)(51.41,38.09)(52.20,38.55)(52.99,39.03)(53.78,39.54)(54.56,40.06)(55.35,40.61)(56.14,41.17)(56.92,41.76)(57.71,42.38)(58.50,43.02)(59.29,43.68)(60.07,44.37)(60.86,45.08)(61.65,45.82)(62.44,46.59)(63.23,47.38)(64.01,48.19)(64.80,49.04)(65.59,49.91)(66.38,50.80)(67.16,51.73)(67.95,52.68)(68.74,53.65)(69.53,54.66)(70.31,55.69)(71.10,56.74)(71.89,57.83)(72.68,58.94)(73.46,60.07)(74.25,61.23)(75.04,62.41)(75.83,63.62)(76.61,64.85)(77.40,66.10)(78.19,67.38)(78.98,68.67)(79.76,69.99)(80.55,71.32)(81.34,72.67)(82.13,74.04)(82.91,75.42)(83.70,76.82)(84.49,78.23)(85.28,79.65)(86.06,81.09)(86.85,82.53)(87.64,83.97)(88.43,85.43)(89.21,86.88)(90.00,88.34)(90.79,89.80)(91.58,91.26)(92.36,92.71)(93.15,94.16)(93.94,95.60)(94.72,97.03)(95.51,98.44)(96.30,99.85)(97.09,101.24)(97.88,102.61)(98.66,103.96)(99.45,105.29)(100.24,106.59)(101.03,107.87)(101.81,109.12)(102.60,110.35)(103.39,111.53)(104.17,112.69)(104.96,113.81)(105.75,114.89)(106.54,115.93)(107.33,116.93)(108.11,117.88)(108.90,118.80)(109.69,119.66)(110.48,120.48)(111.26,121.24)(112.05,121.96)(112.84,122.62)(113.62,123.23)(114.41,123.79)(115.20,124.29)(115.99,124.73)(116.78,125.11)(117.56,125.44)(118.35,125.71)(119.14,125.92)(119.92,126.07)(120.71,126.16)(121.50,126.19)(122.29,126.16)(123.07,126.07)(123.86,125.92)(124.65,125.71)(125.44,125.44)(126.22,125.11)(127.01,124.73)(127.80,124.29)(128.59,123.79)(129.38,123.23)(130.16,122.62)(130.95,121.96)(131.74,121.24)(132.52,120.48)(133.31,119.66)(134.10,118.80)(134.89,117.88)(135.68,116.93)(136.46,115.93)(137.25,114.89)(138.04,113.81)(138.82,112.69)(139.61,111.53)(140.40,110.35)(141.19,109.12)(141.98,107.87)(142.76,106.59)(143.55,105.29)(144.34,103.96)(145.12,102.61)(145.91,101.24)(146.70,99.85)(147.49,98.44)(148.28,97.03)(149.06,95.60)(149.85,94.16)(150.64,92.71)(151.43,91.26)(152.21,89.80)(153.00,88.34)(153.79,86.88)(154.57,85.43)(155.36,83.97)(156.15,82.53)(156.94,81.09)(157.73,79.65)(158.51,78.23)(159.30,76.82)(160.09,75.42)(160.88,74.04)(161.66,72.67)(162.45,71.32)(163.24,69.99)(164.03,68.67)(164.81,67.38)(165.60,66.10)(166.39,64.85)(167.18,63.62)(167.96,62.41)(168.75,61.23)(169.54,60.07)(170.33,58.94)(171.11,57.83)(171.90,56.74)(172.69,55.69)(173.48,54.66)(174.26,53.65)(175.05,52.68)(175.84,51.73)(176.63,50.80)(177.41,49.91)(178.20,49.04)(178.99,48.19)(179.78,47.38)(180.56,46.59)(181.35,45.82)(182.14,45.08)(182.92,44.37)(183.71,43.68)(184.50,43.02)(185.29,42.38)(186.08,41.76)(186.86,41.17)(187.65,40.61)(188.44,40.06)(189.23,39.54)(190.01,39.03)(190.80,38.55)(191.59,38.09)(192.38,37.65)(193.16,37.23)(193.95,36.83)(194.74,36.45)(195.53,36.08)(196.31,35.73)(197.10,35.40)(197.89,35.08)(198.68,34.78)(199.46,34.50)(200.25,34.23)(201.04,33.97)(201.83,33.73)(202.61,33.49)(203.40,33.28)(204.19,33.07)(204.98,32.87)(205.76,32.69)(206.55,32.51)(207.34,32.35)(208.13,32.19)(208.91,32.05)(209.70,31.91)(210.49,31.78)(211.28,31.66)(212.06,31.54)(212.85,31.44)(213.64,31.33)(214.43,31.24)(215.21,31.15)(216.00,31.07)!}%
\put(40.07,33.41){\color{orange}\circle*{3.3}}%
\put(211.0,118.5){\makebox(0,0)[r]{\setlength{\fboxsep}{1.3pt}\colorbox{white}{\color{deep}0.20 AU}}}%
\put(211.0,103.1){\makebox(0,0)[r]{\setlength{\fboxsep}{1.3pt}\colorbox{white}{\color{orange}0.40 AU}}}%
\put(261.0,143.0){\makebox(0,0)[l]{\color{ink}\textbf{B   Direct Mars scale / peak bound}}}%
\put(354.5,7.0){\makebox(0,0)[]{\color{ink}Broad fraction (\%)}}%
\put(256.0,41.3){\makebox(0,0)[r]{\color{ink}$0.2$}}%
{\color{grid}\linethickness{0.45pt}\Line(261.00,41.32)(448.00,41.32)}%
\put(256.0,60.1){\makebox(0,0)[r]{\color{ink}$0.5$}}%
{\color{grid}\linethickness{0.45pt}\Line(261.00,60.08)(448.00,60.08)}%
\put(256.0,74.3){\makebox(0,0)[r]{\color{ink}$1$}}%
{\color{grid}\linethickness{0.45pt}\Line(261.00,74.26)(448.00,74.26)}%
\put(256.0,88.4){\makebox(0,0)[r]{\color{ink}$2$}}%
{\color{grid}\linethickness{0.45pt}\Line(261.00,88.45)(448.00,88.45)}%
\put(256.0,107.2){\makebox(0,0)[r]{\color{ink}$5$}}%
{\color{grid}\linethickness{0.45pt}\Line(261.00,107.20)(448.00,107.20)}%
\put(256.0,121.4){\makebox(0,0)[r]{\color{ink}$10$}}%
{\color{grid}\linethickness{0.45pt}\Line(261.00,121.38)(448.00,121.38)}%
\put(261.0,21.0){\makebox(0,0)[]{\color{ink}0}}%
{\color{ink}\linethickness{0.45pt}\Line(261.00,30.00)(261.00,28.00)}%
\put(298.4,21.0){\makebox(0,0)[]{\color{ink}2}}%
{\color{ink}\linethickness{0.45pt}\Line(298.40,30.00)(298.40,28.00)}%
\put(335.8,21.0){\makebox(0,0)[]{\color{ink}4}}%
{\color{ink}\linethickness{0.45pt}\Line(335.80,30.00)(335.80,28.00)}%
\put(373.2,21.0){\makebox(0,0)[]{\color{ink}6}}%
{\color{ink}\linethickness{0.45pt}\Line(373.20,30.00)(373.20,28.00)}%
\put(410.6,21.0){\makebox(0,0)[]{\color{ink}8}}%
{\color{ink}\linethickness{0.45pt}\Line(410.60,30.00)(410.60,28.00)}%
\put(448.0,21.0){\makebox(0,0)[]{\color{ink}10}}%
{\color{ink}\linethickness{0.45pt}\Line(448.00,30.00)(448.00,28.00)}%
{\color{ink}\linethickness{0.45pt}\Line(261.00,30.00)(261.00,131.00)}%
{\color{ink}\linethickness{0.45pt}\Line(261.00,30.00)(448.00,30.00)}%
{\color{muted}\linethickness{0.8pt}\Line(261.00,74.26)(448.00,74.26)}%
{\color{deep}\linethickness{1.4pt}\curvepts(266.61,129.13)(268.13,124.26)(269.66,120.33)(271.18,117.04)(272.71,114.20)(274.23,111.71)(275.76,109.48)(277.28,107.48)(278.80,105.65)(280.33,103.98)(281.85,102.43)(283.38,100.99)(284.90,99.64)(286.43,98.38)(287.95,97.19)(289.47,96.06)(291.00,95.00)(292.52,93.98)(294.05,93.02)(295.57,92.09)(297.10,91.21)(298.62,90.36)(300.14,89.55)(301.67,88.77)(303.19,88.02)(304.72,87.29)(306.24,86.59)(307.77,85.91)(309.29,85.25)(310.81,84.61)(312.34,84.00)(313.86,83.40)(315.39,82.81)(316.91,82.25)(318.44,81.70)(319.96,81.16)(321.48,80.64)(323.01,80.13)(324.53,79.63)(326.06,79.14)(327.58,78.67)(329.11,78.20)(330.63,77.75)(332.15,77.30)(333.68,76.87)(335.20,76.44)(336.73,76.03)(338.25,75.62)(339.78,75.22)(341.30,74.82)(342.82,74.44)(344.35,74.06)(345.87,73.69)(347.40,73.32)(348.92,72.96)(350.45,72.61)(351.97,72.26)(353.49,71.92)(355.02,71.58)(356.54,71.25)(358.07,70.93)(359.59,70.61)(361.12,70.29)(362.64,69.98)(364.16,69.68)(365.69,69.37)(367.21,69.08)(368.74,68.78)(370.26,68.50)(371.79,68.21)(373.31,67.93)(374.83,67.65)(376.36,67.38)(377.88,67.11)(379.41,66.84)(380.93,66.58)(382.46,66.32)(383.98,66.06)(385.50,65.81)(387.03,65.56)(388.55,65.31)(390.08,65.07)(391.60,64.83)(393.13,64.59)(394.65,64.35)(396.17,64.12)(397.70,63.89)(399.22,63.66)(400.75,63.43)(402.27,63.21)(403.80,62.99)(405.32,62.77)(406.84,62.55)(408.37,62.34)(409.89,62.13)(411.42,61.92)(412.94,61.71)(414.47,61.50)(415.99,61.30)(417.51,61.10)(419.04,60.90)(420.56,60.70)(422.09,60.51)(423.61,60.31)(425.14,60.12)(426.66,59.93)(428.18,59.74)(429.71,59.55)(431.23,59.37)(432.76,59.18)(434.28,59.00)(435.81,58.82)(437.33,58.64)(438.85,58.46)(440.38,58.29)(441.90,58.11)(443.43,57.94)(444.95,57.77)(446.48,57.60)(448.00,57.43)!}%
\put(343.53,74.26){\color{deep}\circle*{4.5}}%
\put(348.5,83.3){\makebox(0,0)[l]{\setlength{\fboxsep}{1.3pt}\colorbox{white}{\color{deep}4.4\%}}}%
{\color{orange}\linethickness{1.25pt}\curvepts(266.61,107.23)(268.13,102.37)(269.66,98.44)(271.18,95.14)(272.71,92.31)(274.23,89.81)(275.76,87.59)(277.28,85.59)(278.80,83.77)(280.33,82.09)(281.85,80.54)(283.38,79.10)(284.90,77.76)(286.43,76.50)(287.95,75.31)(289.47,74.19)(291.00,73.12)(292.52,72.11)(294.05,71.14)(295.57,70.22)(297.10,69.34)(298.62,68.50)(300.14,67.69)(301.67,66.91)(303.19,66.15)(304.72,65.43)(306.24,64.73)(307.77,64.05)(309.29,63.40)(310.81,62.76)(312.34,62.14)(313.86,61.55)(315.39,60.97)(316.91,60.40)(318.44,59.85)(319.96,59.32)(321.48,58.79)(323.01,58.28)(324.53,57.79)(326.06,57.30)(327.58,56.83)(329.11,56.37)(330.63,55.91)(332.15,55.47)(333.68,55.04)(335.20,54.61)(336.73,54.20)(338.25,53.79)(339.78,53.39)(341.30,53.00)(342.82,52.62)(344.35,52.24)(345.87,51.87)(347.40,51.50)(348.92,51.15)(350.45,50.79)(351.97,50.45)(353.49,50.11)(355.02,49.78)(356.54,49.45)(358.07,49.12)(359.59,48.80)(361.12,48.49)(362.64,48.18)(364.16,47.88)(365.69,47.58)(367.21,47.28)(368.74,46.99)(370.26,46.70)(371.79,46.42)(373.31,46.14)(374.83,45.86)(376.36,45.59)(377.88,45.32)(379.41,45.06)(380.93,44.80)(382.46,44.54)(383.98,44.28)(385.50,44.03)(387.03,43.78)(388.55,43.54)(390.08,43.30)(391.60,43.06)(393.13,42.82)(394.65,42.58)(396.17,42.35)(397.70,42.12)(399.22,41.90)(400.75,41.67)(402.27,41.45)(403.80,41.23)(405.32,41.01)(406.84,40.80)(408.37,40.59)(409.89,40.38)(411.42,40.17)(412.94,39.96)(414.47,39.76)(415.99,39.56)(417.51,39.36)(419.04,39.16)(420.56,38.96)(422.09,38.77)(423.61,38.58)(425.14,38.38)(426.66,38.20)(428.18,38.01)(429.71,37.82)(431.23,37.64)(432.76,37.46)(434.28,37.28)(435.81,37.10)(437.33,36.92)(438.85,36.74)(440.38,36.57)(441.90,36.40)(443.43,36.23)(444.95,36.06)(446.48,35.89)(448.00,35.72)!}%
\put(289.37,74.26){\color{orange}\circle*{4.5}}%
\put(286.4,59.3){\makebox(0,0)[r]{\setlength{\fboxsep}{1.3pt}\colorbox{white}{\color{orange}1.5\%}}}%
\put(442.0,120.0){\makebox(0,0)[r]{\setlength{\fboxsep}{1.3pt}\colorbox{white}{\color{deep}Reference}}}%
\put(442.0,108.0){\makebox(0,0)[r]{\setlength{\fboxsep}{1.3pt}\colorbox{white}{\color{orange}2 mas, all recoils and rings}}}%
\end{picture}\endgroup}
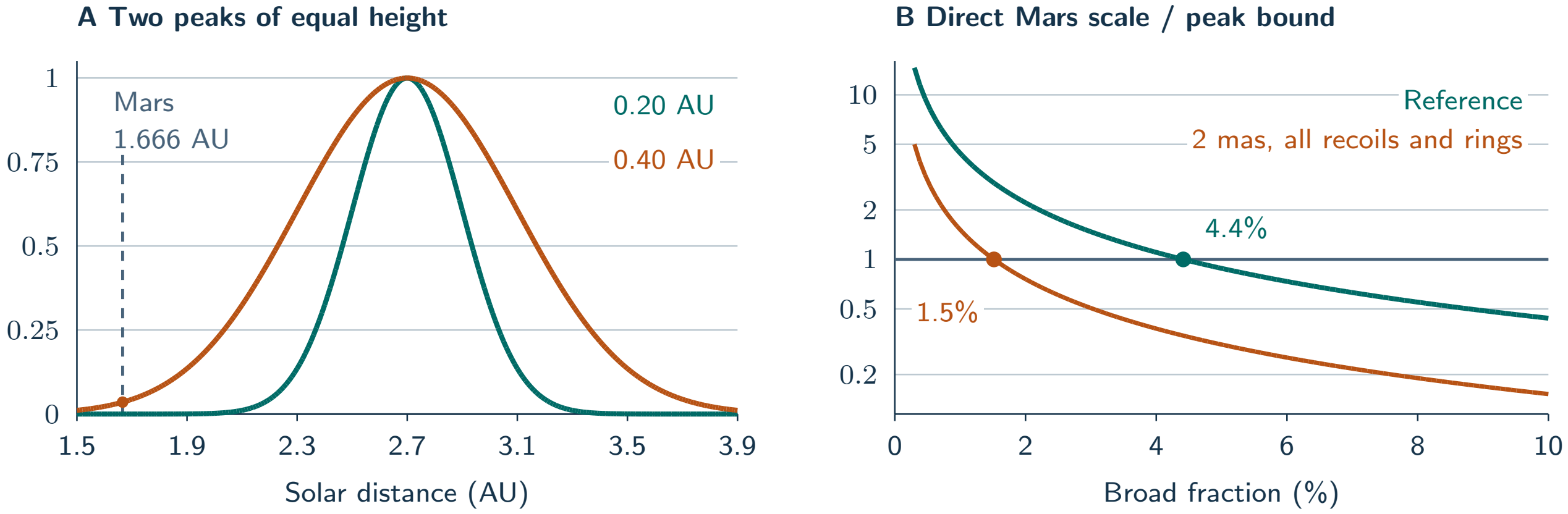
\capfig{fig:tail}{\textbf{The effect of a broad component.} A shows the two fractional profiles per unit amplitude. The dashed line marks the greatest distance of Mars from the Sun. The narrow and broad profiles there retain \(1.6\ee{-6}\) and 0.035 of their central values, respectively. B plots the Mars estimate \(B_{\rm Mars}\) divided by the asteroid endpoint \(B(b)\) on a logarithmic scale. A ratio above unity favors the asteroid measurement in this direct comparison. Both curves start at a broad fraction of 0.3\%. The upper curve uses the reference fit and the lower curve uses the last row of Table~\ref{tab:floor}. Dots mark equality. The pure narrow case lies above the plotted range. OpenAI Codex assisted with the plotting code.}

For the narrow peak alone, the Mars estimate is \(4.64\ee{-7}\) and the fixed-center asteroid endpoint is \(3.83\ee{-10}\). Their ratio is about 1,210. For this fit and the adopted Mars rate, the two estimates become equal at \(f_b=4.41\%\). Setting the Mars residual to zero at unchanged uncertainty would move the crossing to \(3.46\%\). At \(f_b=5\%\), the asteroid endpoint has changed by only about 0.5\%, yet the ratio has fallen to 0.88. Using the last row of Table~\ref{tab:floor} reduces the narrow-profile ratio to 415 and moves the crossing to \(1.52\%\).

\lead{Distinguishing the two profiles with Gaia}Compare the narrow peak and the mixture at the same fractional height \(|b|=3.83\ee{-10}\), the narrow peak's reference endpoint. Let \(\mathbf u_N\) and \(\mathbf u_W\) be the changes in the weighted sky coordinates per unit height of the narrow and broad peaks after refitting the orbits and other nuisance parameters. These are the two columns of \(\mathsf U\) in Eq.~\eqref{eq:project} for this pair of profiles. With \(s_{NW}=1.106\) the residual standard deviation from fitting both heights, the expected separation of the predictions in units of the noise along their difference is
\begin{equation}\label{eq:separation}
 \mathcal S(f_b)=\frac{|b|f_b}{s_{NW}}\,
 \big\|\mathbf u_W-\mathbf u_N\big\|.
\end{equation}
At the crossing, the two predicted patterns of sky positions differ by only \(0.0361\) standard deviations. Refitting the narrow peak's height reduces this to \(0.0360\). Even at \(f_b=5\%\) the equal-height separation is only \(0.0409\). These numbers measure how well the observations could distinguish two specified signals. They give no evidence for either signal.

\lead{What the asteroids constrain}We also fit \(\Delta=b_N F_{0.20}+b_W F_{0.40}\) with both amplitudes free to take either sign. We obtain \(\hat b_N=(-3.05\pm5.19)\ee{-10}\) and \(\hat b_W=(3.07\pm4.70)\ee{-10}\), with formal correlation \(-0.931\). Because the two functions both equal one at the center, the estimated central fraction is the sum \(\hat b_N+\hat b_W=(0.019\pm1.904)\ee{-10}\). The two terms can compensate each other, so their sum is measured more precisely than either term alone. With the sum consistent with zero, a fitted broad fraction would involve division by a poorly determined quantity.

Thus the asteroids constrain the peak height but cannot establish how far a peak of this size extends toward Mars. The comparison includes only direct precession. A force in the belt could also move massive asteroids that perturb Mars. Establishing an improvement over planetary bounds would require modeling those effects and refitting the tracking data \citep{inpop,r10,epm,errata}.
\section{What could cause a localized change in solar gravity?}\label{sec:physics}
Suppose a spherical distribution of extra matter has density \(\rho_{\rm eff}(r)\) and mass \(M_{\rm extra}(<r)\) inside radius \(r\). Newton's shell theorem gives \(\Delta(r)=M_{\rm extra}(<r)/M_\odot\), up to a constant absorbed by the fitted solar mass. Consequently
\[
 4\pi r^2\rho_{\rm eff}(r)=M_\odot\,\frac{d\Delta}{dr}.
\]
This gives the three-distance measurement a simple physical interpretation. Let \(M_{\rm in}\) be the extra mass between 2.3 and \(2.7\,\AU\) and \(M_{\rm out}\) the extra mass between 2.7 and \(3.1\,\AU\). Subtracting the enclosed masses gives
\begin{equation}\label{eq:shell}
 K_c=\frac{M_{\rm in}-M_{\rm out}}{2M_\odot}.
\end{equation}
Even a positive density can give either sign of \(K_c\), depending on which shell contains more mass. A nonzero contrast alone would therefore be insufficient to identify modified gravity. Equation~\eqref{eq:shell} refers to the true spherical profile. Inferring shell masses from a fitted contrast also requires checking the recovery of that profile with Eq.~\eqref{eq:transfer}.

A positive shell leaves the fractional pull larger everywhere outside it. A fractional profile that rises and then returns to zero would require a density \emph{perturbation} of both signs. This spherical argument does not apply to a flattened asteroid belt \citep{r37,r9,r12}.

A related restriction applies to several Yukawa interactions. Let \(\alpha_i\) and \(\lambda_i\) be the strength and range of interaction \(i\), and set \(Y_\lambda(r)=(1+r/\lambda)\exp(-r/\lambda)\). Then
\[
 \frac{d}{dr}\sum_i\alpha_iY_{\lambda_i}(r)
 =-r\sum_i\frac{\alpha_i}{\lambda_i^2}\exp(-r/\lambda_i).
\]
If all strengths have the same sign, the fraction changes monotonically. Two interactions of equal and opposite strength can produce a peak. For nearly equal ranges the difference is proportional to \(\partial Y_\lambda/\partial\lambda=r^2\exp(-r/\lambda)/\lambda^3\). The peak lies at \(r_c=2\lambda\). Dividing by the peak height gives \(u^2\exp(2-2u)\) with \(u=r/r_c\). A Gaussian with the same curvature at the maximum has width \(r_c/\sqrt{2}\). For this broad peak at \(2.7\,\AU\) the asteroid endpoint is \(1.36\ee{-9}\), compared with \(4.05\ee{-12}\) from the Mars rate. Even a force with a maximum in the belt can therefore be more tightly constrained at Mars.
\section{Discussion and conclusions}\label{sec:conclusions}

We find no robust evidence for a departure from the inverse-square law in the asteroid belt. At each radius, we express the extra inward solar acceleration as a fraction of the Newtonian acceleration there. At \(2.7\,\AU\), this fraction differs from the mean at \(2.3\) and \(3.1\,\AU\) by \((-0.22\pm3.69)\ee{-10}\), with one formal standard error. Because we chose these radii while exploring the data, we emphasize the formal simultaneous 95\% interval \mbox{\([-1.66,1.61]\ee{-9}\)} for the fixed eleven-curve model and adopted position errors.

This comparison measures how far the central fraction lies above or below a straight line through its neighbors. It can reveal a peak or a dip, yet it misses a fractional change that is equal and opposite on the two sides and vanishes at the center. Such a force calls for a separate fit of its predicted profile.

The formal error increases by a factor of 16.5 when we fit the orbits and other effects, and by a factor of 37 from 2.7 to \(4.5\,\AU\) in the extended reconstruction. The data therefore resolve changes much better in the main belt than near Jupiter.

Direct planetary precession estimates are tighter for all six smooth force laws we tested. Asteroids can be more sensitive to forces concentrated between the planets. For a single Gaussian fractional excess centered at \(2.7\,\AU\) with standard deviation \(0.20\,\AU\), the formal 95\% limit on the magnitude of the extra acceleration at the center is \(3.12\ee{-13}\,{\rm m\,s^{-2}}\). Covering all eleven candidate centers at fixed width raises this endpoint to approximately \(4.3\ee{-13}\,{\rm m\,s^{-2}}\). In the reference fit, a broader component supplying 4.41\% of the central height brings the direct Mars estimate level with the fixed-center asteroid constraint. At the narrow peak's endpoint, the predicted asteroid positions change by only \(0.036\) standard deviations in the combined data (Section~\ref{sec:tails}).

The low-inclination profile is unusual under the assumed error model. Its statistical significance depends on how we estimate the uncertainty. Comparing the two groups directly gives no reliable evidence that the solar force depends on orbital inclination.

The fixed-center limit ranges from \(2.81\ee{-13}\) to \(9.09\ee{-13}\,{\rm m\,s^{-2}}\) across the models in Table~\ref{tab:floor}. The results also depend on which measurements pass the orbit-based selection. In simulations, correlated errors can spoil simultaneous coverage of the whole profile even when the wider interval for the central contrast alone remains conservative. Independent calibration and longer observing arcs would improve the asteroid test \citep{r25,r33}. A new force could accelerate Mars directly or alter the orbits of massive asteroids and thereby change their pull on Mars. A joint fit to asteroid positions and planetary tracking should include both effects.
\section*{Data and Code Availability}
The computational supplement \citep{archive} contains the reduced transit positions, matched photometry, archive queries, orbit and validation code, projected normal equations and checksums. The \href{https://gea.esac.esa.int/archive/}{ESA Gaia Archive} provides the individual detector measurements. Appendix~\ref{app:quick} reproduces the central result from the printed quantities. The mass comparisons, matching code, radius-by-radius differences and simulations of the inclination tests are in \texttt{analysis/diagnostics/}.

\begin{acknowledgments}
This work uses data from the European Space Agency (ESA) mission \href{https://www.cosmos.esa.int/gaia}{\textit{Gaia}}, processed by the \href{https://www.cosmos.esa.int/web/gaia/dpac/consortium}{\textit{Gaia} Data Processing and Analysis Consortium (DPAC)}. National institutions, particularly those participating in the \textit{Gaia} Multilateral Agreement, provided funding for DPAC. We acknowledge the Jet Propulsion Laboratory and its Navigation and Ancillary Information Facility for the ephemerides.
\end{acknowledgments}

\begin{contribution}
L.~Perivolaropoulos directed the investigation and the revisions of the manuscript. OpenAI ChatGPT and Codex assisted with literature searches and reference preparation, analysis design, programming, data processing, numerical checks, plotting code, drafting, and editing. The figures were drawn in \LaTeX\ from numerical results and analytic functions. The analysis archive includes the plotting code and inputs. The author has read and edited the AI-assisted text, checked the code, data and figures, and verified the existence and relevance of each reference. The author takes responsibility for the analysis, interpretation and manuscript.
\end{contribution}
\facilities{Gaia}
\software{Python \citep{python}, NumPy \citep{numpy}, SciPy \citep{scipy}, pandas \citep{pandas,pandasrelease}, Numba \citep{numba}, jplephem \citep{jplephem}, and SpiceyPy \citep{spiceypy}. Package versions are listed in the analysis archive.}

\appendix
\section{Converting the fitted fractions into physical quantities}\label{app:physical}
\subsection{Constant acceleration and uniform density}
The amplitudes in Table~\ref{tab:benchmark} are dimensionless. To convert a power law into acceleration units, use the exponent \(k\) of Section~\ref{sec:planets}, amplitude \(A_k\) and \(x=r/r_0\) with \(r_0=1\,\AU\). A positive amplitude increases the attraction. Let \(\delta a_r\) be the extra radial acceleration, positive outward. Then
\[
 \Delta(r)=A_k x^k,\qquad
 \delta a_r=-\frac{\muS}{r_0^2}A_k x^{k-2}.
\]
\lead{Constant acceleration}For \(k=2\) the extra acceleration is independent of distance. Multiplying the asteroid endpoint \(B(A_2)=6.71\ee{-11}\) by the Newtonian acceleration at \(1\,\AU\) gives \(3.98\ee{-13}\,{\rm m\,s^{-2}}\) \citep{rin2,rind}. Non-gravitational effects can mimic such a force. The thermal recoil of the Pioneer spacecraft is an example \citep{pio,heat}.

\lead{Uniform density}A spherical distribution of density \(\rho\) encloses mass \(4\pi\rho r^3/3\), giving an inward acceleration \(4\pi G\rho r/3\). A positive cosmological constant \(\Lambda\) produces an outward acceleration \(\Lambda c^2r/3\). Both have the same radial dependence \citep{r4,r7,r9,r11}. The asteroids measure the combination
\begin{equation}\label{eq:density}
 A_3=\frac{r_0^3}{3\muS}\left(4\pi G\rho-\Lambda c^2\right).
\end{equation}
Setting \(\Lambda=0\) gives \(\hat\rho=(0.355\pm1.140)\ee{-15}\,{\rm kg\,m^{-3}}\). To compare with \citet{dr4} we use a \emph{one-sided} 95\% upper limit for this calculation. We allow either sign in the fit and add \(t_{\nu,0.95}\) times its standard error \(s_\rho\) to \(\hat\rho\). The multiplier is about 1.645. In units of \(10^{-15}\,{\rm kg\,m^{-3}}\) this gives \(0.355+1.645(1.140)=2.23\), or 1.88 if the estimate were exactly zero.

For 79,363 transits \citet{dr4} reports 8.90 and 4.07, respectively, in the same units. The expected limits at zero signal differ by a factor of \(4.07/1.88\simeq2.17\). The larger ratio of the two observed limits also reflects different central estimates. The samples overlap, and the selection and nuisance models differ.

\subsection{Inputs to the planetary comparison}
The orbital elements refer to the standard reference epoch J2000. We integrate Eq.~\eqref{eq:planet} numerically with 240 Gauss--Legendre nodes. For Earth we pair the rate labeled Earth in Table~5 of \citet{r9} with the elements of the Earth--Moon barycenter (EMB) in Table~1 of \citet{jpl}. This orbit supplies none of the smallest estimates in Table~\ref{tab:benchmark}.

\calT{tab:rates}{Semimajor axis \(a\) and eccentricity \(e\) from JPL \citep{jpl}. The extra precession \(v_p\) and its quoted uncertainty \(s_p\) come from EPM2011 \citep{r9}, in microarcseconds per year. The EMB row uses the published Earth rate.}
\begin{tbl}
\begin{tabular*}{\linewidth}{@{\extracolsep{\fill}}lrrr@{}}
\toprule
Orbit & \(a/\AU\) & \(e\)&\(v_p\pm s_p\) (\(\mu{\rm as\,yr^{-1}}\))\\ \midrule
Mercury &0.387099&0.205636&\(-20\pm30\)\\
Venus &0.723336&0.006777&\(26\pm16\)\\
EMB &1.000003&0.016711&\(1.9\pm1.9\)\\
Mars &1.523710&0.093394&\(-0.20\pm0.37\)\\
Jupiter &5.202887&0.048386&\(587\pm283\)\\
Saturn &9.536676&0.053862&\(-3.2\pm4.7\)\\
\bottomrule
\end{tabular*}
\end{tbl}
\end{table}

The discussion of formal errors for EPM2017 and its erratum \citep{epm,errata} leave the rates in Table~\ref{tab:rates} unchanged. Graviton-mass analyses tie the Yukawa strength to its range and refit the planetary observations \citep{bern,mari}. Here we fix the range and vary the strength.

\section{Orbital responses and numerical checks}\label{app:implementation}
\subsection{How a change in gravity moves an image on the sky}\label{sec:variation}
Collect the position and velocity in \(\mathbf Y=(\mathbf x,\dot{\mathbf x})\). Let \(\mathsf J\) be the derivative of \(\dot{\mathbf Y}\) with respect to \(\mathbf Y\). Its lower left block \(\mathsf T\) gives the change in acceleration per unit displacement. For the Newtonian terms of Eq.~\eqref{eq:dynamics}, include the Sun with \(\mathbf d_\odot=-\mathbf r\) and set \(\hat{\mathbf d}_k=\mathbf d_k/|\mathbf d_k|\). This gives
\begin{equation}\label{eq:tide}
 \mathsf J(t)=\begin{pmatrix}0&I_3\\ \mathsf T(t)&0\end{pmatrix},\qquad
 \mathsf T(t)=\sum_k\frac{\mu_k}{|\mathbf d_k|^3}
 \left(3\hat{\mathbf d}_k\hat{\mathbf d}_k^{\mathsf T}-I_3\right).
\end{equation}
The matrix \(\mathsf M(t)=\partial\mathbf Y(t)/\partial\mathbf Y(t_0)\) propagates a change of starting state. For a fractional force \(bF(r)\), let \(\mathbf S(t)=\partial\mathbf Y(t)/\partial b\) at fixed starting state. The force acts continuously along the orbit, giving
\begin{equation}\label{eq:variations}
 \dot{\mathsf M}=\mathsf J\mathsf M,\qquad \mathsf M(t_0)=I_6,\qquad
 \dot{\mathbf S}=\mathsf J\mathbf S+
 \begin{pmatrix}\mathbf 0\\-\muS\mathbf r F(r)/r^3\end{pmatrix},\qquad
 \mathbf S(t_0)=\mathbf 0 .
\end{equation}

\lead{Direction on the sky}Let \(\mathbf S_{\mathbf x}\) and \(\mathbf S_{\dot{\mathbf x}}\) be the position and velocity components of \(\mathbf S\). At fixed light travel time the separation changes per unit \(b\) by approximately
\[
 \mathbf D_b=\mathbf S_{\mathbf x}(t)-\tau\mathbf S_{\dot{\mathbf x}}(t)
                   -\frac{\partial\mathbf x_G(t)}{\partial b}.
\]
We approximate Gaia's displacement by that of the Earth--Moon center of mass. We propagate its response to the solar force and the belt rings using only the Sun's tidal field. Other perturbing bodies follow fixed trajectories. In the reference calculation, changing the three fitted asteroid masses acts directly on the targets. Adding their direct effect on the Earth--Moon center of mass shifts \(\widehat K_c\) by 0.0016 formal standard errors and changes the fixed-peak limit by 0.057\%.

Let \(\mathbf v_e\) be the asteroid's barycentric velocity at emission. Differentiating \(c\tau=R\) gives the delay correction and the weighted angular response \(\mathbf h_j\) for transit \(j\),
\begin{equation}\label{eq:angular}
 \frac{\partial\tau}{\partial b}=\frac{\mathbf p\cdot\mathbf D_b}{c+\mathbf p\cdot\mathbf v_e},
 \qquad
 \mathbf h_j\simeq\frac{W_j}{R}
 \left(\mathbf D_b-\mathbf v_e\frac{\partial\tau}{\partial b}\right).
\end{equation}
We use \(W_j\mathbf p\simeq0\), since a displacement along the line of sight leaves the direction unchanged. We include light bending and relativistic accelerations in the reference prediction and omit their derivatives.

\lead{Other gravitational responses}Let \(R_\odot\) be the solar radius, \(\hat{\mathbf s}\) the unit vector along the Sun's rotation axis and \(\zeta=\hat{\mathbf r}\cdot\hat{\mathbf s}\). Writing \(\mathbf a\) for the acceleration, its change per unit \(J_2\) is \citep{r10}
\begin{equation}\label{eq:solarj}
 \frac{\partial\mathbf a}{\partial J_2}
 =\frac{3\muS R_\odot^2}{2r^4}\left[(5\zeta^2-1)\hat{\mathbf r}-2\zeta\hat{\mathbf s}\right].
\end{equation}
We distribute each ring's mass equally over 80 equally spaced points in the ecliptic plane, inclined by \(84{,}381.412\) arcsec to the reference equator. To suppress artificial close encounters, we add the square of a smoothing length to each squared separation in the force denominator. This length is \(0.35\,\AU\) for the reference ring and \(0.20\,\AU\) for the four extra rings in Figure~\ref{fig:weights}.

\subsection{Integration and numerical precision}\label{sec:stepcheck}
We measure time \(t\) in TDB days from Julian date 2455197.5. Observing week \(w=\lfloor t/7\rfloor\) covers \(7w\le t<7(w+1)\). We interpolate the Sun, planets and Moon from eight points on a quarter-day grid, and the Sun-relative CODES positions from six on a four-day grid. At 512 random times the largest deviations from the original files were 3.1 mm and 0.824 km, respectively. These checks test interpolation alone.

The maximum integration step is \(0.630(q/\AU)^{3/2}\) days for \(q<1.3\,\AU\) and two days otherwise. We impose caps of 0.125 day for (18105), (4997) and (1484), and 0.5 day for (651) and (2200). Halving the two-day ceiling while keeping the half-day observer grid and Phaethon impulse responses fixed gives \(\widehat K_c=(-0.223\pm3.687)\ee{-10}\), a change of \(7.67\ee{-6}\) reference standard errors in the central estimate\unskip. Removing these five objects together with (3200), (40267) and (184990) gives \(\widehat K_c=(-0.07\pm3.69)\ee{-10}\).

\lead{A second orbit calculation}We refitted the three initial positions and three velocities for (273), (1110), (1800), (6170), (40267) and (3200) using only accepted data. A separate implementation used an adaptive eighth-order integrator (DOP853), spline interpolation of the ephemerides and direct evaluation of the trajectory at light emission. The largest absolute change in the dimensionless root mean square of the weighted residuals per coordinate was \(5.93\ee{-6}\). Both calculations use the same physical inputs. Agreement checks the numerical implementation and leaves the observer model and catalog selection untested.

\lead{Perturber trajectories and masses}We repeated the integrations for all 3,437 targets, replacing the heliocentric paths of the 16 most massive perturbers with those from the JPL file \texttt{sb441-n16.bsp} \citep{r40,jpl16}. We retained the DE440 masses, the other 284 trajectories and the observer and impulse responses. The maximum difference between the two sets of perturber positions on the four-day grid was 320 km. After refitting, the shifts in \(K_c\) and \(b_*\) were below \(10^{-4}\) of their respective formal errors. This is a partial check of the mixed ephemerides.

\lead{An external check with \textit{Dawn}}The gravitational deflection of a passing asteroid depends on the mass of the body it passes. The spacecraft \textit{Dawn} orbited Ceres and Vesta and measured their gravity directly. We can therefore check whether our joint fit recovers the masses of these two bodies without imposing mass priors. For body \(i\), let \(\epsilon_i\) be its fitted fractional mass correction and \(\mu_{i,0}\) its DE440 gravitational parameter. In units of the reference solar mass the fitted mass is \((1+\epsilon_i)\mu_{i,0}/\mu_{\odot,0}\), where \(\mu_{\odot,0}\) is the DE440 solar gravitational parameter.

In units of \(10^{-10}M_\odot\), our eleven-component fit gives \(4.7135\pm0.0242\) for Ceres and \(1.3257\pm0.0165\) for Vesta. The \textit{Dawn} values quoted by \citet[Section~4.3.1]{r23} are 4.719166 and 1.3028912, with errors negligible here. Our estimates lie 0.24 formal standard errors below and 1.38 above those values, respectively. This agreement tests the modeling of gravitational encounters. The uncertainty of the common radial force requires a separate assessment. The Gaia mass analysis used a different selection of encounters \citep[Section~4.3.2]{r23}.

For Pallas we find \((0.880\pm0.076)\ee{-10}M_\odot\), a fractional correction of \(-0.145\pm0.074\). We also obtain \(J_2=(1.86\pm1.21)\ee{-6}\). Holding all three masses at their reference values and \(J_2\) at the DE440 value \(2.196\ee{-7}\) gives \(\widehat K_c=(-0.16\pm3.69)\ee{-10}\) and a peak endpoint of \(3.05\ee{-13}\,{\rm m\,s^{-2}}\).

After scaling nuisance columns to unit length, we discard singular values below \(10^{-9}\) for individual objects and eigenvalues below \(10^{-12}\) for the matrix of shared column products.

\subsection{Using the matrices for a single force}\label{sec:grid}
For a fixed mixture of heights \(\mathbf u\), fit one amplitude \(A\) in \(\mathbf b=A\mathbf u\). With \(q_u=\mathbf u^{\mathsf T}\mathbf q\), \(H_u=\mathbf u^{\mathsf T}\mathsf H\mathbf u\) and \(\nu_0=334{,}913\) degrees of freedom before fitting \(A\), Eq.~\eqref{eq:project} gives the estimate \(\widehat A\) and variance \(s_A^2\),
\begin{equation}\label{eq:reuse}
 \widehat A=q_u/H_u,\qquad
 s_A^2=\frac{S-q_u^2/H_u}{(\nu_0-1)H_u}.
\end{equation}
For the peak in Section~\ref{sec:resolution} use \(u_6=1\) and all other entries zero. A new shape outside this family requires its own orbital response.

\lead{Eleven possible peak positions}For each unit Gaussian \(j\), the fit with that shape alone gives \(\hat A_j=q_j/H_{jj}\). Its expectation is the component of the mean signal along this one response after removing nuisance effects. It equals the physical peak height if that shape describes the signal. It generally differs from the coefficient of the same Gaussian in the joint fit.

For simultaneous intervals on these eleven projections, we use the common residual scale \(s\) of the full fit. For the fixed response columns and assumed Gaussian covariance, the projection errors divided by \(s/\sqrt{H_{jj}}\) have a multivariate Student distribution with \(\nu\) degrees of freedom and correlation matrix
\[
 R_{ij}=H_{ij}/\sqrt{H_{ii}H_{jj}}.
\]
We drew \(10^6\) Gaussian vectors with this correlation and divided each by \(\sqrt{X/\nu}\), using one independent chi-square variate \(X\) with \(\nu\) degrees of freedom per vector. The simulated 95th percentile of the largest absolute coordinate was 2.723. We use this value for the coverage test in Appendix~\ref{sec:jointcoverage} and round the acceleration limit in Section~\ref{sec:resolution} to two significant figures because the percentile has sampling uncertainty. The conservative Bonferroni multiplier \(t_{\nu,1-0.05/22}=2.838\) gives \(4.47\ee{-13}\,{\rm m\,s^{-2}}\). Neither calculation accounts for selecting the width or the weights.

\subsection{Uncertainty estimates and simulations}\label{sec:coverage}
\lead{Shared errors}For the contrast \(K_c\), the vector \(\boldsymbol\omega=\mathsf U\mathsf H^{-1}\boldsymbol\ell\) gives the weight of each coordinate, so \(\widehat K_c=\boldsymbol\omega^{\mathsf T}\mathbf d\). Let \(\mathbf e=\mathbf d-\mathsf U\hat{\mathbf b}\) be the fitted residuals. Define \(S_A=\sum_{k\in A}\omega_k e_k\) for a group \(A\) of coordinates. Grouping by asteroid \(i\) and by observing week \(w\), we estimate the variance as \citep{cluster}
\begin{equation}\label{eq:cluster}
 s_{\rm cl}^2=\sum_i S_i^2+\sum_w S_w^2-\sum_{i,w}S_{i\cap w}^2 .
\end{equation}
The last term removes double counting. We omit small-sample corrections. Errors shared between different asteroids in different weeks can escape this estimate. For the full covariance we use cross-products of group sums for the individual amplitudes. For the one-peak fit we replace \(\boldsymbol\omega\) with \(\mathbf u_*/(\mathbf u_*^{\mathsf T}\mathbf u_*)\) and use that fit's residuals.

\lead{Matching the inclination samples}We ordered the candidate lists by MPC number. The four matching variables are the minimum and maximum observed solar distances, the observing arc and the number of transits. For each pair we divided the four differences by their tolerances (Section~\ref{sec:validation}). We retained links with all four absolute ratios at most one. Among 11,268 eligible links we selected 544 disjoint pairs, the largest possible number. We minimized the sum of the four squared ratios over these pairs with SciPy's linear assignment solver \citep{scipy}, using its deterministic order for ties. The archive gives the pairs and the software version. Only group membership enters the fits. Using the sum or the maximum of the four absolute ratios as each pair's cost gives the same number of pairs and nominal weekly probabilities of 0.043 and 0.076 for the shared fit, respectively.

\lead{Comparing disjoint populations}Let \(\mathbf S_{a,w}\) collect the eleven group sums for week \(w\) in sample \(a\), with each sample fit separately. Disjoint samples can still share weekly errors. For two samples with cluster covariances \(\mathsf V_1\) and \(\mathsf V_2\) we use
\[
 \mathsf C_{12}=\sum_w\mathbf S_{1,w}\mathbf S_{2,w}^{\mathsf T},\qquad
 \mathsf V_{\rm diff}=\mathsf V_1+\mathsf V_2-\mathsf C_{12}-\mathsf C_{12}^{\mathsf T}.
\]
In the matched inclination samples of Section~\ref{sec:validation}, setting \(\mathsf C_{12}=0\) gives \(p=0.131\) for the difference between the profiles. Accounting for the 279 common observing weeks gives \(p=0.119\).

\lead{Fitting the groups together}The joint fit shares the six gravitational nuisance parameters, six observer-state corrections, frame spin and weekly frame rotations. Each asteroid retains its own orbit and recoil parameters. We fit two vectors of eleven amplitudes. We apply Eq.~\eqref{eq:cluster} to the weights for their difference, using joint residuals grouped by asteroid and week. The Wald statistic is \(21.73\) for eleven degrees of freedom (nominal \(p=0.027\)). Replacing each profile by a single peak at \(2.7\,\AU\) of width \(0.20\,\AU\) gives \(W=0.089\) for one degree of freedom (\(p=0.77\)).

\lead{Where the profiles differ}Let \(\mathbf d_b\) denote the low-minus-high difference in fitted coefficients and \(\mathsf V_d\) its cluster covariance. With \(a_j(r)=F_j(r)-F_j(r_c)\) and \(\mathbf a(r)\) the vector of these weights, the difference in \(D(r)\) is \(\mathbf a^{\mathsf T}\mathbf d_b\), with error \(\sqrt{\mathbf a^{\mathsf T}\mathsf V_d\mathbf a}\). At \(2.9\,\AU\) we find \((5.23\pm1.87)\ee{-9}\). All ten comparisons with \(r_c\) were inspected. Their standardized values describe the profiles and do not provide independent detection tests.

\lead{Eight-week blocks}We kept weekly frame rotations in the fit and grouped the residuals into blocks of eight calendar weeks for the covariance calculation. Starting in the first observing week gives nominal \(p=0.034\) for separate fits and \(p=0.0043\) for the shared fit. Across the eight possible starting offsets the ranges are 0.020--0.132 and 0.00355--0.05177, respectively. These offsets reuse the same data and leave only 36 or 37 time groups. In the full sample, testing against zero gives \(p=0.905\) with weeks and \(p=0.700\) with blocks starting in the first week.

\lead{How often does the test flag a difference by chance?}For each fit we generated 8,000 realizations with no added force and independent standard Gaussian noise in the weighted coordinates. We retained the actual observation times and linear responses, refitted all nuisance and force amplitudes and re-estimated the two-way covariance in each trial. The two comparisons of the groups used the same noise draws. We counted how often \(W\) reached the observed value and how often the nominal \(p\) fell below 0.05.

For the shared weekly fit, 500 trials (6.25\%) reached the observed statistic, compared with the nominal 2.65\%. At the nominal 5\% threshold, 10.33\% of trials indicated a difference, rising to 20.00\% with eight-week blocks starting in the first week. Using the known simulation covariance gave 4.65\%. For the separate weekly fits, 22.33\% of trials reached the observed statistic, compared with the nominal 11.85\%. For the low-inclination group alone, the corresponding percentages were 1.40 and 0.19. The chi-square approximation can thus overstate the evidence even for independent noise. These experiments isolate the effect of estimating the covariance. They cannot calibrate the actual Gaia correlations or correct for exploratory selection.

\lead{Errors along each axis}Let \(E_a\) rotate the weighted pairs into the axes of each uncertainty ellipse and select direction \(a\), either the more precise (\(p\)) or the less precise (\(i\)). The projection \(\mathsf Q=\mathsf P-\mathsf U\mathsf H^{-1}\mathsf U^{\mathsf T}\) removes all fitted responses. With \({\rm tr}\) the sum of diagonal elements, the effective degrees of freedom \(\nu_a\) and mean squared residual \(M_a\) are
\begin{equation}\label{eq:axis}
 \nu_a={\rm tr}(E_a\mathsf Q E_a^{\mathsf T}),\qquad M_a=\|E_a\mathbf e\|^2/\nu_a,\qquad
 \nu_p+\nu_i=\nu .
\end{equation}
The contribution of each axis to the squared weights is \(\|E_a\boldsymbol\omega\|^2/\|\boldsymbol\omega\|^2\). Rescaling the axes by \(\sqrt{M_p}\) and \(\sqrt{M_i}\) from the main sample itself gives a peak endpoint of \(2.77\ee{-13}\,{\rm m\,s^{-2}}\). This diagnostic reuses the data.

\lead{Calibration by brightness}Gaia's broad-band magnitude \(G\) decreases as an image becomes brighter \citep{r27}. We matched the transit identifiers to the photometry. Of the 183,497 main and 57,365 additional transits, 8,887 and 3,318 lack magnitudes, respectively. We treated these as a separate group alongside \(G<16\), \(16\le G<18\) and \(G\ge18\). We split time at days 2330 and 3000 in the convention of Appendix~\ref{sec:stepcheck}. Within each period and brightness group we applied Eq.~\eqref{eq:axis} to the 999 additional bodies. For groups with fewer than 300 transits we pooled the entire period. We multiplied each main-sample axis error by the corresponding root mean square from this separate fit.

The main sample contains 54,780 transits with \(G<16\). They carry 35.7\% of the squared coordinate weights for \(K_c\) and 25.7\% for \(b_*\). The additional sample contains only 379 such transits, distributed as 121, 147 and 111 across the three periods. All three groups therefore use the pooled scales. Applying the new scales without retuning them gives \(\widehat K_c=(-0.17\pm3.35)\ee{-10}\) and a peak endpoint of \(2.85\ee{-13}\,{\rm m\,s^{-2}}\). The reduced chi-square falls from 1.223 to 1.042, but \(M_p=0.908\) and \(M_i=1.153\) remain unequal. The shortage of bright images and the shared Gaia calibration limit the independence of this check.

\lead{Deleting observations}We reapplied the cuts of 15 transits and 900 days and refitted the linear model after each deletion. We quote \(\widehat K_c\) and \(\hat b_*\) in \(10^{-10}\) with formal errors, and \(a_c B(b_*)\) in \(10^{-13}\,{\rm m\,s^{-2}}\).

Weeks 238 and 330 had the largest frame rotation components relative to their errors. Omitting both leaves 3,434 asteroids and 182,741 transits, giving \(-0.38\pm3.70\) and \(0.16\pm1.91\), with endpoint 3.17. Asteroid (1800) has the largest absolute weighted residual sum \(|S_i|\) for both estimators. Omitting it alone leaves 3,436 asteroids and 183,435 transits, giving \(-1.05\pm3.69\) and \(-0.37\pm1.90\), with endpoint 3.33. Removing known \(G<16\) transits but keeping missing magnitudes leaves 2,642 asteroids and 125,796 transits, giving \(-1.66\pm5.16\) and \(0.60\pm2.45\), with endpoint 4.40.

\lead{Residual sign tests in blocks}We grouped the 279 observed weeks into 36 consecutive eight-week blocks, including the final partial block, and repeated the residual sign test of Section~\ref{sec:sim} 10,000 times. With the reference weights the conditional coverage was 98.87\% for \(K_c\) and 96.22\% for the peak. With the separate calibration it was 97.50\% and 93.60\%, respectively. For comparison, replacing weeks by these blocks in Eq.~\eqref{eq:cluster} changes the reference peak error from \(2.02\) to \(2.18\) in units of \(10^{-10}\). The sign test preserves the observed residuals within a block and conditions on the fitted design.

For the downweighting row of Table~\ref{tab:rejection}, let \(u_j\) be the length of the weighted residual pair of transit \(j\) before outlier downweighting. At each iteration we multiply its contribution to the sum of squares by \(\min(1,3/u_j)\).

\lead{Simulated errors}We used 4,000 trials per model with inputs of zero, plus or minus one and two formal errors for the contrast or single peak, the actual observation times and independent Gaussian errors of standard deviation \(s\) after weighting. We added zero-mean Gaussian perturbations with the following root-mean-square amplitudes. For each asteroid we tested a photocenter term proportional to \(\psi^2\) with coefficient \(10\,{\rm km\,rad^{-2}}\) and, separately, radial recoil of \(10^{-14}\,\AU\,{\rm day}^{-2}\) at \(1\,\AU\). A common sky offset of 0.20 mas per coordinate lasted one or eight weeks. Each extra ring received an independent mass correction of \(10^{-11}M_\odot\). The combined case includes all effects with weekly offsets. The final case doubles each added amplitude. We refit the linear model and re-estimate \(s\) for every trial. Catalog rejection is not simulated. Table~\ref{tab:coverage} compares the two fits.

\calT{tab:coverage}{Pointwise 95\% coverage (\%) for the contrast in the joint fit and the height in a separate one-peak fit. The last columns give the percentage rejecting zero at twice the formal error, averaged over both signs. The sampling error near 95\% is 0.35 percentage points.}
\begin{tbl}
\begin{tabular*}{\linewidth}{@{\extracolsep{\fill}}lrrrr@{}}
\toprule
Added error & Coverage \(K_c\)& Coverage \(b_*\)& Reject at \(2s_K\)& Reject at \(2s_{b_*}\)\\ \midrule
Reference noise only & 95.33 & 95.33 & 51.6 & 51.6\\
Quadratic phase & 94.78 & 94.93 & 51.7 & 51.7\\
Radial recoil & 94.75 & 94.78 & 51.6 & 51.6\\
Weekly offset & 94.03 & 91.05 & 50.9 & 51.0\\
Eight-week offset & 94.43 & 89.10 & 51.1 & 50.9\\
Ring masses & 94.45 & 94.23 & 51.3 & 51.4\\
Combined & 93.60 & 90.43 & 51.0 & 51.0\\
Doubled & 89.45 & 79.70 & 49.8 & 50.4\\
\bottomrule
\end{tabular*}
\end{tbl}
\end{table}

\subsection{How often do the simultaneous intervals cover their targets?}\label{sec:jointcoverage}
For the joint fit let \(\delta\mathbf b=\hat{\mathbf b}-\mathbf b_{\rm true}\) denote the error in the eleven heights. Their confidence region contains the true heights when
\begin{equation}\label{eq:jointcoverage}
 \frac{\delta\mathbf b^{\mathsf T}\mathsf H\,\delta\mathbf b}{s^2}
 \le 11 F_{11,\nu;0.95}.
\end{equation}
This is equivalent to covering every weighted sum in Eq.~\eqref{eq:simult} at once. For the eleven separate one-peak fits we require all eleven standardized projection errors of Appendix~\ref{sec:grid} to have magnitude at most 2.723.

For each scenario in Table~\ref{tab:jointcoverage} we ran 20,000 trials with zero input force and fixed sample selection. After removing the nuisance responses we drew independent Gaussian errors along eleven orthogonal directions spanning the force responses and added the projected disturbances. To re-estimate \(s\), we drew the residual sum of squares in noise units from a noncentral chi-square distribution with \(\nu\) degrees of freedom. Its noncentrality is the squared length of the unabsorbed disturbance in those units. For the one-peak fit we added back the residual power in the other ten directions.

\calT{tab:jointcoverage}{Coverage (\%) in 20,000 trials per error model, using the reference, combined and doubled cases of Table~\ref{tab:coverage}. The maximum Monte Carlo standard error is 0.36 percentage points.}
\begin{tbl}
\begin{tabular*}{\linewidth}{@{\extracolsep{\fill}}lrrr@{}}
\toprule
Target and interval & Reference & Combined & Doubled\\ \midrule
Central contrast \(K_c\), pointwise &95.01&94.00&90.18\\
Fixed peak \(b_*\), pointwise &95.00&90.78&79.73\\
All weighted sums of the eleven heights &94.95&87.03&59.97\\
All eleven one-peak projections &94.69&86.37&63.69\\
All 121 contrasts at fixed spacing, simultaneous &99.97&99.94&99.72\\
\bottomrule
\end{tabular*}
\end{tbl}
\end{table}

\lead{Why the last row is different}One missed direction spoils joint coverage. The 121 contrasts \(K(r)\) from 2.1 to \(3.3\,\AU\) in steps of \(0.01\,\AU\), all with \(h=0.40\,\AU\), probe only some directions. With multiplier 4.436, the interval for \(K_c\) alone missed zero in 0, 1 and 3 trials, respectively. The 59.97\% joint coverage gives no correction factor for \(K_c\).

\clearpage
\section{Reproducing the central measurement}\label{app:quick}
This Python example uses NumPy and SciPy to reproduce the central contrast from \(S,\mathbf q,\mathsf H\) in Eq.~\eqref{eq:project}. For results in units of \(10^{-10}\), the code uses \(\texttt{q}=10^{-10}\mathbf q\) and \(\texttt{H}=10^{-20}\mathsf H\). The array \texttt{a} stores the lower triangle of \texttt{H} by rows, including the diagonal. The variable \texttt{nu0} counts the degrees of freedom before fitting the eleven heights. The function \texttt{B} evaluates the eleven Gaussians at a distance in AU, and \texttt{ell} forms the three-radius contrast.

\begingroup\fontsize{8}{9.8}\selectfont\setlength{\parskip}{0pt}
\begin{verbatim}
import numpy as np
from scipy.stats import t, f
S, nu0 = 409531.06557287, 334913
q = np.fromstring("""
-0.12010749505 -0.12240703522 0.38987545232 0.67327370013 0.40928011481 0.037010917981
-0.22539050112 -0.26311321128 -0.13866447561 0.022391132767 0.072992211544
""", sep=" ")
a = np.fromstring("""
0.42678456352 0.35189608043 0.53771020153 0.079468587344 0.35070683273 0.40710214302
-0.15034684489 -0.078362411172 0.11615613164 0.25628200043 -0.25628988461 -0.34258177844
-0.1627803896 0.20447285907 0.4005336195 -0.24346395581 -0.32386550562 -0.21693467463
0.052772300838 0.29426942217 0.33920091249 -0.17395803146 -0.20235222376 -0.15201185327
-0.038569749115 0.10347068992 0.21428415297 0.22398145269 -0.10056662528 -0.10598521342
-0.084559943706 -0.048934139697 0.0021632569152 0.071898327566 0.13459488907 0.133218105
-0.043792808738 -0.047466853824 -0.0408558518 -0.031187404241 -0.019908481005 0.00073004931475
0.039299743609 0.072363810709 0.066378145817 -0.015355244847 -0.018553890805 -0.017330795515
-0.015281202852 -0.014678798082 -0.012658138295 -0.0014782792626 0.019304536291 0.034637088062
0.031717970919 -0.0053714560637 -0.0066712175004 -0.0066858843599 -0.0067491633119 -0.007548702671
-0.0082820751526 -0.0065861817829 -3.4430403611e-06 0.010298369503 0.017275612284 0.015006739339
""", sep=" ")
H = np.zeros((11,11))
H[np.tril_indices(11)] = a
H += np.tril(H,-1).T
b = np.linalg.solve(H,q)
nu = nu0 - len(q)
s2 = (S - q @ b)/nu
c = 1.7 + 0.2*np.arange(11)
B = lambda r: np.exp(-0.5*((r-c)/0.2)**2)
ell = B(2.7) - (B(2.3)+B(3.1))/2
K = ell @ b
se = np.sqrt(s2*(ell @ np.linalg.solve(H,ell)))
print(K, se, f.sf((q @ b)/(11*s2),11,nu))
c1, c2 = t.ppf(.975,nu), np.sqrt(11*f.ppf(.95,11,nu))
print(K-c1*se, K+c1*se)
print(K-c2*se, K+c2*se)
\end{verbatim}
\endgroup

\lead{Expected output}The estimate is \(-0.22301\), its formal error is \(3.68668\) and the joint test gives \(p=0.96058\). The pointwise and simultaneous 95\% intervals are \([-7.44879,7.00277]\) and \([-16.57601,16.12999]\), respectively. Multiply the estimate, error and endpoints by \(10^{-10}\) to recover dimensionless fractions. The source directory \texttt{likelihood/} supplies this code in \texttt{printed\_example.py} and the full-precision fit and cluster covariance in \texttt{base\_ref.json}.


\clearpage
\begin{thebibliography}{99}
\bibitem[Adelberger et al.(2003)]{gravity} Adelberger, E. G., Heckel, B. R., \& Nelson, A. E. 2003, Annu. Rev. Nucl. Part. Sci., 53, 77, \href{https://doi.org/10.1146/annurev.nucl.53.041002.110503}{doi:10.1146/annurev.nucl.53.041002.110503}
\bibitem[Adkins \& McDonnell(2007)]{adkins} Adkins, G. S., \& McDonnell, J. 2007, PhRvD, 75, 082001, \href{https://doi.org/10.1103/PhysRevD.75.082001}{doi:10.1103/PhysRevD.75.082001}
\bibitem[Anderson et al.(2002)]{pio} Anderson, J. D., Laing, P. A., Lau, E. L., et al. 2002, PhRvD, 65, 082004, \href{https://doi.org/10.1103/PhysRevD.65.082004}{doi:10.1103/PhysRevD.65.082004}
\bibitem[Annex et al.(2020)]{spiceypy} Annex, A., Pearson, B., Seignovert, B., et al. 2020, JOSS, 5, 2050, \href{https://doi.org/10.21105/joss.02050}{doi:10.21105/joss.02050}
\bibitem[Bernus et al.(2020)]{bern} Bernus, L., Minazzoli, O., Fienga, A., et al. 2020, PhRvD, 102, 021501, \href{https://doi.org/10.1103/PhysRevD.102.021501}{doi:10.1103/PhysRevD.102.021501}
\bibitem[Cameron et al.(2008)]{wild} Cameron, A. C., Gelbach, J. B., \& Miller, D. L. 2008, Rev. Econ. Stat., 90, 414, \href{https://doi.org/10.1162/rest.90.3.414}{doi:10.1162/rest.90.3.414}
\bibitem[Cameron et al.(2011)]{cluster} Cameron, A. C., Gelbach, J. B., \& Miller, D. L. 2011, J. Bus. Econ. Stat., 29, 238, \href{https://doi.org/10.1198/jbes.2010.07136}{doi:10.1198/jbes.2010.07136}
\bibitem[Carloni et al.(2011)]{rind} Carloni, S., Grumiller, D., \& Preis, F. 2011, PhRvD, 83, 124024, \href{https://doi.org/10.1103/PhysRevD.83.124024}{doi:10.1103/PhysRevD.83.124024}
\bibitem[Davies(2002)]{r36} Davies, R. B. 2002, Biometrika, 89, 484, \href{https://doi.org/10.1093/biomet/89.2.484}{doi:10.1093/biomet/89.2.484}
\bibitem[Desmars et al.(2013)]{r25} Desmars, J., Bancelin, D., Hestroffer, D., \& Thuillot, W. 2013, A\&A, 554, A32, \href{https://doi.org/10.1051/0004-6361/201321090}{doi:10.1051/0004-6361/201321090}
\bibitem[Dziadura et al.(2025)]{r31} Dziadura, K., Bartczak, P., \& Oszkiewicz, D. 2025, A\&A, 693, A31, \href{https://doi.org/10.1051/0004-6361/202348893}{doi:10.1051/0004-6361/202348893}
\bibitem[Farnocchia et al.(2013)]{r32} Farnocchia, D., Chesley, S. R., Vokrouhlický, D., et al. 2013, Icarus, 224, 1, \href{https://doi.org/10.1016/j.icarus.2013.02.004}{doi:10.1016/j.icarus.2013.02.004}
\bibitem[Farnocchia et al.(2021)]{r3} Farnocchia, D., Chesley, S. R., Takahashi, Y., et al. 2021, Icarus, 369, 114594, \href{https://doi.org/10.1016/j.icarus.2021.114594}{doi:10.1016/j.icarus.2021.114594}
\bibitem[Fienga et al.(2011)]{inpop} Fienga, A., Laskar, J., Kuchynka, P., et al. 2011, Celest. Mech. Dyn. Astron., 111, 363, \href{https://doi.org/10.1007/s10569-011-9377-8}{doi:10.1007/s10569-011-9377-8}
\bibitem[Fienga \& Minazzoli(2024)]{r10} Fienga, A., \& Minazzoli, O. 2024, Living Rev. Relativ., 27, 1, \href{https://doi.org/10.1007/s41114-023-00047-0}{doi:10.1007/s41114-023-00047-0}
\bibitem[Frère et al.(2008)]{r7} Frère, J.-M., Ling, F.-S., \& Vertongen, G. 2008, PhRvD, 77, 083005, \href{https://doi.org/10.1103/PhysRevD.77.083005}{doi:10.1103/PhysRevD.77.083005}
\bibitem[Fuentes-Muñoz et al.(2024)]{r33} Fuentes-Muñoz, O., Farnocchia, D., Naidu, S. P., \& Park, R. S. 2024, AJ, 167, 290, \href{https://doi.org/10.3847/1538-3881/ad4291}{doi:10.3847/1538-3881/ad4291}
\bibitem[Gaia Collaboration(2016)]{r20} Gaia Collaboration, Prusti, T., de Bruijne, J. H. J., et al. 2016, A\&A, 595, A1, \href{https://doi.org/10.1051/0004-6361/201629272}{doi:10.1051/0004-6361/201629272}
\bibitem[Gaia Collaboration(2023)]{r22} Gaia Collaboration, David, P., Mignard, F., et al. 2023, A\&A, 680, A37, \href{https://doi.org/10.1051/0004-6361/202347270}{doi:10.1051/0004-6361/202347270}
\bibitem[Gaia Collaboration(2026a)]{r26} Gaia Collaboration, Brown, A. G. A., Vallenari, A., et al. 2026a, \href{https://arxiv.org/abs/2612.06191}{arXiv:2612.06191}
\bibitem[Gaia Collaboration(2026b)]{r23} Gaia Collaboration, Tanga, P., Lainey, V., et al. 2026b, \href{https://arxiv.org/abs/2612.04628}{arXiv:2612.04628}
\bibitem[Gaia DPAC(2026a)]{dpac4} Gaia DPAC 2026a, \href{https://gea.esac.esa.int/archive/documentation/GDR4/Gaia_archive/chap_cu9pvp/sec_cu9pvp_dpacp262/}{Gaia DR4 documentation, Section 24.9, Small Bodies of the Solar System}
\bibitem[Gaia DPAC(2026b)]{r28} Gaia DPAC 2026b, \href{https://gea.esac.esa.int/archive/documentation/GDR4/Gaia_archive/chap_datamodel/sec_dm_solar_system/ssec_dm_sso_source.html}{Gaia DR4 data model, Solar System Object Identifiers}
\bibitem[Gaia DPAC(2026c)]{r27} Gaia DPAC 2026c, \href{https://gea.esac.esa.int/archive/documentation/GDR4/Gaia_archive/chap_datamodel/sec_dm_solar_system/ssec_dm_sso_observation.html}{Gaia DR4 data model, Solar System Object Observations}
\bibitem[Gr{\o}n \& Soleng(1996)]{r4} Gr{\o}n, {\O}., \& Soleng, H. H. 1996, ApJ, 456, 445, \href{https://doi.org/10.1086/176669}{doi:10.1086/176669}
\bibitem[Gross \& Vitells(2010)]{gross} Gross, E., \& Vitells, O. 2010, Eur. Phys. J. C, 70, 525, \href{https://doi.org/10.1140/epjc/s10052-010-1470-8}{doi:10.1140/epjc/s10052-010-1470-8}
\bibitem[Hairer et al.(1993)]{dop} Hairer, E., N{\o}rsett, S. P., \& Wanner, G. 1993, Solving Ordinary Differential Equations I, 2nd ed. (Berlin: Springer), \href{https://doi.org/10.1007/978-3-540-78862-1}{doi:10.1007/978-3-540-78862-1}
\bibitem[Hall(1894)]{hall} Hall, A. 1894, \href{https://ui.adsabs.harvard.edu/abs/1894AJ.....14...49H/abstract}{AJ, 14, 49}
\bibitem[Harris et al.(2020)]{numpy} Harris, C. R., Millman, K. J., van der Walt, S. J., et al. 2020, Nature, 585, 357, \href{https://doi.org/10.1038/s41586-020-2649-2}{doi:10.1038/s41586-020-2649-2}
\bibitem[Hees et al.(2015a)]{hgaia} Hees, A., Hestroffer, D., Le Poncin-Lafitte, C., \& David, P. 2015a, \href{https://arxiv.org/abs/1509.06868}{arXiv:1509.06868}
\bibitem[Hees et al.(2015b)]{hees} Hees, A., Bailey, Q. G., Le Poncin-Lafitte, C., et al. 2015b, PhRvD, 92, 064049, \href{https://doi.org/10.1103/PhysRevD.92.064049}{doi:10.1103/PhysRevD.92.064049}
\bibitem[Hees et al.(2017)]{r24} Hees, A., Le Poncin-Lafitte, C., Hestroffer, D., \& David, P. 2017, Proc. IAU, 12, 63, \href{https://doi.org/10.1017/S1743921317005907}{doi:10.1017/S1743921317005907}
\bibitem[Huber(1964)]{huber} Huber, P. J. 1964, Ann. Math. Statist., 35, 73, \href{https://doi.org/10.1214/aoms/1177703732}{doi:10.1214/aoms/1177703732}
\bibitem[Hui \& Li(2017)]{hui} Hui, M.-T., \& Li, J. 2017, AJ, 153, 23, \href{https://doi.org/10.3847/1538-3881/153/1/23}{doi:10.3847/1538-3881/153/1/23}
\bibitem[IAU(2006)]{iau} IAU 2006, \href{https://www.iau.org/Iau/Iau/Publications/List-of-Resolutions.aspx}{IAU 2006 Resolution B3. Re-definition of Barycentric Dynamical Time, TDB}
\bibitem[Iorio(2007)]{yuk} Iorio, L. 2007, JHEP, 10, 041, \href{https://doi.org/10.1088/1126-6708/2007/10/041}{doi:10.1088/1126-6708/2007/10/041}
\bibitem[Iorio(2011)]{rin2} Iorio, L. 2011, JCAP, 05, 019, \href{https://doi.org/10.1088/1475-7516/2011/05/019}{doi:10.1088/1475-7516/2011/05/019}
\bibitem[Iorio(2012)]{bessel} Iorio, L. 2012, JHEP, 05, 073, \href{https://doi.org/10.1007/JHEP05(2012)073}{doi:10.1007/JHEP05(2012)073}
\bibitem[Iorio(2013)]{r12} Iorio, L. 2013, Galaxies, 1, 6, \href{https://doi.org/10.3390/galaxies1010006}{doi:10.3390/galaxies1010006}
\bibitem[Iorio(2019)]{epm} Iorio, L. 2019, AJ, 157, 220, \href{https://doi.org/10.3847/1538-3881/ab19bf}{doi:10.3847/1538-3881/ab19bf}
\bibitem[Iorio(2023)]{errata} Iorio, L. 2023, AJ, 165, 76, \href{https://doi.org/10.3847/1538-3881/acaf6f}{doi:10.3847/1538-3881/acaf6f}
\bibitem[JPL Solar System Dynamics(2021)]{jpl16} JPL Solar System Dynamics 2021, \href{https://ssd.jpl.nasa.gov/ftp/eph/small_bodies/asteroids_de441/sb441-n16.bsp}{DE441 Small-body Ephemeris, sb441-n16.bsp, IOM 392R-21-005}
\bibitem[JPL Solar System Dynamics(n.d.)]{jpl} JPL Solar System Dynamics n.d., \href{https://ssd.jpl.nasa.gov/planets/approx_pos.html}{Approximate positions of the planets (Table 1)}
\bibitem[Khriplovich(2007)]{r11} Khriplovich, I. B. 2007, Int. J. Mod. Phys. D, 16, 1475, \href{https://doi.org/10.1142/S0218271807010869}{doi:10.1142/S0218271807010869}
\bibitem[Klioner(2003)]{r54} Klioner, S. A. 2003, AJ, 125, 1580, \href{https://doi.org/10.1086/367593}{doi:10.1086/367593}
\bibitem[Klioner(2008)]{scale} Klioner, S. A. 2008, A\&A, 478, 951, \href{https://doi.org/10.1051/0004-6361:20077786}{doi:10.1051/0004-6361:20077786}
\bibitem[Konopliv et al.(2018)]{ceres} Konopliv, A. S., Park, R. S., Vaughan, A. T., et al. 2018, Icarus, 299, 411, \href{https://doi.org/10.1016/j.icarus.2017.08.005}{doi:10.1016/j.icarus.2017.08.005}
\bibitem[Lam et al.(2015)]{numba} Lam, S. K., Pitrou, A., \& Seibert, S. 2015, in Proc. Second Workshop on the LLVM Compiler Infrastructure in HPC (New York, NY: ACM), 1, \href{https://doi.org/10.1145/2833157.2833162}{doi:10.1145/2833157.2833162}
\bibitem[Mariani et al.(2023)]{mari} Mariani, V., Fienga, A., Minazzoli, O., Gastineau, M., \& Laskar, J. 2023, PhRvD, 108, 024047, \href{https://doi.org/10.1103/PhysRevD.108.024047}{doi:10.1103/PhysRevD.108.024047}
\bibitem[McKinney(2010)]{pandas} McKinney, W. 2010, in Proc. 9th Python in Science Conf., ed. S. van der Walt \& J. Millman, 56, \href{https://doi.org/10.25080/Majora-92bf1922-00a}{doi:10.25080/Majora-92bf1922-00a}
\bibitem[Milani \& Gronchi(2010)]{od} Milani, A., \& Gronchi, G. F. 2010, \href{https://assets.cambridge.org/97805218/73895/frontmatter/9780521873895_frontmatter.pdf}{Theory of Orbit Determination} (Cambridge: Cambridge Univ. Press)
\bibitem[pandas development team(2026)]{pandasrelease} pandas development team 2026, pandas, v3.0.1, Zenodo, \href{https://doi.org/10.5281/zenodo.18675244}{doi:10.5281/zenodo.18675244}
\bibitem[Park et al.(2021)]{r40} Park, R. S., Folkner, W. M., Williams, J. G., \& Boggs, D. H. 2021, AJ, 161, 105, \href{https://doi.org/10.3847/1538-3881/abd414}{doi:10.3847/1538-3881/abd414}
\bibitem[Pauwels(2026)]{r38} Pauwels, T. 2026, \href{https://gea.esac.esa.int/archive/documentation/GDR4/Data_analysis/chap_cu4sso/sec_cu4sso_processingsteps/ssec_cu4sso_astrometryerrormodel.html}{Gaia DR4 documentation, Error Model for Astrometry}
\bibitem[Perivolaropoulos(2026)]{archive} Perivolaropoulos, L. 2026, Reconstructing Solar Gravity between Mars and Jupiter with Gaia DR4 Asteroid Orbits --- Data and Code, v4.0.0, Zenodo, \href{https://doi.org/10.5281/zenodo.25684819}{doi:10.5281/zenodo.25684819}
\bibitem[Pitjeva \& Pitjev(2018)]{r37} Pitjeva, E. V., \& Pitjev, N. P. 2018, AstL, 44, 554, \href{https://doi.org/10.1134/S1063773718090050}{doi:10.1134/S1063773718090050}
\bibitem[Pitjev \& Pitjeva(2013)]{r9} Pitjev, N. P., \& Pitjeva, E. V. 2013, AstL, 39, 141, \href{https://doi.org/10.1134/S1063773713020060}{doi:10.1134/S1063773713020060}
\bibitem[Python Software Foundation(2026)]{python} Python Software Foundation 2026, \href{https://www.python.org/downloads/release/python-31214/}{Python, v3.12.14}
\bibitem[Rhodes(2026)]{jplephem} Rhodes, B. 2026, \href{https://pypi.org/project/jplephem/2.24/}{jplephem, v2.24, Python Package Index}
\bibitem[Scheffé(1953)]{scheffe} Scheffé, H. 1953, Biometrika, 40, 87, \href{https://doi.org/10.1093/biomet/40.1-2.87}{doi:10.1093/biomet/40.1-2.87}
\bibitem[Schmidt(2008)]{schmidt} Schmidt, H.-J. 2008, PhRvD, 78, 023512, \href{https://doi.org/10.1103/PhysRevD.78.023512}{doi:10.1103/PhysRevD.78.023512}
\bibitem[Semenov(2010)]{r41} Semenov, B. 2010, \href{https://naif.jpl.nasa.gov/pub/naif/generic_kernels/spk/asteroids/codes_300ast_20100725.cmt}{CODES asteroid ephemeris, 300-body SPK file and comments}
\bibitem[Sereno \& Jetzer(2006)]{r8} Sereno, M., \& Jetzer, P. 2006, MNRAS, 371, 626, \href{https://doi.org/10.1111/j.1365-2966.2006.10670.x}{doi:10.1111/j.1365-2966.2006.10670.x}
\bibitem[Shapiro et al.(1968)]{r1} Shapiro, I. I., Ash, M. E., \& Smith, W. B. 1968, PhRvL, 20, 1517, \href{https://doi.org/10.1103/PhysRevLett.20.1517}{doi:10.1103/PhysRevLett.20.1517}
\bibitem[Talmadge et al.(1988)]{talm} Talmadge, C., Berthias, J.-P., Hellings, R. W., \& Standish, E. M. 1988, PhRvL, 61, 1159, \href{https://doi.org/10.1103/PhysRevLett.61.1159}{doi:10.1103/PhysRevLett.61.1159}
\bibitem[Tanga et al.(2023)]{r21} Tanga, P., Pauwels, T., Mignard, F., et al. 2023, A\&A, 674, A12, \href{https://doi.org/10.1051/0004-6361/202243796}{doi:10.1051/0004-6361/202243796}
\bibitem[Tsai et al.(2023)]{r16} Tsai, Y.-D., Wu, Y., Vagnozzi, S., \& Visinelli, L. 2023, JCAP, 04, 031, \href{https://doi.org/10.1088/1475-7516/2023/04/031}{doi:10.1088/1475-7516/2023/04/031}
\bibitem[Tsai et al.(2024a)]{r13} Tsai, Y.-D., Eby, J., Arakawa, J., Farnocchia, D., \& Safronova, M. S. 2024a, JCAP, 02, 029, \href{https://doi.org/10.1088/1475-7516/2024/02/029}{doi:10.1088/1475-7516/2024/02/029}
\bibitem[Tsai et al.(2024b)]{r2} Tsai, Y.-D., Farnocchia, D., Micheli, M., Vagnozzi, S., \& Visinelli, L. 2024b, Commun. Phys., 7, 311, \href{https://doi.org/10.1038/s42005-024-01779-3}{doi:10.1038/s42005-024-01779-3}
\bibitem[Tsai(2026)]{dr4} Tsai, Y.-D. 2026, \href{https://arxiv.org/abs/2612.31722}{arXiv:2612.31722}
\bibitem[Turyshev et al.(2012)]{heat} Turyshev, S. G., Toth, V. T., Kinsella, G., et al. 2012, PhRvL, 108, 241101, \href{https://doi.org/10.1103/PhysRevLett.108.241101}{doi:10.1103/PhysRevLett.108.241101}
\bibitem[Verma et al.(2017)]{verma} Verma, A. K., Margot, J.-L., \& Greenberg, A. H. 2017, ApJ, 845, 166, \href{https://doi.org/10.3847/1538-4357/aa8308}{doi:10.3847/1538-4357/aa8308}
\bibitem[Virtanen et al.(2020)]{scipy} Virtanen, P., Gommers, R., Oliphant, T. E., et al. 2020, Nat. Methods, 17, 261, \href{https://doi.org/10.1038/s41592-019-0686-2}{doi:10.1038/s41592-019-0686-2}
\bibitem[Vokrouhlický et al.(2015)]{yark} Vokrouhlický, D., Bottke, W. F., Chesley, S. R., Scheeres, D. J., \& Statler, T. S. 2015, in Asteroids IV, ed. P. Michel, F. E. DeMeo, \& W. F. Bottke (Tucson, AZ: Univ. Arizona Press), 509, \href{https://doi.org/10.2458/azu_uapress_9780816532131-ch027}{doi:10.2458/azu\_uapress\_9780816532131-ch027}
\bibitem[Wallin et al.(2007)]{wallin} Wallin, J. F., Dixon, D. S., \& Page, G. L. 2007, ApJ, 666, 1296, \href{https://doi.org/10.1086/520528}{doi:10.1086/520528}
\bibitem[Will(2014a)]{will} Will, C. M. 2014a, Living Rev. Relativ., 17, 4, \href{https://doi.org/10.12942/lrr-2014-4}{doi:10.12942/lrr-2014-4}
\bibitem[Will(2014b)]{r5} Will, C. M. 2014b, PhRvD, 89, 044043, \href{https://doi.org/10.1103/PhysRevD.89.044043}{doi:10.1103/PhysRevD.89.044043}
\bibitem[Zhang et al.(2023)]{phaethon} Zhang, Q., Battams, K., Ye, Q., Knight, M. M., \& Schmidt, C. A. 2023, PSJ, 4, 70, \href{https://doi.org/10.3847/PSJ/acc866}{doi:10.3847/PSJ/acc866}
\end{thebibliography}
\end{document}